\documentclass[lettersize,onecolumn]{IEEEtran}
\IEEEoverridecommandlockouts
\usepackage{amsmath,amssymb,amsthm}
\usepackage{cite}
\usepackage{array}
\usepackage{booktabs}
\usepackage{longtable}
\usepackage{tikz}
\usetikzlibrary{calc}
\usepackage{pgfplots}\pgfplotsset{compat=1.18}
\usepgfplotslibrary{groupplots,fillbetween}
\usepackage{algorithm}
\usepackage{algpseudocode}
\usepackage{placeins}
\usepackage[colorlinks=true,citecolor=blue,linkcolor=blue,urlcolor=blue]{hyperref}
\usepackage{orcidlink}

\newtheorem{theorem}{Theorem}
\newtheorem{proposition}{Proposition}
\newtheorem{lemma}{Lemma}
\newtheorem{corollary}{Corollary}
\theoremstyle{definition}
\newtheorem{definition}{Definition}

\newtheorem{example}{Example}

\newcommand{\R}{\mathbb{R}}
\newcommand{\eps}{\varepsilon}
\newcommand{\ind}{\mathbf{1}}
\newcommand{\mc}{\mathrm{mc}}
\DeclareMathOperator{\cut}{cut}
\DeclareMathOperator{\diag}{diag}
\DeclareMathOperator{\sgn}{sgn}
\DeclareMathOperator{\TV}{TV}
\DeclareMathOperator{\wt}{wt}
\newcommand{\vu}{{\mathbf u}}
\newcommand{\vc}{{\mathbf c}}
\newcommand{\vp}{{\mathbf p}}
\newcommand{\vq}{{\mathbf q}}
\newcommand{\vv}{{\mathbf v}}
\newcommand{\vl}{{\mathbf l}}
\newcommand{\vL}{{\mathbf L}}
\newcommand{\vg}{{\mathbf g}}
\newcommand{\vnu}{{\boldsymbol\nu}}
\newcommand{\vw}{{\mathbf w}}
\newcommand{\vzero}{{\mathbf 0}}
\newcommand{\vz}{{\mathbf z}}
\newcommand{\vd}{{\mathbf d}}
\newcommand{\vs}{{\mathbf s}}
\newcommand{\vvarpi}{{\boldsymbol\varpi}}
\newcommand{\mI}{{\mathbf I}}
\newcommand{\mM}{{\mathbf M}}
\newcommand{\mA}{{\mathbf A}}
\newcommand{\mW}{{\mathbf W}}
\newcommand{\tP}{{\tilde{\mathbf P}}}
\newcommand{\vpi}{{\boldsymbol\pi}}
\newcommand{\vtheta}{{\boldsymbol\theta}}
\newcommand{\mP}{{\mathbf P}}
\newcommand{\mQ}{{\mathbf Q}}
\newcommand{\sS}{{\mathcal S}}
\newcommand{\sB}{{\mathcal B}}
\newcommand{\thtot}{\theta_{\mathrm{tot}}}
\newcommand{\Qitem}[1]{\raisebox{\baselineskip}[0pt][0pt]{\hypertarget{question.#1}{}}(Q#1)}
\DeclareRobustCommand{\Qref}[1]{\hyperlink{question.#1}{Q#1}}
\newcommand{\parhead}[1]{\par\vspace{0.5\baselineskip}\noindent\textbf{#1.}\enspace}

\begin{document}

\title{Structure and Complexity of Optimal Locally Private Channels for M-ary Hypothesis Testing}

\author{Nikhil~Ravi\,\orcidlink{0000-0002-1267-2563}%
\thanks{N.~Ravi is with Durable Electric Power, Texas, USA
(e-mail: nravi@durablepwr.com).}}

\markboth{IEEE Transactions on Information Theory}%
{Ravi: Optimal Locally Private Channels for M-ary Hypothesis Testing}

\IEEEpubid{\parbox{\textwidth}{\centering\footnotesize This work has been submitted to the IEEE for possible publication. Copyright may be transferred without notice, after which this version may no longer be accessible.}}
\maketitle

\begin{abstract}
Under local differential privacy, each person randomizes their data before sharing it, so no report reveals much about them. We ask how to choose the randomizing rule, called a channel, when one report must tell an analyst which of several hypotheses holds and the utility is an $f$-divergence of the report's distributions, such as the probability of a correct guess or the mutual information. For two hypotheses, the best channel is known to rank the data values by their likelihood ratio and report a randomized label for a block of the ranking. With three or more hypotheses no such ranking exists. In its place, we show that each output of some optimal channel favors the data values on one side of a hyperplane in likelihood-ratio space. For a fixed number of hypotheses, this geometry gives a polynomial-time algorithm within any additive error of the optimal utility. We bound the optimal utility of an $f$-information at every privacy level, within factors independent of the hypotheses, by a power of the infinity-to-$p$ norm of a matrix of the hypotheses and prior, where $f$ leaves its tangent at one to order $p$. Through a related quadratic form, the polynomial-time factor for the mutual information under a uniform prior tends to $2/\pi$ as privacy strengthens, which is optimal unless NP${}={}$RP. Reporting block labels can lose more than $1/e$ of the optimal utility, yet the best one keeps at least half for guessing under a uniform prior and at least $(1-e^{-2})/2\approx0.43$ for the mutual information.
\end{abstract}


\section{Introduction}\label{sec:intro}
\IEEEPARstart{R}{esearchers}, public agencies, and companies routinely rely on data held
by individuals and other organizations to answer questions they cannot
resolve from their own records. A public-health agency may survey people
to estimate the fraction of a population that engages in a sensitive
behavior~\cite{warner,lhhm}. A software provider may request diagnostic
reports to understand why an application fails on users'
devices~\cite{wer,dky}. An equipment manufacturer may collect readings
from several facilities to learn how its machines perform under
different conditions~\cite{zyw}. The people and organizations supplying
these data may want to support the study or help solve the problem while
keeping the underlying observations private.

A standard way to make this protection precise is differential privacy,
which limits how much changing one participant's data can affect the
distribution of a released result~\cite{dmns}. When participants also
want to limit what the analyst collecting their data learns about each
of them, the protection has to start before the data are sent. Local
differential privacy applies the guarantee to each report by having
participants randomize their observations before sending them, so that
changing the underlying observation can change the probability of any
report by at most a prescribed factor~\cite{egs,klnrs,dmw}. RAPPOR used
this approach to collect usage statistics from Chrome users who opted
in~\cite{rappor}, and Apple and Microsoft have since deployed local
differential privacy to collect usage data from users'
devices~\cite{apple,dky}. Because each report is computed from the
observation alone, the data processing inequality for mutual
information~\cite[Theorem~2.8.1]{ct} implies that the report carries no
more information than the observation about anything the analyst wants
to learn. How much it retains depends on the reporting rule, or channel,
that the analyst chooses.

We study this choice when the task is to distinguish among several
possible explanations of an observation. A diagnostic reading, for
example, may reflect normal operation, a configuration error, or a
component failure. We model the explanations as hypotheses, each a known
distribution over a finite alphabet, and place a prior on them. The
analyst fixes the channel before any data are collected and without
knowing which hypothesis holds, so one channel must serve every
hypothesis. The analyst then receives one private report of a single
observation. The best channel depends on what the analyst will do with
the report, and we measure the value of a channel for that purpose
by a utility.

For two hypotheses, Ghazi, Nasser, Calmon and Issa~\cite{spr} showed that
one structure is optimal for a whole class of utilities, the
$f$-divergences between the two output distributions. Every such utility
is maximized by a channel that sorts the symbols by the ratio of their
probabilities under the two hypotheses, groups them into blocks that are
contiguous in this order, and applies randomized response to the label of
the block that contains the observation. With three or more hypotheses,
each symbol has a vector of likelihood ratios, the symbols have no
natural ranking, and the ordering argument does not apply. Ghazi et al.\
left this case open.

\begin{figure}[!t]
\centering
\begin{tikzpicture}[x=0.53cm,y=0.58cm,
  ex/.style={font=\footnotesize,align=center,inner sep=0pt,scale=0.64},
  cls/.style={font=\scriptsize\bfseries,align=center,inner sep=1pt},
  region/.style={line width=0.7pt}]
\draw[region,black!60,rounded corners=5pt] (-7.9,-3.75) rectangle (7.9,3.85);
\node[cls,anchor=north west] at (-7.7,3.7) {All $f$-divergences between the $m$ output distributions};
\fill[blue!60,opacity=0.13] (-4.5,-0.35) ellipse (3.05 and 2.1);
\fill[orange!80,opacity=0.13] (0,-0.35) ellipse (3.85 and 2.4);
\fill[teal!70,opacity=0.13] (4.5,-0.35) ellipse (3.05 and 2.1);
\draw[region,blue!70!black] (-4.5,-0.35) ellipse (3.05 and 2.1);
\draw[region,orange!80!black,dashed] (0,-0.35) ellipse (3.85 and 2.4);
\draw[region,teal!70!black,densely dotted] (4.5,-0.35) ellipse (3.05 and 2.1);
\node[cls,blue!60!black] at (-5.1,2.15) {Decision problems};
\node[cls,orange!60!black] at (0,2.5) {$f$-informations};
\node[cls,teal!60!black] at (5.1,2.15) {Locally quadratic};
\node[ex] at (-5.65,-0.35) {\textbf{guessing}\\[3pt] unequal costs\\[3pt] abstention\\[3pt] lists of $s$ hypotheses\\[3pt] Neyman--Pearson\\[3pt] average pairwise\\ total variation};
\node[ex] at (-2.65,-0.35) {\textbf{total}\\ \textbf{variation}\\ \textbf{information}\\[3pt] $p=1$};
\node[ex] at (0,-0.35) {$|t-1|^{3/2}$\\ $p=3/2$\\[6pt] $(t-1)^4$\\ $p=4$};
\node[ex] at (2.65,-0.35) {\textbf{mutual}\\ \textbf{information}\\[3pt] $\chi^2$, squared\\ Hellinger\\[3pt] $p=2$};
\node[ex] at (5.7,-0.35) {average\\ pairwise\\ $\chi^2$-divergence\\[3pt] DeGroot's\\ quadratic\\ uncertainty};
\node[ex] at (0,-3.25) {sum of the guessing gain and the mutual information};
\end{tikzpicture}
\caption{The utilities of this paper. Each ellipse is one of the three
classes that Section~\ref{sec:tradeoffs} treats, and the running examples
are in bold. The
$f$-informations are named by their function $f(t)$ or their divergence, and
$p$ is the order of contact of $f$. The placements are for $m\ge3$ hypotheses and a uniform prior, except
that the Neyman--Pearson tradeoff has $m=2$ and a threshold other than
one, and DeGroot's quadratic uncertainty has a nonuniform prior.
Abstaining costs more than half as much as a wrong guess. The sum at
the bottom belongs to none of the three classes.}\label{fig:classes}
\end{figure}
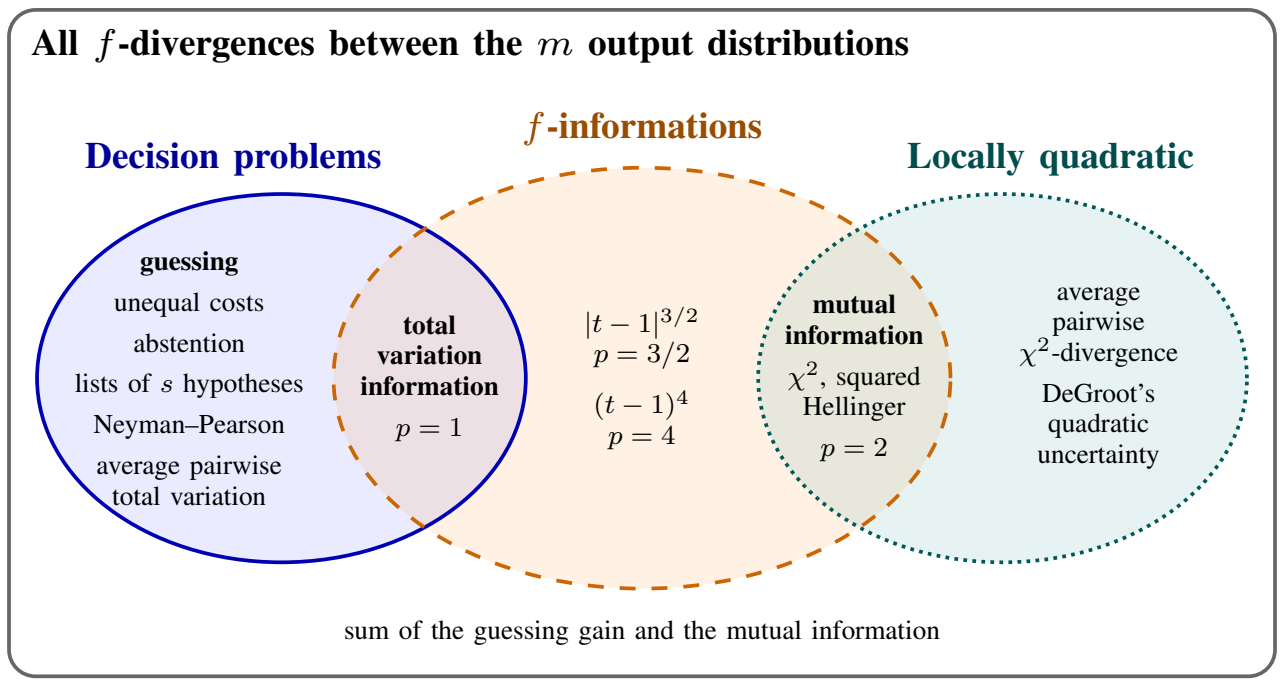

This paper studies the case of $m\ge3$ hypotheses for every
$f$-divergence between the $m$ output distributions, in the sense of
Gy\"orfi and Nemetz~\cite{gn}. Such a utility is a sum with one term for
each report, and the term depends only on the probabilities of that
report under the hypotheses. The term is zero when these probabilities
are equal, since the report then carries no information. The privacy
constraint keeps the probabilities within a fixed factor of each other,
so the growth of the term as they move apart affects both how much
utility a private channel can attain and how hard the best channel is to
compute.

We study three classes that differ in this growth, and we follow one
member of each through the paper. Figure~\ref{fig:classes} shows the
classes with further examples. In a decision problem, the analyst chooses
one of finitely many actions after seeing the report, and the utility is
piecewise linear in the probabilities of the report. Our example is
guessing, where the action is to name a hypothesis and the utility is the
gain in the probability of naming the true one. An $f$-information
measures how far the $m$ output distributions are from their average under
the prior. Each hypothesis contributes the $f$-divergence between its own
output distribution and this average, and the $f$-information is the mean of
the $m$ divergences under the prior. The function $f$ determines how fast the
term of a report grows as its probabilities move apart. Our example is the
total variation information, which equals the expected $\ell_1$ distance between the
prior distribution of the hypothesis and its posterior distribution given
the report. A locally quadratic utility is close to a quadratic form when
the probabilities of each report are nearly equal. Here we follow the
mutual information between the report and the hypothesis, which equals the
expected reduction in the entropy of the hypothesis. The classes overlap,
and some $f$-divergences belong to none of them.

The result for two hypotheses raises three questions about the
$f$-divergences between $m$ output distributions.
\begin{enumerate}
\item[\Qitem{1}] \emph{Structure.} What geometric structure of optimal
channels survives when there are three or more hypotheses?
\item[\Qitem{2}] \emph{Tradeoff and its cost.} How does privacy limit the
utility that a channel can attain, and how well can the best channel be
computed or approximated?
\item[\Qitem{3}] \emph{Cost of grouping.} How much utility can a channel lose
when it must group the symbols into blocks, as the optimum for two
hypotheses does?
\end{enumerate}

\subsection{Existing Results}\label{sec:existing}

\parhead{Two hypotheses}
With two hypotheses, every symbol is described by a single likelihood
ratio, and the known optimal channels are built on the order that this
ratio induces. Pensia, Asadi, Jog and Loh~\cite{pajl} studied how many
locally private samples are needed to tell two distributions apart. To
design channels for this purpose, they capped
the number of outputs at $n_{\mathrm{out}}$ and showed that every utility that is
jointly quasi-convex in the pair of output distributions is then
maximized by a channel that first quantizes the input by likelihood-ratio thresholds
and then applies a general private channel to the quantized symbols.
Searching over such channels takes time polynomial in the alphabet size
when $n_{\mathrm{out}}$ is fixed. Ghazi et al.~\cite{spr} sharpened this structure
to the sorted blocks described above. Their argument concerns the
extreme points of the set of pairs of output distributions, so the
structure holds for every utility that is convex in this pair, with or
without a cap $n_{\mathrm{out}}$ on the number of outputs. To compute the best
channel, they used the fact that an $f$-divergence is a sum of
contributions from the blocks, which gives an exact dynamic program over
the sorted symbols. For an alphabet of size $k$, this program runs in
time $O(k^3)$, or $O(n_{\mathrm{out}}k^2)$ with the cap. Without privacy,
Tsitsiklis~\cite{tsitsiklis} showed that likelihood-ratio quantizers are
optimal for a broad class of testing problems, and that for more than two
hypotheses the optimal quantizers partition the space of likelihood-ratio
vectors~\cite[Sec.~V]{tsitsiklis}. Question \Qref{1} asks for a description of
this kind under local privacy.

\parhead{Computing optimal channels}
Kairouz, Oh and Viswanath~\cite{kov} considered utilities that are sums
of sublinear functions of the output probabilities, and showed that for
each of them some optimal channel is a staircase channel. Each output of
a staircase channel has one of two probabilities under each symbol, and
the larger exceeds the smaller by the full privacy factor. We call the
set of symbols that receive the larger probability the high set of the
output. The optimal utility is then the value of a linear program with
one variable for each subset of the alphabet, which
Section~\ref{sec:stair} recalls. Pensia et al.\ point to the $2^k$
variables of this program as a limitation~\cite{pajl}. Kairouz et al.\
identified optimal channels in the special case in which each hypothesis
is a point mass on its own symbol, so that the hypothesis is the
observation itself. For this case and the mutual information, they
showed that a channel with two outputs is optimal when the privacy level
is small enough and that randomized response on the whole alphabet is
optimal when it is large enough, with thresholds that depend on the
distribution of the observation. For general hypotheses, the linear
program leaves open whether the optimal utility can be computed or
approximated in time polynomial in the alphabet size, and how this cost
must grow with the number of hypotheses. We know of no polynomial-time
algorithm and no hardness result for any of our three running examples
at a fixed privacy level once there are three or more hypotheses, and
the second part of \Qref{2} asks how far this gap can be closed.

\subsection{Our Results}\label{sec:results}
We answer each of \Qref{1}, \Qref{2} and \Qref{3} with one general argument and then
apply that argument to guessing, the total variation information and the
mutual information. An example receives a proof of its own only
where it shows that a general bound is sharp, gives a counterexample, or
is hard for a reason specific to that utility. To state the answers, let
$\eps$ be the privacy level, so that $e^\eps$ is
the factor by which the probability of a report may change. Let $U_\eps$
be the largest utility of an $\eps$-locally private channel, and let
$G_\eps$ be the largest utility of a channel that groups the symbols
into blocks and applies randomized response to the block label. When $U_\eps>0$, the ratio $G_\eps/U_\eps$ is the
fraction of the optimal utility that grouping retains.
Table~\ref{tab:results} compares the answers for the three examples.

\begin{table}[t]
\caption{Answers to \Qref{1}--\Qref{3} for the three running examples with $m\ge3$
hypotheses. In \Qref{2}, the orders of $U_\eps$ hold when two hypotheses of
positive prior weight differ, and the two factors are the limits as
$\eps\to0$ of the expected fraction of $U_\eps$ that a randomized algorithm
attains, up to an arbitrarily small loss. The factor $2/\pi$ is optimal
under a uniform prior unless NP${}={}$RP. The bounds in \Qref{3} hold at every
privacy level unless $e^\eps$ is given, and $C(\eps)$ increases with $\eps$ from
$\frac12$ to $1-\frac1e$. For guessing, the order of $U_\eps$ and the
bounds in \Qref{3} assume a uniform prior.}
\label{tab:results}
\centering
\renewcommand{\arraystretch}{1.3}
\setlength{\tabcolsep}{4pt}
\small
\begin{tabular}{@{}llll@{}}
\toprule
 & Guessing & Total variation & Mutual information\\
\midrule
\multicolumn{4}{@{}l}{\emph{\Qref{1}. Structure}}\\
Optimal high sets & \multicolumn{3}{l}{halfspaces in an augmented likelihood-ratio space, up to ties on the hyperplane (Thm.~\ref{halfspace})}\\
Computing $U_\eps$, fixed $m$ & exact (Cor.~\ref{bayes}) & exact (Thm.~\ref{dec}) & to any additive accuracy (Thm.~\ref{fixedalg})\\
\midrule
\multicolumn{4}{@{}l}{\emph{\Qref{2}. Tradeoff and its cost}}\\
$U_\eps$ as $\eps\to0$ & order $\eps$ (Prop.~\ref{guesslin}) & order $\eps$ (Cor.~\ref{forder}) & order $\eps^2$ (Cor.~\ref{lqlead})\\
Polynomial-time guarantee, growing $m$ & exact (Cor.~\ref{bayes}) & $2\ln(1+\sqrt2)/\pi$ (Thm.~\ref{algp}) & $2/\pi$, optimal (Thms.~\ref{algp}, \ref{hard})\\
\midrule
\multicolumn{4}{@{}l}{\emph{\Qref{3}. Cost of grouping}}\\
Worst-case $G_\eps/U_\eps$, at least & $C(\eps)$ (Thm.~\ref{constthm}) & $\max\{\frac2{e^\eps+1},C(\eps)\}$ (Prop.~\ref{twoblock}, Thm.~\ref{constthm}) & $(1-e^{-2})/2$ (Prop.~\ref{cprops})\\
Worst-case $G_\eps/U_\eps$, at most & $C(\eps)$ (Prop.~\ref{upper}) & sharpness open & $0.799$ at $e^\eps=14/3$ (Prop.~\ref{cert})\\
\bottomrule
\end{tabular}
\end{table}

\parhead{Structure (\Qref{1})}
We place each symbol at the point whose
coordinates are its likelihood ratios, together with one extra
coordinate that comes from an optimal dual solution of the linear
program of Kairouz et al. We show that every high set of every optimal
staircase channel then consists of the symbols strictly on one side of a
hyperplane through the origin together with some of the symbols on the
hyperplane (Theorem~\ref{halfspace}). These halfspaces take the place of the likelihood-ratio thresholds of Ghazi et
al., and they are the private counterpart of the quantizers of
Tsitsiklis. The halfspaces of different outputs may overlap, and some
instances require the overlap. The halfspaces describe the high sets
that an optimal channel can use, but ties on a hyperplane can leave many
such sets. An algorithm that solves the dual of the linear program needs
to check far fewer, because at each trial value of the dual variables
polynomially many representative high sets suffice when $m$ is fixed.
We use these representatives to build an algorithm polynomial in the
alphabet size that returns an exactly private channel whose utility is within any given
additive accuracy of $U_\eps$ (Theorem~\ref{fixedalg}). The degree of the polynomial that bounds its running time grows with $m$.
For a decision problem, outputs that recommend the same action can be merged,
so an optimal channel needs only one output for each action, and $U_\eps$ is the
value of a linear program whose size is polynomial in the number of actions
(Theorem~\ref{dec}). This avoids the growth when the number of actions is
bounded by a function of $m$, but the growth cannot be avoided for a class of
$f$-informations that contains the mutual information. Unless
$\mathrm{FPT}=\mathrm{W}[1]$, no algorithm computes $U_\eps$ for a member of
this class within an additive error $\alpha$ in time bounded by a computable function of
$m$ times a polynomial in the input length and $1/\alpha$
(Theorem~\ref{wone}).

\parhead{Tradeoff and its cost (\Qref{2})}
This question asks how privacy limits the utility and how well the best
channel can be computed. Since an accurate computation of $U_\eps$ can become too
expensive as $m$ grows, we study the tradeoff and its cost when $m$ is part
of the input, for each of the three classes of
Fig.~\ref{fig:classes}. For a decision problem, we find the privacy level below which every channel
has utility zero, whatever the hypotheses (Proposition~\ref{zerodec}). For an $f$-information, the growth of the utility
as a report moves away from carrying no information is governed by the
order $p$ at which $f$ leaves its tangent line at one, which we call the
order of contact of $f$. We show that, as $\eps$ tends to zero, the
ratio $U_\eps/(e^\eps-1)^p$ converges to a maximum over the
distributions on high sets under which every symbol is covered with the
same probability (Theorem~\ref{leading}), so $p$ sets the leading term
of $U_\eps$ in the limit of strong privacy. When every high set has the same coefficient as its
complement in this maximum, the limit is a
maximum over single high sets, and a grouping with two complementary
blocks attains it. This happens, for example, when $f$ leaves its
tangent line equally fast on both sides.

To go beyond strong privacy, we bound both $U_\eps$ and $G_\eps$ of an
$f$-information above and below by multiples of the $p$-th power of the
$\infty\to p$ norm of a matrix built from the hypotheses and the prior, where $p$ is the
order of contact of $f$ (Lemma~\ref{transfer}). This norm is the largest
$\ell_p$ norm of the image of a sign vector under the matrix. Because the bounds hold at every privacy level, a sign vector that attains a fraction of the $p$-th power of this norm yields two blocks whose randomized response attains that fraction of $U_\eps$ times the ratio of the lower multiple to the upper one (Lemma~\ref{transfer}(b)).
By part~(c) of the lemma, a hardness result for approximating the norm gives one for $U_\eps$, with its factor changed by the same ratio. Bounds of the same kind hold for the
locally quadratic utilities, with the quadratic form of the utility in
place of the norm. For the mutual information under a uniform prior, both the approximation factor of the resulting
polynomial-time algorithm and the threshold above which approximating
$U_\eps$ is NP-hard tend to $2/\pi$ in the limit of strong privacy (Theorems~\ref{algp} and~\ref{hard}). For an $f$-information with $p>2$, the hardness results for the norm
rule out every constant factor unless $\mathrm{P}=\mathrm{NP}$, already
under a uniform prior with rational constants in $f$ and a fixed
rational $e^\eps$ (Theorem~\ref{hardp}). Computing the optimal
mutual information exactly is NP-hard at each fixed rational $e^\eps$, even
among groupings (Theorem~\ref{cuthard}).

\parhead{Cost of grouping (\Qref{3})}
Recall that the halfspaces of different outputs may overlap,
whereas a grouping places each symbol in one block. The norm bounds that
answer \Qref{2} show that a grouping with two blocks
keeps a fraction of $U_\eps$, but this fraction decays as $\eps$ grows.
To bound the loss at a fixed privacy level, we allow any number of
blocks and turn an optimal staircase channel into a grouping by drawing high sets in proportion to their
weights in the linear program and assigning each symbol to the first
drawn set that contains it. We show that the fraction of $U_\eps$ that
this procedure keeps depends only on how fast the utility of an output
falls when its high set shrinks (Lemma~\ref{round}). When this utility
falls linearly, as for guessing under a uniform prior and for the total
variation information, the best grouping keeps at least a fraction
$C(\eps)$ of $U_\eps$ (Theorem~\ref{constthm}). This fraction
increases strictly with $\eps$, from $1/2$ in the limit of strong
privacy to $1-1/e$ in the limit of weak privacy
(Proposition~\ref{cprops}), and for guessing no larger fraction holds on
every instance (Proposition~\ref{upper}).
When the utility falls quadratically, as for the mutual information, the
best grouping keeps at least the fraction $(1-e^{-2})/2\approx0.432$ of
$U_\eps$ (Theorem~\ref{constthm} and Proposition~\ref{cprops}).
Already with three hypotheses and five symbols, it can lose more than a
tenth of $U_\eps$ (Proposition~\ref{pent}), and on an instance with six
hypotheses and fifteen symbols it keeps less than $0.799\,U_\eps$
(Proposition~\ref{cert}). A deterministic version of the procedure meets
these guarantees in polynomial time for guessing under a uniform prior,
and up to an additive error for each fixed $m$
(Theorem~\ref{detround}).

\subsection{Related Work}\label{sec:related}

\parhead{Private hypothesis selection}
Given a list of $m$ distributions, hypothesis selection asks for one
that is nearly as close to an unknown distribution as the best one in
the list. With the accuracy and the privacy level held fixed, the number
of samples it needs grows logarithmically in $m$ under central
differential privacy~\cite{bksw}. Under local privacy, Gopi et
al.~\cite{gopi} showed that it grows at least linearly in $m$ and gave
interactive algorithms that match this bound up to logarithmic factors.
Pour, Ashtiani and Asoodeh~\cite{pour} later removed these factors with
an algorithm that uses $O(\log\log m)$ rounds of interaction. For
$0<\eps<1$ and a fixed failure probability, its number of samples matches
the lower bound of Gopi et al. These works, like Pensia et
al.~\cite{pajl}, count samples and may report different samples through
different channels. We instead fix a single report and ask for the
channel with the largest utility and the cost of computing it. A single
report is the building block of the sample-based problems, but our
utilities are not sample complexities, and we do not claim results about
the number of reports needed to reach a given error.

\parhead{Utilities for several hypotheses}
Kairouz et al.~\cite{kov}, whose linear program we use, proposed
utilities for $m$ hypotheses that take the average or the smallest
$f$-divergence between the output distributions over all pairs of
hypotheses. When $f$ is twice differentiable at $1$ with $f''(1)>0$,
the average over pairs is locally quadratic. Near the reports that carry no
information, such a utility lies between two multiples of a quadratic
form, and Section~\ref{sec:tradeoffs} treats these utilities together
with the $f$-informations. DeGroot~\cite{degroot} took a different route
and defined the statistical information of an experiment as the expected
reduction in the uncertainty about the hypothesis from the prior to the
posterior, with uncertainty measured by a concave function $H$ of the
distribution of the hypothesis. Taking the entropy for $H$ gives the
mutual information, and taking $H(\boldsymbol\zeta)=1-\max_j\zeta_j$ gives the
gain in the probability of a correct guess that the report provides.
For a fixed prior $\vpi$, taking $H(\boldsymbol\zeta)=-\|\boldsymbol\zeta-\vpi\|_1$ gives
the total variation information, because the prior then has uncertainty
zero and each posterior has uncertainty equal to minus its $\ell_1$
distance from $\vpi$. Duchi, Khosravi and Ruan~\cite{dkr} showed that under any prior each
such measure is an $f$-divergence between the $m$ output distributions,
and that under a uniform prior every such $f$-divergence is one of these
measures. The utilities of this paper therefore include every measure of
statistical information, and our three running examples are measures of
this kind. The halfspace
structure of Theorem~\ref{halfspace} holds for every $f$-divergence between the $m$ output distributions, and so does the algorithm of Theorem~\ref{fixedalg} for every one whose
utility of a single output can be evaluated within any prescribed
accuracy in time polynomial in the number of bits of accuracy and the
length of its input. Exact evaluation is not needed, which matters for
the mutual information, whose values involve logarithms.

For growing $m$, the cost of computing the best channel depends on the
$f$-divergence. The problem is trivial when $H$ is constant, since every channel
then has utility zero, and it is NP-hard for the mutual information
(Theorem~\ref{cuthard}). Because of this difference, our results for growing $m$ use the properties that
distinguish the three classes of Fig.~\ref{fig:classes}, which are the number of actions for a decision problem, the order of contact for an
$f$-information, and the quadratic form for a locally quadratic utility.
The total variation information has two of these properties, because its
polyhedral $H$ makes it a decision problem with $2^m$ actions and it is
also an $f$-information with order of contact $1$. Since one utility can
have several properties, Sections~\ref{sec:tradeoffs}
and~\ref{sec:grouping} state each general result for the property that its proof uses, and each
running example inherits every result whose condition it satisfies.

\parhead{Optimal locally private channels}
Ghazi, Golowich, Kumar, Manurangsi and Zhang~\cite{rrprior} maximized the
probability of a correct guess when each hypothesis is a point mass.
This is the setting of label privacy, in which the observation is the
true label and the channel only has to report that label privately. In
our setting a symbol can have positive probability under several
hypotheses, so the observation is only evidence about the hypothesis,
and the channel must decide which part of this evidence to keep.
Nam, Park and Lee~\cite{npl} placed the reduction of Kairouz et al.\ in a
general framework for statistical decision problems under local privacy,
in which properties of the risk shrink the set of channels to be searched
and the optimal tradeoff is computed by vertex enumeration or linear
programming. Their framework covers testing between general hypotheses,
but the dimension of the set to be searched grows exponentially with the
alphabet size. They show that symmetry reduces this dimension, and we use
a symmetry argument of this kind to compute $U_\eps$ exactly for
symmetric instances. For general hypotheses, we describe the high sets of
optimal staircase channels by halfspaces (Theorem~\ref{halfspace}),
and we use this geometry to compute $U_\eps$ to any additive accuracy in
time polynomial in $k$ for each fixed $m$
(Theorem~\ref{fixedalg}). We show that, unless FPT${}={}$W[1], no algorithm
computes $U_\eps$ for a class of $f$-informations within an additive error
$\alpha$ in time bounded by a computable function of $m$ times a polynomial in the input
length and $1/\alpha$ (Theorem~\ref{wone}). For the mutual information, which belongs to this class,
we also show that exact computation is NP-hard at each fixed rational $e^\eps$ when
$k$ and $m$ both grow (Theorem~\ref{cuthard}).

\parhead{Matrix norms and quadratic programs}
Our approximation and hardness results for the $f$-informations rest on
the complexity of the $\infty\to p$ norm, which we described above as the
largest $\ell_p$ norm of the image of a sign vector under a matrix. For
$p=1$, computing this norm is the Grothendieck problem, which Alon and
Naor~\cite{an} approximated within any factor below $2\ln(1+\sqrt2)/\pi\approx0.561$ by
rounding a semidefinite relaxation. Under the Unique Games Conjecture,
approximating it within any factor larger than $1/K_G$ is
NP-hard~\cite{rs}, where $K_G$ is Grothendieck's constant and $1/K_G$
lies between $2\ln(1+\sqrt2)/\pi$ and $0.597$. Without the conjecture, the known NP-hardness
threshold is $2/\pi\approx0.637$~\cite[Thm.~1.3]{bggltn}, so the rounding and the
hardness do not meet at $p=1$. For $1<p<2$, Bhattiprolu, Ghosh,
Guruswami, Lee and Tulsiani gave a generalized Krivine
rounding~\cite{bggltk} and an NP-hardness threshold~\cite{bggltn}, and
a constant factor separates the two. For $p=2$, the $p$-th power of the
norm, which is the quantity our bounds use, is the maximum of a positive
semidefinite quadratic form over sign vectors. Nesterov~\cite{nesterov}
approximated this maximum within the factor $2/\pi$, and Bri\"et, Regev
and Saket~\cite{brs} proved that approximating it within any larger
factor is NP-hard, so the two thresholds meet at $p=2$.
For $p>2$, Bhaskara and Vijayaraghavan showed that no constant factor is
possible unless $\mathrm{P}=\mathrm{NP}$~\cite{bhv}. Our contribution here
is the reduction in both directions between channel design and these
norms.

\parhead{Quantization for mutual information}
Without privacy, it is NP-complete to find a quantizer with a given
number of cells that maximizes the mutual information with a hidden
variable~\cite{mg}. Bhatt, Nazer, Ordentlich and Polyanskiy~\cite{bnop}
showed that, when the hidden variable is binary and the mutual
information is small, a number of cells logarithmic in its inverse keeps a constant fraction of it. Bruno and Vaccaro~\cite{bv} proved that the information bottleneck
and the privacy funnel are NP-hard to compute and to approximate within
an additive error that is inverse polynomial in the alphabet size. In these problems the representation is
constrained by its number of cells or by the information it carries
about a second variable. Under local privacy the constraint is on ratios
of output probabilities, so every informative channel is randomized and
an optimal one need not be a grouping. Our NP-hardness result for the
mutual information holds at each fixed rational $e^\eps>1$, even
among groupings. The bounds on the cost of grouping in
Section~\ref{sec:grouping} answer a question
close to that of Bhatt et al., but against a different benchmark. They
measure the best quantizer with few cells against the mutual information
of the observation itself, while we compare the best grouping with the best
$\eps$-LDP channel at the same privacy level, so our bounds measure the
utility lost to grouping alone.

\subsection{Organization}\label{sec:org}
Before we answer the three questions, Section~\ref{sec:problem} defines the
model, the class of utilities and the benchmarks $U_\eps$ and $G_\eps$,
and it recalls the linear program of Kairouz et al.\ on which the later
sections build. Section~\ref{sec:fixed} answers \Qref{1} and gives the
algorithm for a fixed number of hypotheses. Section~\ref{sec:tradeoffs} answers \Qref{2}
when the number of hypotheses grows with the input, and
Section~\ref{sec:grouping} answers \Qref{3}. Sections~\ref{sec:tradeoffs}
and~\ref{sec:grouping} state their general results first and then apply
them to guessing, the total variation information and the mutual
information in Sections~\ref{sec:apply} and~\ref{sec:groupex}.
Section~\ref{sec:conclusion} summarizes the answers and discusses the
main open question. Appendices~\ref{app:problem} to~\ref{app:grouping} contain the
proofs for Sections~\ref{sec:problem} to~\ref{sec:grouping}, with one
appendix for each section.

\section{The Privacy--Utility Problem}\label{sec:problem}
Each of the three questions of Section~\ref{sec:intro} concerns the
largest utility that a locally private channel can attain. \Qref{1} asks about
the structure of the channels that attain it, \Qref{2} asks how it depends on
the privacy level and how well it can be computed, and \Qref{3} asks how much
of it is lost when the channel must group the symbols into blocks. To
make these questions precise for every $f$-divergence between the $m$
output distributions, we write the utility of a channel as a sum over its
outputs, in which each output contributes a convex and positively
homogeneous function of its probabilities under the $m$ hypotheses. We
then define
$U_\eps$ as the largest utility over all $\eps$-locally private channels
and $G_\eps$ as the largest utility over the groupings, so that \Qref{3} asks
how far $G_\eps$ can fall below $U_\eps$.

Because every output contributes separately and through a function of
this form, the linear program of Kairouz, Oh and Viswanath~\cite{kov},
which we recall in Section~\ref{sec:stair}, applies to all of these
utilities. Its optimal value is $U_\eps$, and it describes an optimal
channel and every grouping in the same terms, so the later sections can
use it to study both. We start with the model and the definition of the
utilities, and we prove the lemmas of this section in
Appendix~\ref{app:problem}.

\subsection{Channels and Utilities}\label{sec:utility}
In the model of Section~\ref{sec:intro}, the hypotheses are
distributions $\vp_1,\dots,\vp_m$ on the alphabet $[k]=\{1,\dots,k\}$, and
$\vpi=(\pi_1,\dots,\pi_m)$ is a prior on them. Nature draws an index $J$
from $\vpi$, and the participant observes a symbol $X$ drawn from $\vp_J$.
Instead of revealing $X$, the participant reports a symbol $Y$ drawn from
a channel $Q(y\mid x)$ with a finite output alphabet $\mathcal Y$. The
analyst knows $\vp_1,\dots,\vp_m$, $\vpi$ and $\mQ$ but sees only $Y$. To protect
$X$, we require that no output be much more likely after one observation
than after another.

\begin{definition}
Let $\eps>0$. A channel $\mQ$ is
\emph{$\eps$-locally differentially private}, or $\eps$-LDP, if $Q(y\mid x)\le e^\eps\,Q(y\mid x')$ for all $x,x'\in[k]$ and $y\in\mathcal Y$.
\end{definition}

We write $a=e^\eps-1$ throughout, so $a$ is close to zero when the privacy is
strong. The analyst learns about $J$ by comparing how likely the observed
output is under the $m$ hypotheses. Let $\mP$ be the $m\times k$ matrix with
rows $\vp_1,\dots,\vp_m$, and for an output $y$ let
$\vq_y=(Q(y\mid1),\dots,Q(y\mid k))$ be the corresponding column of the
channel. The vector $\vu(y)=\mP \vq_y\in\R^m$, with entries $u_j(y)=\sum_{x\in[k]}p_j(x)\,Q(y\mid x)$,
then lists the probabilities of $y$ under the hypotheses, and we call it
the \emph{likelihood vector} of $y$. Its prior average
$\bar u(y)=\vpi\cdot \vu(y)$ is the marginal probability of $y$. Whenever this probability is positive,
the posterior probability of hypothesis $j$ given $y$ is
$\pi_ju_j(y)/\bar u(y)$, so the likelihood vector determines everything
that the output says about $J$. Since $\sum_yQ(y\mid x)=1$ for every $x$
and each row of $\mP$ sums to one, the likelihood vectors of the outputs
sum to the all-ones vector $\ind$ of length $m$.

We therefore measure the value of an output by a function of its
likelihood vector. When this vector is a multiple of $\ind$, the output is
equally likely under every hypothesis and leaves the prior unchanged, so
its value should be zero. If we replace an output by two proportional
copies of it, the analyst learns nothing new, and the total value should
stay the same. If we instead merge two outputs into one, the analyst can
only lose information, and the total value should not increase. Positive homogeneity keeps the total unchanged under copying, and
subadditivity keeps it from increasing under merging, so we ask for both.

\begin{definition}\label{def:utility}
A \emph{per-report utility} is a function
$\mu:[0,\infty)^m\to(-\infty,+\infty]$ with $\mu(\vzero)=\mu(\ind)=0$ that is
finite at every strictly positive vector and \emph{sublinear}, which
means positively homogeneous and subadditive. The \emph{utility} of a
channel $\mQ$ is $V(\mQ)=\sum_{y\in\mathcal Y}\mu(\vu(y))$,
and the \emph{optimal utility} at privacy level $\eps$ is the supremum $U_\eps$ of $V(\mQ)$ over all $\eps$-LDP channels $\mQ$ with a finite output alphabet.
\end{definition}

The definition allows the value $+\infty$ for outputs that are possible
under one hypothesis and impossible under another, but a private channel
has no such outputs. The entries of a column $\vq_y$ of an $\eps$-LDP channel lie within
a factor $e^\eps$ of each other, so $\vu(y)$ is either zero or strictly positive,
and $V(\mQ)$ is finite. The optimal utility is nonnegative, because the
channel with a single output has utility $\mu(\ind)=0$. It is also
nondecreasing in $\eps$, because every $\eps$-LDP channel is
$\eps'$-LDP for $\eps'>\eps$.

On private channels, the utilities of Definition~\ref{def:utility} are
exactly the $f$-divergences between the $m$ output distributions in the
sense of Gy\"orfi and Nemetz~\cite{gn}, which is the class that we set out
to study in Section~\ref{sec:intro}. To see this, let $\vu$ be a strictly
positive vector. Homogeneity gives $\mu(\vu)=u_m\,f(u_1/u_m,\dots,u_{m-1}/u_m)$ with $f(\vv)=\mu(v_1,\dots,v_{m-1},1)$,
where $f$ is convex on $(0,\infty)^{m-1}$, because every sublinear function
is convex, and $f(1,\dots,1)=0$. Conversely, every convex $f$ with
$f(1,\dots,1)=0$ defines a per-report utility by this formula, extended to the boundary of the orthant by its limits along segments from
$\ind$. A per-report utility may take other values on the boundary, but
these values never enter the utility of a private channel, whose likelihood
vectors are zero or strictly positive. For $m=2$, the function $f$ depends on the single ratio $u_1/u_2$, and we
recover the $f$-divergences that Ghazi et al.\ optimize.

The condition $\mu(\ind)=0$ makes the utility of a channel its gain over a
report that carries no information. This condition costs no generality,
because adding a linear function to $\mu$ shifts the utility of every
channel by the same constant, as the next lemma shows.

\begin{lemma}\label{linear}
Let $\vl\in\R^m$. Then
$\sum_y\vl\cdot\vu(y)=\vl\cdot\ind$ for every channel. In particular, if
$\vl\cdot\ind=0$, the per-report utilities $\mu$ and $\mu+\vl\cdot\vu$ give every
channel the same utility.
\end{lemma}

If a sublinear function $\mu$ has $\mu(\ind)\ne0$, we can therefore
subtract the linear function $\mu(\ind)\,\vpi\cdot \vu$ from it. This gives a
per-report utility and lowers the utility of every channel by
$\mu(\ind)$, so the ranking of the channels stays the same. We use the
lemma again in Section~\ref{sec:tradeoffs} to choose, among the many
functions that give the same utility, the one that is easiest to analyze.

We follow three per-report utilities through the paper to illustrate the
three classes of Fig.~\ref{fig:classes}. In \emph{guessing}, the analyst names a
hypothesis with the largest posterior probability after each output and is
correct with probability $P_{\mathrm c}(\mQ)=\sum_{y\in\mathcal Y}\max_{1\le j\le m}\pi_j\,u_j(y)$.
Without the report, the best guess is correct with probability
$\pi_{\max}=\max_j\pi_j$. The gain $P_{\mathrm c}(\mQ)-\pi_{\max}$ is the
utility of $\mu_{\mathrm{guess}}(\vu)=\max_{1\le j\le m}\pi_ju_j-\pi_{\max}\,\bar u$ with $\bar u=\vpi\cdot \vu$,
because the marginal probabilities $\bar u(y)$ sum to one. Under a
uniform prior, this function simplifies to
$\mu_{\mathrm{guess}}(\vu)=(\max_ju_j-\bar u)/m$.

Guessing uses only the most probable hypothesis after each output. The
\emph{total variation information} takes all the hypotheses into account. It is the prior average of the
$\ell_1$ distance between the output distribution under a hypothesis and
the marginal output distribution, so it is large when the report depends
strongly on the hypothesis. The $\ell_1$ distance is twice the total
variation distance, which gives this information its name, and the average
is the utility of $\mu_{\mathrm{TV}}(\vu)=\sum_{j=1}^m\pi_j\,|u_j-\bar u|$.

The \emph{mutual information} $I(J;Y)$ replaces the $\ell_1$ distance in
this average by the relative entropy, and it equals the expected reduction
in the entropy of $J$ that results from seeing $Y$. It is given by $I(J;Y)=\sum_{y\in\mathcal Y}\sum_{j:\,\pi_j>0}\pi_j\,u_j(y)\log(u_j(y)/\bar u(y))$,
so it is the utility of $\mu_{\mathrm{MI}}(\vu)=\sum_{j:\,\pi_j>0}\pi_ju_j\log(u_j/\bar u)$.
Both sums leave out the hypotheses of prior probability zero, because these
hypotheses do not affect the mutual information. For the others, $\bar u=0$
forces $u_j=0$, and we then set $\mu_{\mathrm{MI}}(\vu)=0$. We take logarithms to base $e$,
so the mutual information is measured in nats.

The next lemma confirms that the three functions are per-report utilities
and records when they are nonnegative. Subadditivity makes the
utility of a whole channel nonnegative, but the value of a single output
can be negative, and some of our bounds, beginning with
Lemma~\ref{pairs}, need every output to have a nonnegative value.

\begin{lemma}[Properties of the examples]\label{scores}
The functions $\mu_{\mathrm{guess}}$, $\mu_{\mathrm{TV}}$ and
$\mu_{\mathrm{MI}}$ are per-report utilities. For the total variation
information and the mutual information under every prior, and for
guessing under a uniform prior, $\mu(\vu)\ge0$ for every $\vu$.
\end{lemma}

Guessing under a nonuniform prior is the exception, because an output can
make the most probable hypothesis less probable and still leave it the best
guess. After such an output, the best guess is correct with probability
less than $\pi_{\max}$, so the output has a negative value, and
Section~\ref{sec:round} shows how such values affect groupings. With the
utilities defined, we turn to the channels that maximize them.

\subsection{Staircase Channels and the Linear Program}\label{sec:stair}
By Definition~\ref{def:utility}, the optimal utility $U_\eps$ is the
supremum of the utility $V(\mQ)$ over all $\eps$-LDP channels $\mQ$, which may
have any finite number of outputs. Kairouz, Oh and Viswanath~\cite{kov} showed that
it is enough to consider channels whose columns have one simple form, and
that the best channel of this form solves a linear program. We recall
their argument here, because the later sections study $U_\eps$ through the
solutions of this program.

\parhead{Staircase outputs}
Following Kairouz et al.\ and Ghazi et al.~\cite{spr}, we call an output
$y$ \emph{staircase} if its column has the form $\vq_y=\theta_y\,\vc_\sS$ with $\vc_\sS=\ind+a\ind_\sS$,
for some weight $\theta_y>0$ and some $\sS\subseteq[k]$, where $\ind$ here
has length $k$ and $\ind_\sS$ is the indicator vector of $\sS$. Since $a=e^\eps-1$,
the channel reports $y$ with probability $e^\eps\theta_y$ when $X$ lies in $\sS$
and with the smaller probability $\theta_y$ otherwise, and we call $\sS$ the
\emph{high set} of the output. When $\sS$ is neither empty nor all of $[k]$, the column takes both values,
and their ratio is exactly the factor $e^\eps$ that privacy allows. When $\sS$ is
empty or equal to $[k]$, the column is constant and the output carries no
information about $X$. A staircase output thus satisfies the privacy
constraint for every $\sS$.

The columns of an $\eps$-LDP channel need not have this form, because
privacy only requires the entries of each column to lie within a factor $e^\eps$
of each other. However, we can split any output into staircase outputs
without lowering the utility of the channel, as we now show. An output whose column is zero never occurs and
contributes $\mu(\vzero)=0$, so we first remove all such outputs. Let $\vq_y$ be
one of the remaining columns, and let $q_{\min}$ be its smallest entry, which is
positive by the privacy constraint. The vector $\vq_y/q_{\min}$ then lies in the cube $[1,e^\eps]^k$. The
vertices of this cube are the vectors $\vc_\sS$, so
$\vq_y=\sum_{\sS}q_{\min}\xi_{\sS}\vc_\sS$ for some weights $\xi_\sS\ge0$ that sum to one.
We replace $y$ by one output with column $q_{\min}\xi_{\sS}\vc_\sS$ for each $\sS$ with
$\xi_\sS>0$. The new columns add up to $\vq_y$ and satisfy the privacy constraint, so the
result is again an $\eps$-LDP channel, and sublinearity gives $\mu(\mP \vq_y)\le\sum_{\sS\subseteq[k]}q_{\min}\xi_\sS\,\mu(\mP \vc_\sS)$.
The left side is the value of $y$, and the right side is the total value of
the outputs that replace it, so the utility of the channel does not
decrease. This is what we should expect, because merging the new outputs
gives back $y$, and we required in Section~\ref{sec:utility} that merging
outputs never increase their total value. Splitting every output in this
way gives a channel whose outputs are all staircase, which we call a
\emph{staircase channel}, and its utility is at least that of the original
channel.

\parhead{The program}
We can therefore compute $U_\eps$ by maximizing over staircase channels
alone, and such a channel is determined by
the high sets and the weights of its outputs. To write its utility in these terms, we use
$\mP\ind=\ind$ to obtain the likelihood vector $\vu_\sS=\mP \vc_\sS=\ind+a\,\mP\ind_\sS$ of the column $\vc_\sS$.
Its entries $u_{\sS,j}=1+a\,p_j(\sS)$ all lie in $[1,e^\eps]$. We write $\mu_\sS=\mu(\vu_\sS)$ and $\bar u_\sS=\vpi\cdot \vu_\sS=1+a\,\bar p(\sS)$,
where $\bar\vp=\sum_j\pi_j\vp_j$ is the distribution of $X$, and call $\mu_\sS$
the \emph{column utility} of $\sS$. By homogeneity, a staircase output with
high set $\sS$ and weight $\theta_y$ contributes $\theta_y\mu_\sS$ to the
utility, and its marginal probability is $\theta_y\bar u_\sS$. Outputs with
the same high set have proportional columns, so we can merge them without
changing the utility, and we let $\theta_\sS\ge0$ be the total weight that
the channel places on $\sS$. Since staircase outputs always satisfy the privacy constraint, the only
other requirement is that the probabilities $Q(y\mid x)$ sum to one over
$y$ for every symbol $x$. This requirement and the utility are both linear
in the weights, so $U_\eps$ is the value of the linear program
\begin{equation}\label{lp}
U_\eps=\max_{\vtheta\ge0}\ \sum_{\sS\subseteq[k]}\theta_\sS\,\mu_\sS
\quad\text{subject to}\quad
\sum_{\sS\subseteq[k]}\theta_\sS\,\vc_\sS=\ind .
\end{equation}
The maximum is attained, because the objective is linear with finite
coefficients $\mu_\sS$ and the feasible set is closed and bounded, since the
constraint keeps every weight at most one. An optimal channel therefore
exists, and we
can take it to be a staircase channel.

\parhead{Coverage}
The constraint of the linear program also determines how often each symbol
appears in the high sets. For a symbol $x$, it reads
$\thtot+a\sum_{\sS\ni x}\theta_\sS=1$, where $\thtot=\sum_\sS\theta_\sS$ is the total weight.
The high sets that contain $x$ thus have total weight $(1-\thtot)/a$, which is
the same for every symbol. Since $\vtheta=\vzero$ is not feasible, $\thtot$ is positive, and the
normalized weights $w_\sS=\theta_\sS/\thtot$ form a probability distribution on the
high sets. A high set drawn from this distribution contains every symbol
with the same probability
\begin{equation}\label{coverage}
q=\frac{1-\thtot}{a\thtot},\qquad\text{so that}\qquad \thtot=\frac1{1+aq}\quad\text{and}\quad\theta_\sS=\frac{w_\sS}{1+aq}.
\end{equation}
We call $q$ the \emph{coverage} of the solution. Conversely, let $\vw$ be a
probability distribution on the subsets of $[k]$ such that a set drawn
from $\vw$ contains every symbol with the same probability $q$. Then
$\sum_{\sS}w_{\sS}\vc_\sS=(1+aq)\ind$, and $\vtheta=\vw/(1+aq)$ is a feasible solution.
Feasible solutions therefore correspond one to one to random high sets that
contain every symbol with the same probability. We optimize over such
random sets in Section~\ref{sec:lead}, and we draw from them to build
groupings in Section~\ref{sec:round}.

\subsection{Groupings and First Bounds}\label{sec:groups}
The high sets of a solution of the linear program~\eqref{lp} may overlap,
because the constraint only requires them to cover every symbol equally.
For two hypotheses this overlap is unnecessary, because Ghazi et
al.~\cite{spr} showed that some grouping is optimal. Recall from
Section~\ref{sec:intro} that a \emph{grouping} divides $[k]$ into disjoint
blocks $\sB_1,\dots,\sB_s$ and applies randomized response~\cite{warner} to the
label of the block that contains $X$. It reports this block with
probability $e^\eps/(e^\eps+s-1)$ and each of the other $s-1$ blocks with probability
$1/(e^\eps+s-1)$. The output for the block $\sB_t$ is therefore staircase with
high set $\sB_t$ and weight $1/(e^\eps+s-1)=1/(a+s)$, and the utility of a
grouping $\mQ$ with these blocks is
\begin{equation}\label{groupval}
V(\mQ)=\frac1{a+s}\sum_{t=1}^s\mu_{\sB_t}.
\end{equation}
There are finitely many partitions of $[k]$, so we can define the utility
of the best grouping as the maximum $G_\eps$ of $V(\mQ)$ over all groupings $\mQ$.
Every grouping is $\eps$-LDP because its outputs are staircase, and the
grouping with a single block carries no information and has utility zero,
so $0\le G_\eps\le U_\eps$. When
$U_\eps>0$, the ratio $G_\eps/U_\eps$ is the fraction of the optimal
utility that the best grouping retains. In this notation, the result of Ghazi et al.\ is that $G_\eps=U_\eps$ for
every per-report utility when $m=2$, and they showed that the blocks of an
optimal grouping can be taken to be contiguous in the order of the
likelihood ratio $p_1(x)/p_2(x)$.

For three or more hypotheses, $G_\eps$ can be smaller than $U_\eps$, as we
show in Section~\ref{sec:grouping}. The next lemma shows that this
difference comes entirely from overlapping high sets.

\begin{lemma}[Disjoint high sets]\label{disjoint}
Let $\vtheta$ be a feasible solution of~\eqref{lp}, and suppose that the
nonempty sets $\sS$ with $\theta_\sS>0$ are pairwise disjoint. Then the utility
of $\vtheta$ is at most $G_\eps$.
\end{lemma}

The lemma holds because disjoint sets can cover every symbol equally only
if they partition the alphabet and have equal weights. If the channel has at
least one nonempty high set, it is therefore a grouping, apart from an
output that carries no information, and otherwise its utility is zero. A staircase channel with a larger utility than the best grouping must thus have overlapping high sets, and the gap between $G_\eps$ and
$U_\eps$ is the utility that is lost when the high sets are not allowed to
overlap.

Section~\ref{sec:grouping} studies this loss in detail. For nonnegative
utilities, we can already obtain a first bound on it by combining an upper
bound on $U_\eps$ with a lower bound on $G_\eps$. We start with the upper
bound, which holds for every per-report utility and which several later
proofs use. In a feasible solution of~\eqref{lp}, the
output with high set $\sS$ has marginal probability $\theta_\sS\bar u_\sS$ and
contributes $\theta_\sS\mu_\sS$ to the utility, so the ratio $\mu_\sS/\bar u_\sS$
is its utility per unit of probability. Since the marginal probabilities of
the outputs sum to one, the utility of the channel is a weighted average of
these ratios and is at most the largest of them.

\begin{lemma}[Ratio bound]\label{ratio}
Every feasible $\vtheta$ in~\eqref{lp} satisfies
$\sum_\sS\theta_\sS\bar u_\sS=1$, and therefore $U_\eps\le\max_{\sS\subseteq[k]}\mu_\sS/\bar u_\sS$.
\end{lemma}

Equality holds exactly when some feasible solution uses only high sets with
the largest ratio. The inequality can be strict, because it may be
impossible to cover every symbol equally with these sets alone.
Lemma~\ref{symm} in Section~\ref{sec:groupex} shows that equality holds when
permutations that leave the problem unchanged can take any symbol to any
other.

For the lower bound on $G_\eps$, we use the groupings with two blocks, which
are the simplest groupings that carry information.
By~\eqref{groupval}, the grouping with blocks $\sS$ and
$\bar \sS=[k]\setminus \sS$ has utility $(\mu_\sS+\mu_{\bar \sS})/(a+2)$. If
$\mu\ge0$, this utility is at least $\mu_\sS/(a+2)$, while the ratio bound and
$\bar u_\sS\ge1$ show that $U_\eps$ is at most the largest $\mu_\sS$.

\begin{lemma}[Two-block bound]\label{pairs}
Let $\mu\ge0$ be a per-report utility. Then
\[
\frac1{a+2}\max_{\sS\subseteq[k]}\bigl(\mu_\sS+\mu_{\bar \sS}\bigr)\ \le\ G_\eps\ \le\ U_\eps\ \le\ \max_{\sS\subseteq[k]}\mu_\sS\ \le\ \max_{\sS\subseteq[k]}\bigl(\mu_\sS+\mu_{\bar \sS}\bigr).
\]
\end{lemma}

The best grouping with two blocks thus keeps at least the fraction
$1/(a+2)$ of the optimal utility, and this fraction tends to one half as
$\eps\to0$. The three questions of Section~\ref{sec:intro} remain open,
however. For \Qref{1}, the lemma does not describe the high sets of an optimal
channel. For \Qref{2}, it determines $U_\eps$ only within a factor of $a+2$, and
its bounds require a maximum over all $2^k$ subsets of the alphabet. For
\Qref{3}, the guaranteed fraction $1/(a+2)$ tends to zero as $\eps$ grows,
although the best grouping may keep much more. Sections~\ref{sec:fixed},
\ref{sec:tradeoffs} and~\ref{sec:grouping} answer the three
questions in turn.

\section{Geometry and Computation for a Fixed Number of Hypotheses}\label{sec:fixed}
The linear program~\eqref{lp} has one variable for each of the $2^k$
subsets of the alphabet. For two hypotheses most of them are unnecessary,
because Ghazi et al.~\cite{spr} showed that some optimal channel uses only
high sets that are contiguous in likelihood-ratio order. With three or more
hypotheses the symbols have no such order, and \Qref{1} of
Section~\ref{sec:intro} asks what describes the optimal high sets in its
place. This section answers the question through the dual of the linear
program, which puts a price on each symbol. At optimal prices, every high
set of every optimal staircase channel is a halfspace in a space that
combines the likelihood ratios with the prices, up to ties. The same
geometry gives an algorithm that computes $U_\eps$ within any additive error
$\alpha$ in time polynomial in $k$ and $\log(1/\alpha)$ when $m$ is fixed and
the per-report utility can be evaluated efficiently, and
Section~\ref{sec:grouping} uses this algorithm to compute groupings with a
guaranteed utility. The degree of this polynomial grows with $m$. We end the
section by asking whether another algorithm can keep the degree independent of
$m$. Decision problems whose number of actions is bounded by a function of $m$
allow this, whereas a class of $f$-informations does not unless
FPT${}={}$W[1].

\subsection{The High Sets of an Optimal Channel}\label{sec:highsets}
For two hypotheses, the ratio $p_1(x)/p_2(x)$ determines the posterior of
the hypothesis given $X=x$, so symbols with equal ratios carry the same
information about the hypothesis. To see what plays this role for $m$ hypotheses,
let $\vp(x)=(p_1(x),\dots,p_m(x))$ be the column of $\mP$ at $x$, that is, the
vector of the probabilities of $x$ under the hypotheses. When
$\bar p(x)>0$, the posterior given $X=x$ is $(\pi_jL_j(x))_j$, where $\vL(x)=\vp(x)/\bar p(x)\in\R^m$
divides $\vp(x)$ by the scalar $\bar p(x)=\vpi\cdot\vp(x)$ and is called the
\emph{likelihood-ratio vector} of $x$. These vectors satisfy
$\vpi\cdot \vL(x)=1$. For $m=2$ and a prior with positive entries, this
identity leaves one free coordinate, and the symbols can be sorted by it.
For $m\ge3$ it leaves $m-1$ free coordinates, and no single order of the
symbols captures them.

We therefore look for another rule that determines which symbols belong to
a high set of an optimal channel. Adding $x$ to the high set of an output
raises the probability of this output when $X=x$, which changes the
utility of the output. The probabilities of all outputs given $X=x$ sum to
one, however, so less probability remains for the other outputs. The
change in utility has to be weighed against the probability taken from the
other outputs, and the dual of~\eqref{lp} puts a price on this probability. The dual is the linear program
\begin{equation}\label{dual}
\min_{\vnu\in\R^k}\ \sum_{x\in[k]}\nu_x\quad\text{subject to}\quad
\vnu\cdot \vc_\sS\ge\mu_\sS\ \text{ for every }\sS\subseteq[k],
\end{equation}
where $\nu_x$ is the price of one unit of the probability that the
constraint of~\eqref{lp} at $x$ distributes among the outputs. A price can
be negative, because this constraint is an equality. At the prices $\vnu$, a
column $\vc_\sS$ costs $\vnu\cdot \vc_\sS$, and the constraints of~\eqref{dual}
require that no column be worth more than it costs. The smallest total
price equals $U_\eps$ by linear programming duality.

We call a high set $\sS$ \emph{active} in a solution $\vtheta$ of~\eqref{lp}
if $\theta_\sS>0$. By complementary slackness, every high set that is active
in an optimal solution is worth exactly what it costs at optimal prices.
No other column is worth more than it costs, so an active high set
maximizes the difference $\mu_\sS-\vnu\cdot \vc_\sS$ over all subsets $\sS$. The cost
$\vnu\cdot \vc_\sS$ is a sum with one term for each symbol, but the column utility
$\mu_\sS=\mu(\mP\vc_\sS)$ is not, so this maximization does not yet decide the
membership of one symbol at a time. To separate the symbols, we replace
$\mu$ by a linear function. Since $\mu$ is convex, it has a subgradient $\vg$
at $\vu_\sS$, and sublinearity gives $\mu(\vv)\ge \vg\cdot \vv$ for every nonnegative
vector $\vv$, with equality at $\vv=\vu_\sS$. When $\vg\cdot \vv$ replaces $\mu(\vv)$,
the difference between utility and cost stays the same at $\vc_\sS$ and does
not increase at any other column, so $\vc_\sS$ still maximizes it. The
difference is now $\vg\cdot \mP\vc-\vnu\cdot \vc=\sum_{x\in[k]}(\vg\cdot \vp(x)-\nu_x)c_x$
for a column $\vc\in\{1,e^\eps\}^k$, and each symbol has a term of its own. Because
$\vc_\sS$ maximizes this sum, it has $c_x=e^\eps$, which puts $x$ in $\sS$, when
$\vg\cdot \vp(x)$ exceeds the price of $x$, and it has $c_x=1$ when
$\vg\cdot \vp(x)$ is below the price. The next theorem states this rule, and
its proof is in Appendix~\ref{app:fixedm}.

\begin{theorem}[Halfspace structure]\label{halfspace}
Let $\mu$ be a per-report utility, let $\vtheta$ be an optimal solution
of~\eqref{lp}, let $\vnu$ be an optimal solution of its dual~\eqref{dual}, and
let $\sS$ be active in $\vtheta$. Then $\mu$ has a subgradient $\vg\in\R^m$ at
$\vu_\sS$ such that
\begin{equation}\label{halfrule}
\{x:\ \vg\cdot \vp(x)>\nu_x\}\ \subseteq\ \sS\ \subseteq\ \{x:\ \vg\cdot \vp(x)\ge \nu_x\}.
\end{equation}
Consequently, among the symbols with $\bar p(x)>0$, the set $\sS$ contains
every symbol whose point $(\vL(x),\,\nu_x/\bar p(x))\in\R^{m+1}$
lies strictly below the hyperplane $\{(\vL,t):t=\vg\cdot \vL\}$ and no symbol
whose point lies strictly above it.
\end{theorem}

\begin{figure}[!t]
\centering
\begin{tikzpicture}
\begin{axis}[name=two,width=0.38\linewidth,height=0.33\linewidth,
  title={(a) two hypotheses},title style={font=\small},
  xmin=0.25,xmax=1.7,ymin=-0.075,ymax=0.185,
  xlabel={likelihood ratio $L_1(x)=p_1(x)/\bar p(x)$},
  ylabel={relative price $\nu_x/\bar p(x)$},
  label style={font=\footnotesize},tick label style={font=\scriptsize},
  xtick={0.4,0.8,1.2,1.6},ytick={-0.05,0,0.05,0.1,0.15},
  yticklabel style={/pgf/number format/fixed,/pgf/number format/precision=2},scaled y ticks=false,
  axis lines=left,clip=true]
\addplot[blue!70!black,thick,domain=0.25:1.7,samples=2] {0.322103-0.400091*x};
\addplot[orange!80!black,thick,dashed,domain=0.25:1.7,samples=2] {0.005304-0.005318*x};
\addplot[teal!70!black,thick,densely dotted,domain=0.25:1.7,samples=2] {-0.448059+0.378188*x};
\addplot[only marks,scatter,scatter src=explicit symbolic,
  scatter/classes={1={mark=*,blue!70!black},2={mark=square*,orange!80!black},3={mark=triangle*,mark size=2.8pt,teal!70!black}}]
  table[x=r,y=t,meta=out,col sep=comma]{figdata/halfspace.csv};
\node[font=\scriptsize,blue!60!black,anchor=west] at (axis cs:0.46,0.155) {output 1};
\node[font=\scriptsize,orange!60!black,anchor=north] at (axis cs:1.5,-0.004) {output 2};
\node[font=\scriptsize,teal!60!black,anchor=east] at (axis cs:1.6,0.168) {output 3};
\end{axis}
\begin{axis}[at={(two.south east)},anchor=south west,xshift=8.5mm,yshift=-4mm,
  name=three,width=0.375\linewidth,height=0.35\linewidth,view={64}{13},hide axis,clip=false,
  xmin=0,xmax=1,ymin=0,ymax=0.87,zmin=-0.06,zmax=0.23]
\addplot3[draw=black!45,fill=black!6] coordinates {(0,0,-0.06)(1,0,-0.06)(0.5,0.866,-0.06)} -- cycle;
\addplot3[only marks,mark=none,black!60,densely dotted,error bars/.cd,z dir=minus,z explicit,error mark=none]
  table[x=a,y=b,z=t,z error expr=\thisrow{t}-\thisrow{floor},col sep=comma]{figdata/halfspace3.csv};
\addplot3[teal!70!black,thick,densely dotted,fill=teal,fill opacity=0.2] table[x=a,y=b,z=t,col sep=comma]{figdata/halfspace3_plane3.csv} -- cycle;
\addplot3[blue!70!black,thick,fill=blue,fill opacity=0.2] table[x=a,y=b,z=t,col sep=comma]{figdata/halfspace3_plane1.csv} -- cycle;
\addplot3[orange!80!black,thick,dashed,fill=orange,fill opacity=0.2] table[x=a,y=b,z=t,col sep=comma]{figdata/halfspace3_plane2.csv} -- cycle;
\addplot3[only marks,mark=none,blue!70!black,error bars/.cd,z dir=plus,z explicit,error mark=-,error mark options={blue!70!black,mark size=1.5pt}]
  table[x=a,y=b,z=t,z error expr=\thisrow{top}-\thisrow{t},col sep=comma,restrict expr to domain={\thisrow{out}}{1:1}]{figdata/halfspace3.csv};
\addplot3[only marks,mark=none,orange!80!black,error bars/.cd,z dir=plus,z explicit,error mark=-,error mark options={orange!80!black,mark size=1.5pt}]
  table[x=a,y=b,z=t,z error expr=\thisrow{top}-\thisrow{t},col sep=comma,restrict expr to domain={\thisrow{out}}{2:2}]{figdata/halfspace3.csv};
\addplot3[only marks,mark=none,teal!70!black,error bars/.cd,z dir=plus,z explicit,error mark=-,error mark options={teal!70!black,mark size=1.5pt}]
  table[x=a,y=b,z=t,z error expr=\thisrow{top}-\thisrow{t},col sep=comma,restrict expr to domain={\thisrow{out}}{3:3}]{figdata/halfspace3.csv};
\addplot3[only marks,scatter,scatter src=explicit symbolic,
  scatter/classes={1={mark=*,blue!70!black},2={mark=square*,orange!80!black},3={mark=triangle*,mark size=2.8pt,teal!70!black}}]
  table[x=a,y=b,z=t,meta=out,col sep=comma]{figdata/halfspace3.csv};
\node[font=\scriptsize,blue!60!black,anchor=south] at (axis cs:0,0,0.2268) {output 1};
\node[font=\scriptsize,orange!60!black,anchor=south] at (axis cs:1,0,0.2268) {output 2};
\node[font=\scriptsize,teal!60!black,anchor=south] at (axis cs:0.5,0.866,0.2268) {output 3};
\node[font=\scriptsize,anchor=north east,xshift=9pt,yshift=-1pt] at (axis cs:0,0,-0.06) {$(3,0,0)$};
\node[font=\scriptsize,anchor=north] at (axis cs:1,0,-0.06) {$\vL=(0,3,0)$};
\node[font=\scriptsize,anchor=north west,xshift=-9pt,yshift=-1pt] at (axis cs:0.5,0.866,-0.06) {$(0,0,3)$};
\draw[-stealth] (axis cs:-0.07,-0.04,-0.06)--(axis cs:-0.07,-0.04,0.2)
  node[midway,rotate=90,anchor=south,font=\footnotesize] {relative price};
\end{axis}
\begin{axis}[name=top,at={(three.east)},anchor=west,xshift=5mm,hide axis,clip=false,axis equal image,
  width=0.32\linewidth,xmin=0,xmax=1,ymin=0,ymax=0.87]
\addplot[teal!70!black,fill=teal,fill opacity=0.2] table[x expr=0.5*\thisrow{a}+0.8660254*\thisrow{b},y expr=0.8660254-0.8660254*\thisrow{a}+0.5*\thisrow{b},col sep=comma]{figdata/halfspace3_plane3.csv} -- cycle;
\addplot[blue!70!black,fill=blue,fill opacity=0.2] table[x expr=0.5*\thisrow{a}+0.8660254*\thisrow{b},y expr=0.8660254-0.8660254*\thisrow{a}+0.5*\thisrow{b},col sep=comma]{figdata/halfspace3_plane1.csv} -- cycle;
\addplot[orange!80!black,fill=orange,fill opacity=0.2] table[x expr=0.5*\thisrow{a}+0.8660254*\thisrow{b},y expr=0.8660254-0.8660254*\thisrow{a}+0.5*\thisrow{b},col sep=comma]{figdata/halfspace3_plane2.csv} -- cycle;
\addplot[only marks,scatter,scatter src=explicit symbolic,
  scatter/classes={1={mark=*,blue!70!black},2={mark=square*,orange!80!black},3={mark=triangle*,mark size=2.8pt,teal!70!black}}]
  table[x expr=0.5*\thisrow{a}+0.8660254*\thisrow{b},y expr=0.8660254-0.8660254*\thisrow{a}+0.5*\thisrow{b},col sep=comma,meta=out]{figdata/halfspace3.csv};
\node[font=\scriptsize,anchor=south west,xshift=-9pt] at (axis cs:0,0.866) {$(3,0,0)$};
\node[font=\scriptsize,anchor=south east,xshift=9pt] at (axis cs:1,0.866) {$(0,0,3)$};
\node[font=\scriptsize,anchor=north] at (axis cs:0.5,0) {$\vL=(0,3,0)$};
\node[font=\scriptsize,blue!60!black,anchor=east] at (axis cs:0.16,0.5) {output 1};
\node[font=\scriptsize,orange!60!black,anchor=west] at (axis cs:0.66,0.2) {output 2};
\node[font=\scriptsize,teal!60!black,anchor=west] at (axis cs:0.84,0.5) {output 3};
\end{axis}
\path (two.north) node (ta) [font=\small,anchor=south,yshift=5pt,opacity=0] {(a)};
\node[font=\small] at (ta-|three.center) {(b) three hypotheses};
\node[font=\small] at (ta-|top.center) {(c) panel (b) from above};
\end{tikzpicture}
\caption{Theorem~\ref{halfspace} for two and for three hypotheses. Each
point is a symbol $x$ at optimal prices, and its height is the relative price
$\nu_x/\bar p(x)$. The high set of an output consists of the two symbols that lie
below its line or plane, which have the same color. The utility is the mutual
information with a uniform prior. (a)~Each line is the set $t=\vg\cdot\vL$ for one
output, with $e^\eps=10$, $\vp_1=(2,3,4,4,8,8)/29$ and $\vp_2=(7,6,4,3,3,2)/25$. (b)~The
vectors $\vL(x)$ lie in the gray triangle with corners $(3,0,0)$, $(0,3,0)$ and
$(0,0,3)$. Each plane is the set $t=\vg\cdot\vL$ for one output and is drawn only
where it is the highest of the three. At the four symbols of the other
outputs it passes below the points. A dotted segment connects each point to its
vector $\vL(x)$, and a solid segment connects it to the plane above it. Here $e^\eps=3$,
$\vp_1=(8,4,4,1,4,1)/22$, $\vp_2=(4,1,8,4,4,1)/22$ and
$\vp_3=(4,1,4,1,8,4)/22$. (c)~The planes and points
of~(b) seen from above. The triangle is divided into the parts on which each
plane is the highest, and two planes have equal height on the line between
their parts.}\label{fig:halfspace}
\end{figure}
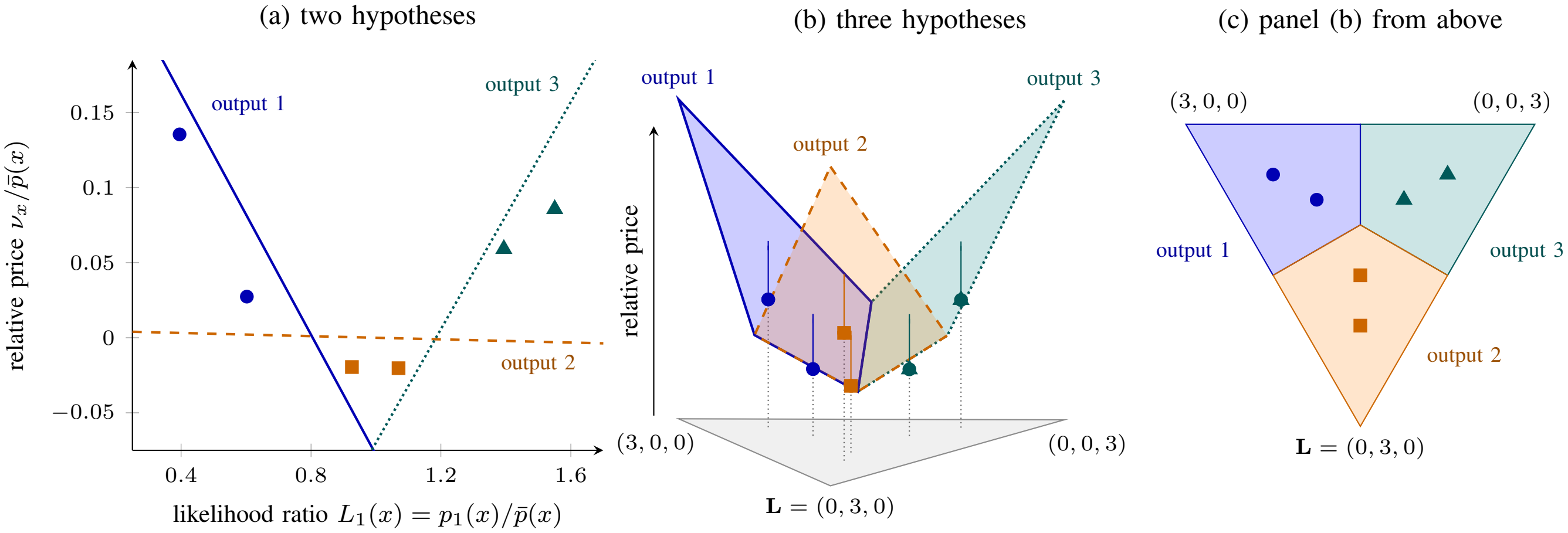

The extra coordinate $\nu_x/\bar p(x)$ is the price of the symbol relative to
its marginal probability, and $\sS$ contains a symbol whenever the
weighted likelihood ratio $\vg\cdot \vL(x)$ exceeds this relative price. The
theorem leaves open only the symbols whose points lie on the hyperplane,
at which the weighted likelihood ratio equals the relative price. Their
membership cannot be chosen freely, however, because the constraints
of~\eqref{lp} require the probabilities of all outputs given a symbol to sum to
one and thereby tie the high sets of different outputs together. The prices are the same for all
outputs, while the vector $\vg$ depends on the output. Up to ties, the high
sets of an optimal staircase channel are therefore described by one set of
points, which represents the symbols, and by one hyperplane for each
output.

For two hypotheses, $\vL(x)$ has a single free coordinate, so the points lie in
a plane and the hyperplanes become lines. Fig.~\ref{fig:halfspace}(a) shows an
optimal channel with three outputs for six symbols. The line of the first
output lies above the two symbols with the smallest likelihood ratios, the
line of the second output lies above the two in the middle, and the line of
the third output lies above the two with the largest. For three hypotheses,
$\vL(x)$ has two free coordinates, so the points lie in three-dimensional space
and the hyperplanes become planes. Under a uniform prior, the vectors $\vL(x)$
lie in the triangle of nonnegative vectors whose entries sum to three, and the
relative price is the height above this triangle.
Fig.~\ref{fig:halfspace}(b) shows an optimal channel for such an instance,
again with three outputs for six symbols. Each corner of the triangle belongs
to one hypothesis, and the plane of each output lies above the two symbols
whose probability is largest under one of the hypotheses. The three pairs surround the
center of the triangle, so the outputs cannot be sorted from smallest to
largest as in~(a), but the rule that decides which symbols belong to a high
set is the same.

\parhead{Relation to ordered blocks and quantizers}
For two hypotheses, Theorem~\ref{halfspace} complements the result of Ghazi
et al. They showed that some optimal channel has contiguous high sets,
whereas the theorem describes the high sets of every optimal staircase
channel. It does not by itself imply that these sets are contiguous. The
symbols below a line are contiguous in likelihood-ratio order when the
relative price is a convex function of the likelihood ratio, but the
theorem does not guarantee this convexity.

For more hypotheses, the theorem is the private counterpart of a family of
quantizers that Tsitsiklis~\cite[Sec.~V]{tsitsiklis} studied without privacy.
Tsitsiklis showed that the quantizers of this family come arbitrarily close to the optimum
of every continuous criterion that is convex in the output distributions under
the hypotheses. Each of them gives every output a linear function of the
likelihood-ratio vector and assigns an observation to the
output whose function is largest, so it partitions the space of
likelihood-ratio vectors into one cell for each output. Cells of this kind also
appear in our example when the
planes of Fig.~\ref{fig:halfspace}(b) are seen from above, as in
Fig.~\ref{fig:halfspace}(c). The planes divide the triangle into three cells,
and the cell of an output contains the vectors $\vL$ at which its plane is the
highest. Every symbol of this instance lies below exactly one plane, which is
then the highest plane at the symbol, so the high set of an output consists of
the symbols in its cell. In general, however, local privacy gives each output
a halfspace in place of a cell, and the halfspaces of different outputs may
overlap. A symbol can then lie below several planes, and its relative price,
which the view from above omits, decides which planes lie above the symbol.
Proposition~\ref{pent} of Section~\ref{sec:grouping} gives an instance with
three hypotheses in which no grouping is optimal. Lemma~\ref{disjoint}
bounds the utility of every channel whose high sets are pairwise disjoint by
the best utility of a grouping, so every optimal staircase channel of this
instance has overlapping high sets.

Theorem~\ref{halfspace} takes the optimal prices as given, so it does not
yet produce a channel. To find the prices we have to solve the
dual~\eqref{dual}, which has a constraint for each of the $2^k$ subsets.
The next subsection uses the geometry of the theorem to show that, when $m$
is fixed, only polynomially many of these constraints have to be checked at
any given prices.

\subsection{An Algorithm for a Fixed Number of Hypotheses}\label{sec:algo}
The optimal prices solve the dual~\eqref{dual}, and the ellipsoid
method~\cite{gls} can solve it without a list of all $2^k$ constraints. The
method proposes one vector of trial prices $\vnu$ after another. For each
proposal it needs either a constraint of~\eqref{dual} that $\vnu$ violates or
the assurance that $\vnu$ satisfies all of them, and the computation of this
answer is called the \emph{separation step}. Each answer shrinks the region
in which the method searches, and polynomially many proposals are enough to
determine $U_\eps$ up to a small error. The number of subsets therefore
matters only in the separation step. The constraint at $\sS$ is violated
exactly when $\mu_\sS-\vnu\cdot \vc_\sS>0$, so the step is complete once we know a
high set that maximizes this difference. If the constraint at a maximizer
holds, then all the others hold as well.

Theorem~\ref{halfspace} describes the maximizers that are active at optimal
prices, and we now show that the same description applies at any prices.
Recall that the argument before the theorem used the optimality of $\vnu$ only
to show that an active high set maximizes $\mu_\sS-\vnu\cdot \vc_\sS$. For a
maximizer $\sS$ at trial prices $\vnu$, the rest of the argument gives a
subgradient $\vg$ of $\mu$ at $\vu_\sS$ that satisfies the
inclusions~\eqref{halfrule}. These inclusions do not decide whether a symbol
with $\vg\cdot \vp(x)=\nu_x$ belongs to $\sS$, but such symbols do not affect the
maximum. Because $\vg$ is a subgradient, the sum
$\sum_x(\vg\cdot \vp(x)-\nu_x)c_x$ is at most the difference between utility and
cost at every column $\vc$, and the two are equal at $\vc_\sS$. Adding a symbol with
$\vg\cdot \vp(x)=\nu_x$ to $\sS$ or removing it from $\sS$ leaves this sum unchanged, so
the changed set is a maximizer as well. We can therefore remove from $\sS$ every
symbol with $\vg\cdot \vp(x)=\nu_x$, and some maximizer has the form
\begin{equation}\label{candform}
\{x\in[k]:\ \vg\cdot \vp(x)>\nu_x\}\qquad\text{with }\vg\in\R^m.
\end{equation}

There are infinitely many vectors $\vg$, but many of them give the same
set. A symbol $x$ with $\vp(x)\ne\vzero$ belongs to the
set~\eqref{candform} exactly when $\vg$ lies on one side of the hyperplane
$\{\vg\in\R^m:\vg\cdot \vp(x)=\nu_x\}$. These hyperplanes, at most one for each
symbol, cut $\R^m$ into regions, and all vectors $\vg$ in the same region give
the same set. For two hypotheses, they are at most $k$ lines, which cut the
plane into at most $1+k+\binom k2$ regions. For $m$ hypotheses, the number of regions is
at most $\sum_{i=0}^m\binom ki\le(k+1)^m$, which is polynomial in $k$ when
$m$ is fixed. A vector $\vg$ that lies on one of the hyperplanes belongs to no
region, but the separation step needs only one maximizer. A small change of
such a $\vg$ moves it into a region without changing the sign of any nonzero
$\vg\cdot \vp(x)-\nu_x$. The set of this region then differs from the
set~\eqref{candform} of the original $\vg$ only in symbols with
$\vg\cdot \vp(x)=\nu_x$, so it is a maximizer by the argument above.
The next lemma states the resulting list of candidates, and its proof is in
Appendix~\ref{app:fixedm}.

\begin{lemma}[Candidate high sets]\label{candidates}
Let $\mu$ be a per-report utility and let $\vnu\in\R^k$. There is a list of at
most $(k+1)^m$ sets of the form~\eqref{candform} that contains a maximizer
of $\mu_\sS-\vnu\cdot \vc_\sS$ over all $\sS\subseteq[k]$. For a fixed $m$ and rational
$\mP$ and $\vnu$, the list can be computed in time polynomial in $k$ and the
length of $\mP$ and $\vnu$.
\end{lemma}

With this list, the separation step compares $\mu_\sS$ with $\vnu\cdot \vc_\sS$ for at
most $(k+1)^m$ high sets in place of all $2^k$. The values of $\mu$ can be
irrational, however, and a computation then returns them only within some
error $\eta>0$. We therefore compare $\vnu\cdot \vc_\sS$ at each candidate with an
approximation of $\mu_\sS$ from below. If the cost is smaller than the
approximation at some candidate, the constraint of this candidate is violated,
and the separation step returns it. Otherwise we say that $\vnu$ \emph{passes}. Each
candidate then satisfies its constraint within $\eta$, and since the list
contains a maximizer of $\mu_\sS-\vnu\cdot \vc_\sS$, every constraint
of~\eqref{dual} holds within $\eta$ as well. The entries of a column sum to at
least $k$, so raising all prices by $\eta/k$ gives feasible prices. By
duality, the total of these prices is at least $U_\eps$, and it exceeds the
total at $\vnu$ by $\eta$, so the total price at a passing $\vnu$ is at least
$U_\eps-\eta$. The next theorem shows that this approximate separation step is
enough to compute an exactly private channel whose utility is as close to
$U_\eps$ as desired.

\begin{theorem}[Algorithm for a fixed $m$]\label{fixedalg}
Fix $m$, and let $\mP$ and $e^\eps>1$ be rational. Let $\mu$ be a per-report utility
whose value at a rational vector $\vu$ with positive entries can be computed
within $2^{-b}$ in time polynomial in $b$ and the length of $\vu$. Then, for
every rational $\alpha>0$, a channel that is exactly $\eps$-LDP and whose
utility is at least $U_\eps-\alpha$ can be computed in time polynomial in
$k$, $\log(1/\alpha)$ and the length of $\mP$ and $e^\eps$.
\end{theorem}

The ellipsoid method works on the dual, whereas a channel is a solution of
the linear program~\eqref{lp} itself. The proof connects the two through the
high sets, because each high set has one constraint in the dual and one
variable in~\eqref{lp}. The polynomially many constraints that the method
generates, together with the bound at the prices that pass, determine the
value of the dual up to $\alpha$. By duality, the linear program~\eqref{lp} restricted to their high
sets then has a solution with utility at least $U_\eps-\alpha$. With rational
approximations of the column utilities, this restricted program can be solved
exactly in polynomial time, and its solution is a channel that satisfies the
privacy constraint without any error. The error $\alpha$ therefore affects
only the utility. It is present because the values of $\mu$ are approximate
and because the ellipsoid method stops after finitely many proposals.

The condition that the theorem places on $\mu$ holds for all three running
examples when the prior is rational. Guessing
and the total variation information take rational values at rational vectors.
The mutual information needs logarithms of rational numbers, which can be
computed to $b$ bits in time polynomial in $b$ and the length of the numbers.
For two hypotheses, Ghazi et al.\ count each evaluation of $f$ as one
step in place of computing it to $b$ bits, and in this model their dynamic
program returns an optimal channel without an additive error. It relies on
ranking the symbols by the ratio $p_1(x)/p_2(x)$, however, and for three or
more hypotheses, which give no such ranking, we do not know whether the
additive error can be removed in this model for every per-report utility.

For a fixed $m$, the running time is polynomial in the alphabet size. The
separation step examines up to $(k+1)^m$ high sets, however, so our bound on
the running time is $k^{O(m)}$ times a polynomial in $\log(1/\alpha)$ and the
input length, and the degree of this bound grows with every additional
hypothesis. We next ask whether another algorithm can compute $U_\eps$ in a
running time whose degree does not depend on $m$.

\subsection{Dependence on the Number of Hypotheses}\label{sec:depm}
To avoid the growth of the degree with $m$, an algorithm needs a running time
bounded by a computable function of $m$ times a polynomial in the length of the
input, which includes the length of $\alpha$ when
$U_\eps$ is computed within an additive error $\alpha$. The input lists the
probabilities of all $k$ symbols, so its length is at least $k$, and such a running
time is polynomial in $k$ with the same degree for every $m$. An algorithm of this kind is called
\emph{fixed-parameter tractable} in $m$~\cite{cygan}, and whether one exists
depends on the per-report utility. We first show that one exists for every
decision problem whose number of actions is bounded by a function of $m$. We
then show that none exists for a class of $f$-informations unless two standard
complexity classes coincide, even when the running time is allowed to be
polynomial in $1/\alpha$ in place of $\log(1/\alpha)$.

Recall from Section~\ref{sec:intro} that in a decision problem the analyst
chooses one of finitely many actions after seeing the report. Formally, a
\emph{decision problem} consists of a finite set $\mathcal A$ of actions and a
loss $\ell(b,j)$ for each action $b$ and hypothesis $j$. A \emph{Bayes action}
on a report $y$ minimizes the posterior expected loss. The posterior probability
of hypothesis $j$ is proportional to $\pi_ju_j(y)$, so a Bayes action
equivalently minimizes $\sum_j\pi_ju_j(y)\,\ell(b,j)$ over $b\in\mathcal A$. The \emph{Bayes risk} of a channel is the expected loss
when the analyst takes a Bayes action on every output, $R(\mQ)=\sum_{y\in\mathcal Y}\min_{b\in\mathcal A}\sum_{j=1}^m\pi_ju_j(y)\,\ell(b,j)$.
Without the report, the smallest expected loss is
$R_0=\min_b\sum_j\pi_j\ell(b,j)$. Since $\sum_yu_j(y)=1$ for every $j$, the
reduction in risk $R_0-R(\mQ)$ equals the utility $V(\mQ)=\sum_y\mu(\vu(y))$ of
Definition~\ref{def:utility} with the per-report utility $\mu(\vu)=R_0\,\vpi\cdot \vu-\min_{b\in\mathcal A}\sum_{j=1}^m\pi_ju_j\,\ell(b,j)$.
The term $R_0\,\vpi\cdot \vu$ is linear, so $\mu$ is the maximum of the $|\mathcal A|$
linear functions $R_0\,\vpi\cdot \vu-\sum_j\pi_ju_j\,\ell(b,j)$, one for each
action. A maximum of finitely many linear functions is positively homogeneous
and subadditive, so $\mu$ is sublinear as Definition~\ref{def:utility}
requires, and $\mu(\ind)=0$ by the definition of $R_0$.

Because $\mu$ is a maximum of linear functions, the outputs of a channel for a
decision problem can be merged by their Bayes action. Merging two outputs of a channel
adds their likelihood vectors, and we required in Section~\ref{sec:utility}
that merging never increase the total value. For a decision problem, the total
value stays the same when the same action $b$ is Bayes on both outputs, because
the linear function of $b$ attains the maximum at both likelihood vectors and
therefore at their sum. The merged channel is again $\eps$-LDP, so merging all
the outputs with the same Bayes action shows that an optimal channel needs no
more outputs than there are actions. Such a channel can be written directly as
a matrix of probabilities $Q(b\mid x)$ of recommending action $b$. Both its
risk and the privacy constraint are linear in these probabilities, so the
smallest Bayes risk is the value of a linear program.

\begin{theorem}\label{dec}
For every decision problem and every prior, the smallest Bayes risk over
$\eps$-LDP channels is the value of the linear program
\begin{equation}\label{declp}
\begin{aligned}
\text{minimize}\quad&\sum_{b\in\mathcal A}\sum_{x=1}^k\Bigl(\sum_{j=1}^m\pi_jp_j(x)\,\ell(b,j)\Bigr)Q(b\mid x)\\
\text{subject to}\quad&Q(b\mid x)\le e^\eps\,Q(b\mid x')\ \text{ for all }b,x,x',\\
&\textstyle\sum_bQ(b\mid x)=1\ \text{ and }\ Q(b\mid x)\ge0\ \text{ for all }b,x,
\end{aligned}
\end{equation}
which has $|\mathcal A|k$ variables, and a channel with at most
$|\mathcal A|$ outputs attains it. For rational $\mP$, $\vpi$, $\ell$ and
$e^\eps$, this value and an optimal channel can be computed exactly in time
polynomial in $|\mathcal A|$, $m$, $k$ and the length of the input.
\end{theorem}

We prove Theorem~\ref{dec} in Appendix~\ref{app:fixedm}, where the merging
above is carried out for an arbitrary channel. The program~\eqref{declp} has one variable for
each pair of an action and a symbol in place of one for each of the $2^k$
subsets of the alphabet, and its value is computed exactly, whereas
Theorem~\ref{fixedalg} solves the program~\eqref{lp} only up to an additive
error. When the number of actions is bounded by a function of $m$, the running time of
Theorem~\ref{dec} is a computable function of $m$ times a polynomial in the length of the input, so computing $U_\eps$ is fixed-parameter tractable in $m$.
Theorem~\ref{dec} applies only to per-report utilities that are maxima of
finitely many linear functions, and we now turn to a class of $f$-informations
that are not of this form.

Recall from Section~\ref{sec:intro} that an $f$-information measures how
far the $m$ output distributions are from their average under the prior. Each
hypothesis contributes the $f$-divergence between its own output distribution
and this average, and the $f$-information is the mean of the $m$ divergences
under the prior. Its per-report utility is
\begin{equation}\label{finfo}
\mu_f(\vu)=\sum_{j=1}^m\pi_j\,\bar u\,f\Bigl(\frac{u_j}{\bar u}\Bigr),
\qquad\bar u=\vpi\cdot \vu,
\end{equation}
where $f$ is convex on $(0,\infty)$ with $f(1)=0$. The ratios $u_j/\bar u$ all
equal one when the report carries no information, so the behavior of $f$ near
one determines the value of a report that carries little information. We call
$f$ curved at one if it is differentiable at one and there are constants $p>1$, $\gamma>0$ and
$\lambda_+,\lambda_-\ge0$, with $\lambda_+$ and $\lambda_-$ not both zero, such
that
\begin{equation}\label{curved}
f(1+s)=f'(1)\,s+\lambda_\pm|s|^p+O\bigl(|s|^{p+\gamma}\bigr)\qquad\text{as }s\to0,
\end{equation}
where $\lambda_+$ applies to $s>0$ and $\lambda_-$ to $s<0$. The exponent $p$
is the order of contact from Section~\ref{sec:results}, and the condition
$p>1$ excludes functions with a corner at one.

For the $f$-informations whose $f$ is curved at one, we prove hardness
under the assumption that the two
complexity classes FPT and W[1] are different. Both classes consist of
parameterized problems, in which the running time is measured by the length of
the input and by a parameter such as $m$. The class FPT contains the problems that have a
fixed-parameter tractable algorithm. The class W[1] contains FPT and further
problems for which no such algorithm is known, such as finding a given number of pairwise
adjacent vertices in a graph when this number is the parameter. The two classes are
widely believed to differ~\cite[Ch.~13]{cygan}, and the next theorem shows that
a fixed-parameter tractable algorithm for $U_\eps$ would make them equal.

\begin{theorem}[Parameterized hardness]\label{wone}
Fix a rational $e^\eps>1$ and a convex function $f$ on $(0,\infty)$ with $f(1)=0$
that satisfies~\eqref{curved} for a rational $p>1$. Suppose that the value of
$f$ at a rational number can be computed within $2^{-b}$ in time polynomial in
$b$ and the length of the number. Unless FPT${}={}$W[1], no algorithm that is
given rational $\vp_1,\dots,\vp_m$ and a rational $\alpha>0$ computes $U_\eps$ for
$\mu_f$ under the uniform prior within $\alpha$ in a running
time bounded by a computable function of $m$ times a polynomial in the length of
the input and $1/\alpha$. The same
holds for $G_\eps$.
\end{theorem}

Theorem~\ref{wone} therefore shows that, for these $f$-informations, the
growth of the degree with $m$ cannot be avoided unless FPT${}={}$W[1]. This holds even if
we accept a running time that is polynomial in $1/\alpha$, whereas the running
time of Theorem~\ref{fixedalg} is polynomial in $\log(1/\alpha)$. Since the
theorem holds for $G_\eps$ as well, computing the best grouping in place of the
best channel does not avoid the growth either.

Theorems~\ref{dec} and~\ref{wone} together decide whether the growth can be
avoided for the running example of each class of Section~\ref{sec:intro}.
Guessing is the decision problem in which each of the $m$ actions names a
hypothesis and the loss is $\ell(b,j)=1$ for $b\ne j$ and $\ell(j,j)=0$.
Theorem~\ref{dec} therefore computes $U_\eps$ for guessing in time polynomial in $m$, $k$ and the length of
the input. The degree of this polynomial does not depend on $m$, and the running time grows only polynomially with $m$. The total variation information is a decision
problem as well, because its per-report utility $\sum_j\pi_j|u_j-\bar u|$ is
the maximum of the $2^m$ linear functions $\sum_j\pm\pi_j(u_j-\bar u)$,
one for each choice of signs. Theorem~\ref{dec} then computes $U_\eps$ for the total
variation information in time polynomial in $2^m$, $k$ and the length of the input. This running time
grows exponentially with $m$, but its degree in $k$ and the length of the
input stays fixed, so the algorithm is fixed-parameter tractable. Theorem~\ref{wone} does not exclude this
algorithm, because the function $f(t)=|t-1|$ of the total variation information
has a corner at one. The mutual information is the $f$-information with
$f(t)=t\ln t$, which satisfies~\eqref{curved} with $p=2$. By
Theorem~\ref{wone}, the growth cannot be avoided for the mutual
information unless FPT${}={}$W[1]. The mutual information is also a locally
quadratic utility, so under the same assumption no algorithm avoids the growth
for every locally quadratic utility.

We prove Theorem~\ref{wone} in Appendix~\ref{app:fixedm} by a reduction from the
problem of selecting columns of a matrix so that their sum has the largest
$\ell_p$ norm. Cao, Qi and Wang~\cite[Thm.~3.5]{cqw} show that this problem is
W[1]-hard when the parameter is the number of rows. We represent each row by two
hypotheses and each column by two symbols. Between the two symbols of a column,
the two hypotheses of a row move a small amount of probability that is
proportional to the matrix entry, in opposite directions. All the hypotheses
are then close to each other, so by~\eqref{curved} the column utility $\mu_\sS$
of a high set $\sS$ is approximately a multiple of the $p$-th power of the $\ell_p$ norm of a signed sum
of the columns. The multiple depends on the probability of $\sS$ under the
average of the hypotheses. Two further symbols carry almost all the
probability under every hypothesis, and two further hypotheses shift a larger
amount of it from one of these symbols to the other. A high set that contains exactly one of
these two symbols therefore gains a large term from the two further
hypotheses, and its probability under the average stays close to one half. The
constraints of the linear program~\eqref{lp} at the two symbols require their
output probabilities to sum to one, and they limit the total weight of such
high sets. A high set that contains both symbols or neither loses this large
term, which its other terms cannot make up. Cao, Qi and Wang separate the
largest norms of their yes-instances and no-instances by the inverse of a
polynomial in the length of their instance~\cite[Lem.~4.4]{cqw}, so an accuracy $\alpha$ whose inverse is
polynomial in the length of the input tells the two apart. Since the number of hypotheses depends only on
the number of rows, an algorithm with the running time that
Theorem~\ref{wone} excludes would make the matrix problem fixed-parameter
tractable.

By Theorems~\ref{dec} and~\ref{wone}, $U_\eps$ can be computed exactly by a
fixed-parameter tractable algorithm for a decision problem whose number of actions is
bounded by a function of $m$. For an $f$-information whose $f$ is curved at
one, no algorithm computes $U_\eps$ within $\alpha$ with such a running time, even
when it may also grow polynomially in $1/\alpha$, unless FPT${}={}$W[1]. When $m$ grows with the input, Theorem~\ref{dec} gives no
polynomial-time algorithm for the total variation information, which has $2^m$
actions, and Theorem~\ref{wone} shows that, unless FPT${}={}$W[1], no algorithm
reaches every additive error $\alpha$ for the mutual information in time
polynomial in the length of the input and $1/\alpha$. For these two utilities,
Section~\ref{sec:tradeoffs} turns from exact computation to the tradeoff with
privacy and to approximation, and relates both to the shape of the per-report
utility.

\section{Privacy--Utility Tradeoffs as $m$ Grows}\label{sec:tradeoffs}
For a fixed $m$, Section~\ref{sec:fixed} computes an exactly $\eps$-LDP
channel whose utility is within any prescribed additive error of
$U_\eps$. For decision problems it computes $U_\eps$ exactly, in time
polynomial in the number of actions, $m$ and $k$. This section answers the two parts of \Qref{2}, namely
how $U_\eps$ depends on the privacy level and what fraction of $U_\eps$ a
polynomial-time algorithm can guarantee when Section~\ref{sec:fixed}
gives no polynomial-time algorithm. The two-block bound of
Lemma~\ref{pairs} assumes $\mu\ge0$. Every per-report utility becomes
nonnegative once we subtract a linear function that supports it at
$\ind$, and by Lemma~\ref{linear} this subtraction changes no utility.
The two-block bound then reduces both parts, within a factor of $a+2$, to
a maximization of the column utility $\mu_\sS$ over the subsets $\sS$ of the
alphabet, and the shape of $\mu$ decides how much more can be said.
Proofs are in Appendix~\ref{app:tradeoffs}.

\subsection{The Limit of Strong Privacy}\label{sec:lead}
The two-block bound of Lemma~\ref{pairs} places $U_\eps$ between
$\max_\sS(\mu_\sS+\mu_{\bar \sS})/(a+2)$ and $\max_\sS\mu_\sS$. As $\eps\to0$ the
factor $a+2$ between these bounds tends to $2$. The lemma therefore only
shows that some grouping with two blocks keeps the fraction $1/(a+2)$ of
$U_\eps$, which tends to one half under strong privacy, and it determines
the constant in $U_\eps$ only within a factor that tends to two. In this limit every column $\vu_\sS$
of~\eqref{lp} tends to $\ind$, where $\mu$ vanishes, so $U_\eps$ tends to
zero for every utility. \Qref{2} then asks how fast $U_\eps$ vanishes and
with what constant, and whether two blocks keep all of $U_\eps$. Kairouz
et al.~\cite{kov} showed that they do for the mutual information when
each hypothesis is a point mass on its own symbol. Both answers come from the part of
each column utility $\mu_\sS$ that is of order $a^p$ as $\eps\to0$. The
next theorem turns these parts into the exact limit of $U_\eps/a^p$, and
the rest of this subsection computes them for decision problems,
$f$-informations and locally quadratic utilities.

The theorem uses a description from Section~\ref{sec:stair}, in which
each solution of~\eqref{lp} is described by a distribution on high sets
with uniform coverage. Let $\mathcal W$ be the set of probability
distributions $\vw$ on the subsets of $[k]$ under which every symbol lies
in the drawn set with the same probability. It is a nonempty polytope.
It contains the point mass on the empty set, and this point mass makes
the limit in the next theorem nonnegative. For every $\sS$ it also
contains the distribution that draws $\sS$ or $\bar \sS$ with probability
$1/2$ each, which is randomized response on two blocks. Before taking
the limit, the theorem adds the linear function $\vl\cdot\vu$ to $\mu$, for a vector $\vl$ with $\vl\cdot\ind=0$. By Lemma~\ref{linear} the addition changes no utility, but it
changes the individual column utilities. A good choice of $\vl$ makes the
limits $b_\sS$ in the theorem nonnegative, as for the decision problems
below, or equal for $\sS$ and $\bar \sS$, as for the locally quadratic
utilities.

\begin{theorem}[Leading term]\label{leading}
Let $\mu$ be a per-report utility, let $p>0$, and let $\vl\in\R^m$ satisfy
$\vl\cdot\ind=0$. Suppose that for every $\sS\subseteq[k]$ the
limit $b_\sS=\lim_{\eps\to0}(\mu_\sS+\vl\cdot\vu_\sS)/a^p$
exists and is finite, and let $B=\max_{\vw\in\mathcal W}\sum_\sS w_\sS b_\sS$.
Then $B\ge0$ and
\[
\lim_{\eps\to0}\frac{U_\eps}{a^p}=B .
\]
If, in addition, $b_\sS=b_{\bar \sS}$ for every $\sS$, then $B=\max_\sS b_\sS$ and
$G_\eps/a^p$ tends to $B$ as well. When $B>0$, randomized response on
$\{\sS,\bar \sS\}$ for a set $\sS$ that attains $\max_\sS b_\sS$ has utility
$a^pB\,(1+o(1))$.
\end{theorem}

We call $a^pb_\sS$ the \emph{leading term} of the column utility $\mu_\sS$
once $\vl\cdot\vu$ is added, and $a^pB$ the leading term of $U_\eps$. The theorem
says that $U_\eps/a^p$ tends to $B$ under strong privacy, so that
$U_\eps$ behaves like $a^pB$ when $B>0$. When $B=0$, it says only that
$U_\eps$ is of smaller order than $a^p$. When the
coefficients of $\sS$ and $\bar \sS$ agree, randomized response on the best
pair $\{\sS,\bar \sS\}$ is optimal to first order. To first order, the
theorem thus extends the two-output result of Kairouz et al.\ from
point-mass hypotheses and the mutual information to every utility with
symmetric coefficients.

The proof writes a feasible
$\vtheta$ as $\vw/(1+aq)$ with $\vw\in\mathcal W$
and coverage $q\in[0,1]$, as in~\eqref{coverage}. By Lemma~\ref{linear},
adding $\vl\cdot\vu$ to $\mu$ changes no utility, so the objective is
$\sum_\sS w_\sS(\mu_\sS+\vl\cdot\vu_\sS)/(1+aq)$. The factor $1+aq$ lies in $[1,1+a]$
and tends to $1$, so to first order the problem is the linear program
that defines $B$. The symmetric case follows because the distribution
on $\sS$ and $\bar \sS$ has uniform coverage $1/2$ and is randomized response
on two blocks. Without the symmetry, $B$ is a maximum over distributions
on high sets with uniform coverage, and it can exceed the largest
average coefficient $\max_\sS(b_\sS+b_{\bar \sS})/2$ over complementary pairs. When it
does, no grouping with two blocks attains $a^pB$ to first order.

\parhead{Decision problems} Recall from Section~\ref{sec:depm} that a
decision problem consists of a finite set $\mathcal A$ of actions and a
loss $\ell(b,j)$ for each action $b$ and hypothesis $j$, and that
Theorem~\ref{dec} computes its smallest Bayes risk exactly. We now give
a second description of the class. It shows that the utility of every
decision problem is piecewise linear. As discussed in
Section~\ref{sec:related}, DeGroot~\cite{degroot} measures the uncertainty about $J$ by a concave
function $H$ on the probability simplex and defines the information in a
report as the expected decrease of $H$ from the prior to the posterior.
Written output by output, this decrease is the utility of $\mu_H(\vu)=\bar u\,H(\vpi)-\bar u\,H(\pi_1u_1/\bar u,\dots,\pi_mu_m/\bar u)$.
This function is sublinear because its second term is the perspective of
the convex function $-H$, and it vanishes at $\ind$ because the posterior
then equals the prior. The reduction in risk of a decision problem is the
utility of $\mu_H$ for $H(\boldsymbol\zeta)=\min_b\sum_j\zeta_j\ell(b,j)$.

Because this $H$ is polyhedral, $\mu_H$ is piecewise linear, and it is
linear on a neighborhood of the ray through $\ind$ when a single action is Bayes
for every posterior near the prior. In that case every output of a channel with a small
enough $\eps$ has the same Bayes action as the prior, and the report
does not change the decision. The next proposition finds the exact
privacy level below which no report changes the decision on any instance. Let $b_0$ be
a Bayes action under the prior. For each action $b$ let
$\delta_b(j)=\ell(b,j)-\ell(b_0,j)$ be its excess loss under hypothesis $j$,
let $\bar\delta_b=\sum_j\pi_j\delta_b(j)\ge0$ be its excess risk under the prior,
and let $n_b=\sum_j\pi_j\bigl(\delta_b(j)\bigr)_-$ be the prior weight of its
savings, where $(t)_-=\max(-t,0)$. Let $a^*=\min\{\bar\delta_b/n_b:\ b\in\mathcal A,\ n_b>0\}$,
with $a^*=\infty$ if no action has $n_b>0$.

\begin{proposition}\label{zerodec}
For every decision problem, if $e^\eps-1\le a^*$ then every $\eps$-LDP
channel has utility zero on every instance $\vp_1,\dots,\vp_m$. For every
$\eps$ with $e^\eps-1>a^*$, some instance with $k=2$ symbols has
$U_\eps>0$. If $b_0$ is the unique Bayes action under the prior, then
$a^*>0$. For guessing, let $\pi_{(1)}\ge\pi_{(2)}$ be the two largest
prior probabilities. Then $a^*=\pi_{(1)}/\pi_{(2)}-1$ when $\pi_{(2)}>0$ and
$a^*=\infty$ when $\pi_{(2)}=0$, so every instance has $U_\eps=0$ if and
only if $e^\eps-1\le a^*$.
\end{proposition}

Proposition~\ref{zerodec} gives a threshold that holds for all instances
at once. A given instance may keep zero utility at larger $\eps$,
because its hypotheses need not move the posterior in a direction that
favors another action. When several actions are Bayes under the prior,
the threshold can be zero. It is zero exactly when one of these actions
has $n_b>0$, because a Bayes action $b$ with $n_b=0$ has $\delta_b(j)=0$ for
every $j$ with $\pi_j>0$ and so duplicates $b_0$ on every hypothesis of
positive prior weight. In this case Theorem~\ref{leading} gives the
order of $U_\eps$. Let $\mathcal A_0$ be the set of actions that are
Bayes under the prior. On the column $\vu_\sS=\ind+a\mP\ind_\sS$ the posterior loss of $b$ is
proportional to $\sum_j\pi_j\ell(b,j)+a\sum_j\pi_jp_j(\sS)\ell(b,j)$, so for
small $a$ only the actions in $\mathcal A_0$ can be Bayes on $\vu_\sS$. We
take the vector $\vl$ with entries
$l_j=\pi_j\bigl(\ell(b_0,j)-R_0\bigr)$, where $R_0$ is the
smallest risk without the report. It satisfies $\vl\cdot\ind=0$, and it
removes the loss of $b_0$ from $\mu$, so that
$\mu(\vu)+\vl\cdot\vu=\max_b\bigl(-\sum_j\pi_ju_j\delta_b(j)\bigr)$ is the largest
saving of an action over $b_0$. Once $a$ is small enough, only the
actions in $\mathcal A_0$ attain this maximum on $\vu_\sS$. Then
$\mu_\sS+\vl\cdot\vu_\sS=a\,b_\sS$ holds exactly, where $b_\sS=\max_{b\in\mathcal A_0}\bigl(-\sum_{j=1}^m\pi_jp_j(\sS)\,\delta_b(j)\bigr)$,
and Theorem~\ref{leading} applies with $p=1$. Each
$b_\sS$ is nonnegative because $b_0\in\mathcal A_0$, and $B>0$ exactly when
some symbol, observed without privacy, makes an action of $\mathcal A_0$
strictly better than $b_0$. In that case $U_\eps$ is of exact order
$\eps$. If $b_0$ is the only Bayes action under the prior, every $b_\sS$ is
zero. Proposition~\ref{zerodec} then strengthens $B=0$ to $U_\eps=0$ for
every $\eps$ with $e^\eps-1\le a^*$. The coefficients
$b_\sS$ and $b_{\bar \sS}$ differ in general, so the symmetric case of
Theorem~\ref{leading} need not apply to decision problems.

Theorem~\ref{leading} thus settles the limit for decision problems, and
Theorem~\ref{dec} computes their tradeoff exactly at every fixed privacy
level in time polynomial in the number of actions. The total variation
information is a decision problem with $2^m$ actions, so its
program~\eqref{declp} is exponentially large in $m$. The mutual
information is not a decision problem. Both are $f$-informations,
which we treat next through the growth of $\mu$ near $\ind$.

\parhead{$f$-informations} Recall from Section~\ref{sec:depm} that an
$f$-information is built from a convex function $f$ by~\eqref{finfo},
where the sum runs over the $j$ with $\pi_j>0$. Each hypothesis
contributes the $f$-divergence between its own output distribution and
the average of the $m$ output distributions under the prior, and the
$f$-information averages these divergences with the weights $\pi_j$.
Jensen's inequality makes $\mu_f$ nonnegative, so the two-block bound of
Lemma~\ref{pairs} applies to it. The mutual information is
the case $f(t)=t\ln t$, the $\chi^2$-information the case $f(t)=(t-1)^2$,
and the total variation information the case $f(t)=|t-1|$. Every column
$\vu_\sS$ has $u_{\sS,j}/\bar u_\sS\in[e^{-\eps},e^\eps]$, so the privacy constraint keeps
every likelihood ratio near $1$ when $\eps$ is small, and the behavior
of $f$ near $1$ decides the leading term.

\begin{definition}\label{contact}
Let $f:(0,\infty)\to\R$ be convex with $f(1)=0$, let $f'(1)$ denote a
subgradient of $f$ at $1$, which is the derivative when $f$ is
differentiable there, and let $h(s)=f(1+s)-f'(1)\,s$ for $s>-1$. The
function $f$ has \emph{order of contact} $p\ge1$ at $1$, with constants
$\lambda_+,\lambda_-\ge0$ that are not both zero, if $h(s)/|s|^p$ tends
to $\lambda_+$ as $s$ decreases to $0$ and to $\lambda_-$ as $s$
increases to $0$. The constants are \emph{balanced} if
$\lambda_+=\lambda_-$ or $p=1$, and we write
$\lambda=(\lambda_++\lambda_-)/2$.
\end{definition}

A convex function has finite one-sided
derivatives at $1$, so the order of contact is at least $1$. When $p=1$,
the choice of $f'(1)$ moves weight between $\lambda_+$ and $\lambda_-$ and
keeps their sum equal to the size $f'(1+)-f'(1-)$ of the kink. When
$p>1$, $f$ is differentiable at $1$, so $f'(1)$ is its derivative and the
constants do not depend on any choice. The total variation function $f(t)=|t-1|$ has
$p=1$, and the choice $f'(1)=0$ gives $\lambda_\pm=1$. By Taylor's theorem,
every $f$ that is twice differentiable at $1$ with $f''(1)>0$ has $p=2$
and $\lambda_\pm=f''(1)/2$. The function $|t-1|^{3/2}$ has $p=3/2$, $(t-1)^4$ has $p=4$,
and $(t-1)_+^2$ has $p=2$ with the unbalanced constants $\lambda_+=1$
and $\lambda_-=0$.

To apply Theorem~\ref{leading} to an $f$-information, we need the
deviation $\vu_\sS-\bar u_\sS\ind$ of each column $\vu_\sS$ from a constant
vector. This deviation is linear in the \emph{sign vector}
$\vz=2\ind_\sS-\ind$, which is $1$ on $\sS$ and $-1$ off $\sS$. Let $\tP=(\mI-\ind\vpi^\top)\mP$ and $\tP_p=\diag(\vpi)^{1/p}\tP$,
so that row $j$ of $\tP$ is $\vp_j-\bar\vp$, and for a matrix $\mW$ with
$k$ columns let $\|\mW\|_{\infty\to p}=\max_{\vz\in[-1,1]^k}\|\mW\vz\|_p=\max_{\vz\in\{-1,1\}^k}\|\mW\vz\|_p$,
where the two maxima agree because a convex function on a cube attains
its maximum at a vertex.

\begin{lemma}\label{stair}
Let $\sS\subseteq[k]$ and $\vz=2\ind_\sS-\ind$. Then
$\vu_\sS-\bar u_\sS\ind=\frac a2\tP\vz$, and as $\sS$ ranges over the subsets
of $[k]$, $\vz$ ranges over $\{-1,1\}^k$. Moreover
$\bar u_\sS+\bar u_{\bar \sS}=a+2$.
\end{lemma}

By Lemma~\ref{stair}, the sign vector of $\sS$ determines the likelihood
ratios of the column $\vu_\sS$, and the opposite vector determines those of
$\vu_{\bar \sS}$. Substituting the lemma into Theorem~\ref{leading} therefore gives the
leading term of every $f$-information with an order of contact.

\begin{corollary}\label{forder}
Let $f$ have order of contact $p$, and for $\sS\subseteq[k]$ let $\vd=\tP\vz$ with $\vz=2\ind_\sS-\ind$. Then Theorem~\ref{leading} applies with $\vl=\vzero$
and $b_\sS=2^{-p}\sum_{j:\,d_j\ne0}\pi_j\,\lambda_{\sgn(d_j)}\,|d_j|^p$.
The limit $B_f=\lim_{\eps\to0}U_\eps/a^p$ satisfies
$\lambda2^{-p}\|\tP_p\|_{\infty\to p}^p\le B_f\le\max(\lambda_+,\lambda_-)\,2^{-p}\|\tP_p\|_{\infty\to p}^p$,
and $\liminf_{\eps\to0}G_\eps/a^p$ is at least the lower bound. If the
constants are balanced, then
\[
\lim_{\eps\to0}\frac{U_\eps}{a^p}=\lim_{\eps\to0}\frac{G_\eps}{a^p}=\lambda\,2^{-p}\,\|\tP_p\|_{\infty\to p}^p ,
\]
and the best grouping with two blocks attains it to first order. If
$\tP_p\ne0$, then $U_\eps$ is of exact order $\eps^p$.
\end{corollary}

The coefficient $b_\sS$ comes from $h(s)/|s|^p\to\lambda_\pm$ applied to
the likelihood ratios $u_{\sS,j}/\bar u_\sS=1+\frac a2d_j/\bar u_\sS$. The
sets $\sS$ and $\bar \sS$ have opposite vectors $\vd$, so
$b_\sS+b_{\bar \sS}=2\lambda2^{-p}\|\tP_p\vz\|_p^p$, which gives the lower
bound and the guarantee for two blocks. Balanced constants give
$b_\sS=b_{\bar \sS}$. For $\lambda_+=\lambda_-$ the equality is immediate,
and for $p=1$ it holds because $\sum_j\pi_jd_j=0$, so the positive and
the negative parts of $\vd$ have the same weight. Unbalanced constants can
make two blocks lose a constant fraction of $U_\eps$ even in the limit.
Take $f(t)=(t-1)_+^2$, three hypotheses that are point masses on three
symbols, and a uniform prior. A set $\sS$ has
$b_\sS=(|\sS|/3)(1-|\sS|/3)^2$. The distribution that draws each
singleton with probability $1/3$ has uniform coverage and gives
$B_f=4/27$. This distribution is randomized response on the three
singletons, which is a grouping with three blocks. Every pair
$\{\sS,\bar \sS\}$ gives $1/9$, so two blocks keep only $3/4$ of $U_\eps$ as
$\eps\to0$.

\begin{figure}[!htb]
\centering
\begin{tikzpicture}
\begin{groupplot}[
  group style={group size=2 by 1, horizontal sep=1.7cm},
  width=0.47\linewidth, height=5.4cm,
  tick label style={font=\small}, label style={font=\small},
  legend style={font=\footnotesize,draw=none,fill=white,fill opacity=0.85,text opacity=1},
  legend cell align=left,
  axis lines=left]
\nextgroupplot[xmin=0, xmax=6, ymin=0, ymax=1.03,
  xlabel={privacy level $\eps$},
  ylabel={$U_\eps$ / non-private gain},
  yticklabel style={/pgf/number format/fixed,/pgf/number format/precision=1},
  legend style={at={(0.97,0.03)},anchor=south east},
  title={(a) guessing}, title style={font=\small}]
\addplot[thick,black] table[x=eps,y=guess_unif,col sep=comma] {figdata/tradeoff_decision.csv};
\addlegendentry{uniform prior}
\addplot[thick,black!55,dashed] table[x=eps,y=guess_skew,col sep=comma] {figdata/tradeoff_decision.csv};
\addlegendentry{prior $(1/2,1/3,1/6)$}
\draw[black!45,dotted,thick] (axis cs:0.405465,0) -- (axis cs:0.405465,1.03);
\node[anchor=north west,font=\scriptsize,text=black!70,align=left] at (axis cs:0.45,1.0) {$\eps=\ln(3/2)$};
\nextgroupplot[xmode=log, ymode=log, xmin=0.01, xmax=3, ymin=1e-11, ymax=1.5,
  xlabel={privacy level $\eps$},
  ylabel={$U_\eps$ / non-private value},
  legend style={at={(0.97,0.03)},anchor=south east},
  title={(b) order of contact $p$}, title style={font=\small}]
\addplot[thick,black,mark=o,mark size=1.4pt,mark repeat=8] table[x=eps,y=p1,col sep=comma] {figdata/tradeoff_contact.csv};
\addlegendentry{$p=1$, total variation}
\addplot[thick,black,mark=triangle,mark size=1.6pt,mark repeat=8] table[x=eps,y=p32,col sep=comma] {figdata/tradeoff_contact.csv};
\addlegendentry{$p=3/2$, $|t-1|^{3/2}$}
\addplot[thick,black,mark=square,mark size=1.3pt,mark repeat=8] table[x=eps,y=p2,col sep=comma] {figdata/tradeoff_contact.csv};
\addlegendentry{$p=2$, $\chi^2$}
\addplot[thick,black!55,mark=diamond,mark size=1.6pt,mark repeat=8,mark phase=4] table[x=eps,y=mi,col sep=comma] {figdata/tradeoff_contact.csv};
\addlegendentry{$p=2$, mutual information}
\addplot[thick,black,mark=x,mark size=1.8pt,mark repeat=8] table[x=eps,y=p4,col sep=comma] {figdata/tradeoff_contact.csv};
\addlegendentry{$p=4$, $(t-1)^4$}
\addplot[black!45,dashed,forget plot] table[x=eps,y=p1_lead,col sep=comma,restrict x to domain=-5:-1.2] {figdata/tradeoff_contact.csv};
\addplot[black!45,dashed,forget plot] table[x=eps,y=p32_lead,col sep=comma,restrict x to domain=-5:-1.2] {figdata/tradeoff_contact.csv};
\addplot[black!45,dashed,forget plot] table[x=eps,y=p2_lead,col sep=comma,restrict x to domain=-5:-1.2] {figdata/tradeoff_contact.csv};
\addplot[black!45,dashed,forget plot] table[x=eps,y=p4_lead,col sep=comma,restrict x to domain=-5:-1.2] {figdata/tradeoff_contact.csv};
\end{groupplot}
\end{tikzpicture}
\caption{Optimal utility $U_\eps$ on the instance~\eqref{figinst} with $m=3$ hypotheses and $k=8$ symbols, computed by solving the linear program~\eqref{lp} over all high sets at each privacy level. (a) Guessing, with the gain divided by its non-private value. Under the uniform prior the gain is positive at every $\eps>0$ and grows linearly near zero, as Proposition~\ref{guesslin} predicts. Under the prior $(1/2,1/3,1/6)$ every instance has zero gain for $\eps\le\ln(3/2)$ (dotted line, Proposition~\ref{zerodec}). This particular instance keeps zero gain up to about $\eps=1.0$, which is allowed because the threshold is sharp over instances and need not be reached by each one. (b) Five $f$-informations under the uniform prior, each divided by its non-private value, on logarithmic axes. The dashed lines are the leading terms $\lambda(a/2)^p\|\tP_p\|_{\infty\to p}^p$ of Corollary~\ref{forder}, with $a=e^\eps-1$, drawn for $\eps\le0.3$ for the four curves other than the mutual information. As $\eps\to0$ their slopes tend to the orders of contact $p=1,3/2,2,4$. The ratio of each of the five curves to its leading term is between about $0.974$ and $0.995$ at the three smallest privacy levels.}
\label{fig:tradeoffs}
\end{figure}
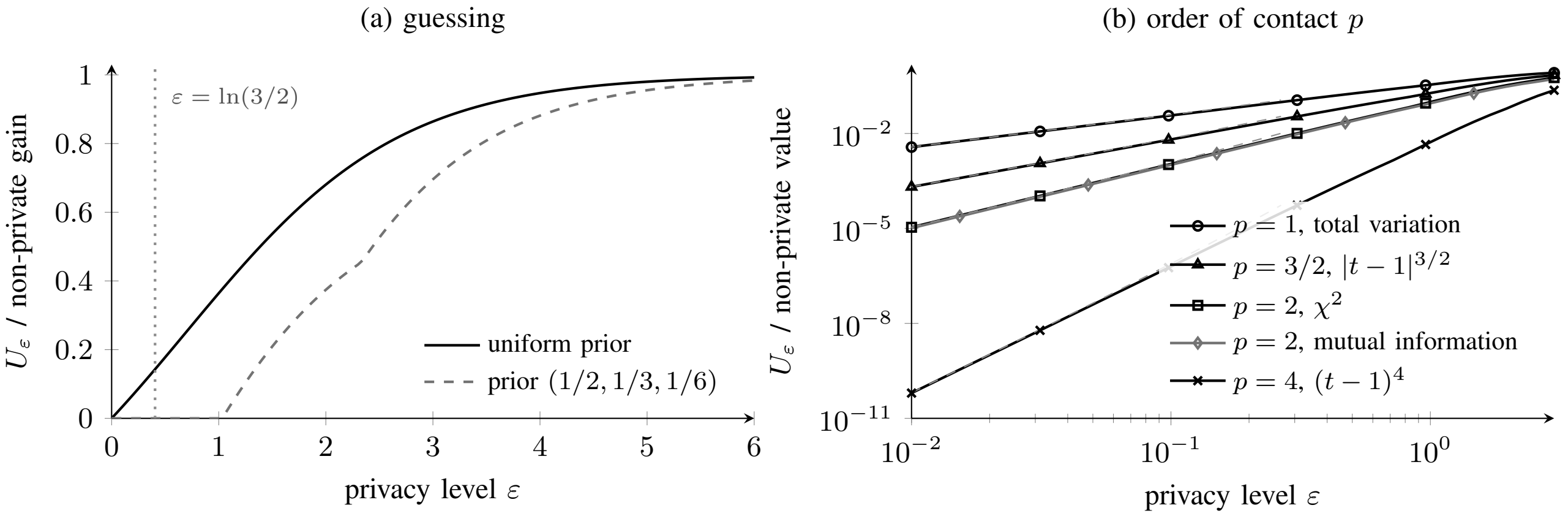

Corollary~\ref{forder} describes $U_\eps$ only in the limit $\eps\to0$, and
Fig.~\ref{fig:tradeoffs}(b) compares the leading term with $U_\eps$ at small
privacy levels. The figure uses the instance with $m=3$
hypotheses on $k=8$ symbols given by
\begin{equation}\label{figinst}
10^4\,\mP=\begin{pmatrix}
1275&1913&37&4&1032&3058&1264&1417\\
1715&3689&2001&1&1382&44&651&517\\
4326&486&422&2050&51&186&1415&1064
\end{pmatrix},
\end{equation}
whose rows are $\vp_1$, $\vp_2$ and $\vp_3$. Each value of $U_\eps$ in the
figure is the optimum of~\eqref{lp} over all $256$ high sets. Part~(b)
plots five $f$-informations under the uniform prior. Their orders of
contact are $p=1$, $3/2$, $2$, $2$ and $4$, and each grows as $\eps^p$.
The leading terms of Corollary~\ref{forder} for the four functions other
than $t\ln t$ are drawn as dashed lines. The ratio of each of the five
curves to its leading term is between about $0.974$ and $0.995$ at the three
smallest privacy levels plotted.

\parhead{Locally quadratic utilities} When $p=2$ and the constants are
balanced, the coefficient $b_\sS$ of Corollary~\ref{forder} is a quadratic
form in the sign vector of $\sS$. The locally quadratic utilities of
Definition~\ref{lq} form a larger class whose leading terms are
quadratic forms. The class contains utilities that are not
$f$-informations, such as the average $\chi^2$-divergence over pairs of
$m\ge3$ hypotheses. Its definition includes explicit bounds at every
privacy level, and Section~\ref{sec:norm} uses these bounds.

\begin{definition}\label{lq}
Let $\vvarpi$ be a probability vector on the hypotheses, write
$\bar u^{\vvarpi}=\vvarpi\cdot\vu$, and let $\mM$ be a symmetric positive semidefinite
$m\times m$ matrix with $\mM\ind=\vzero$. Write $\phi(\vu)=\vu^\top\mM\vu/(2\,\bar u^{\vvarpi})$,
and, for $t\ge1$, let $\mathcal D_t$ be the set of vectors $\vu$ with positive
entries and $\max_ju_j\le t\min_ju_j$. A per-report utility $\mu$ is
\emph{locally quadratic} with form $(\mM,\vvarpi)$ and bounds $\kappa_-$ and
$\kappa_+$ if, for some $\vl\in\R^m$ with $\vl\cdot\ind=0$,
\[
\kappa_-(t)\,\phi(\vu)\ \le\ \mu(\vu)+\vl\cdot\vu\ \le\ \kappa_+(t)\,\phi(\vu)\qquad\text{for all }t\ge1\text{ and }\vu\in \mathcal D_t,
\]
where $0\le\kappa_-(t)\le\kappa_+(t)\le\infty$ and both tend to $1$ as
$t$ decreases to $1$. A family of utilities, one for each $m$ in some
infinite set, is \emph{uniformly} locally quadratic if the same two bounds
serve every member.
\end{definition}

Because $\mM\ind=\vzero$, the numerator $\vu^\top \mM\vu$ does not change when a
multiple of $\ind$ is added to $\vu$, so $\phi$ measures how far $\vu$ is from a
constant vector. It vanishes on the ray through $\ind$ and grows
quadratically away from it.

With $\vz=2\ind_\sS-\ind$ and $\mA=\mP^\top \mM\mP$, the identity $\vu_\sS=(1+\frac
a2)\ind+\frac a2\mP\vz$ and $\mM\ind=\vzero$ give $N_\mM(\sS)=\vu_\sS^\top \mM\vu_\sS/2=(a^2/8)\,\vz^\top \mA\vz$.
The function $N_\mM$ is a positive semidefinite quadratic form in the sign
vector of $\sS$, and it does not change when $\sS$ is replaced by $\bar \sS$.
Since $\vu_\sS\in\mathcal D_{e^\eps}$ and $\bar u^{\vvarpi}_\sS=\vvarpi\cdot\vu_\sS\to1$, Theorem~\ref{leading} applies with $p=2$ and
$b_\sS=b_{\bar \sS}=\vz^\top \mA\vz/8$.

\begin{corollary}\label{lqlead}
For a locally quadratic utility,
\[
\lim_{\eps\to0}\frac{U_\eps}{a^2}=\lim_{\eps\to0}\frac{G_\eps}{a^2}=\frac18\max_{\vz\in\{-1,1\}^k}\vz^\top \mA\vz ,
\]
and the best grouping with two blocks attains it to first order.
\end{corollary}

The limit is the maximum of a positive semidefinite quadratic form over
sign vectors. Section~\ref{sec:norm} approximates this maximum within
Nesterov's factor $2/\pi$.

The locally quadratic utilities used in this paper come from the
following normalization of $f$. Let $f:(0,\infty)\to\R$ be convex with $f(1)=0$,
twice differentiable at $1$ with $f''(1)>0$, and let
\[
\chi_f(t)=\frac{2\bigl(f(t)-f'(1)(t-1)\bigr)}{f''(1)\,(t-1)^2}\quad(t\ne1),\qquad\chi_f(1)=1.
\]
Let $\check\chi_f(t)$ and $\hat\chi_f(t)$ be the infimum and the supremum of $\chi_f$
over $[1/t,t]$.

\begin{lemma}\label{chif}
The function $\chi_f$ is positive and continuous, so
$0<\check\chi_f(t)\le1\le\hat\chi_f(t)<\infty$, and both bounds tend to $1$ as $t\to1$.
For $f(t)=t\ln t$, $\chi_f(t)=2(t\ln t-t+1)/(t-1)^2$, which is decreasing,
so $\check\chi_f(t)=\chi_f(t)$ and $\hat\chi_f(t)=\chi_f(1/t)$.
\end{lemma}

The next proposition uses $\check\chi_f$ and $\hat\chi_f$ to give two families of locally
quadratic utilities whose bounds depend on $f$ only.

\begin{proposition}\label{examples}
Let $f$ be as above.
\begin{enumerate}
\item[(a)] Under any prior $\vpi$, the $f$-information is locally
quadratic with form $\bigl(f''(1)(\diag\vpi-\vpi\vpi^\top),\vpi\bigr)$
and bounds $\check\chi_f$ and $\hat\chi_f$.
\item[(b)] The average $f$-divergence over ordered pairs of hypotheses,
$\mu(\vu)=m^{-2}\sum_{j,l}u_l\,f(u_j/u_l)$, is locally quadratic with form
$\bigl(\frac{2f''(1)}m(\mI-\frac1m\ind\ind^\top),\frac1m\ind\bigr)$ and
bounds $\check\chi_f(t)/t$ and $t\,\hat\chi_f(t)$.
\end{enumerate}
Both bounds depend on $f$ only, so each of the two families is uniformly
locally quadratic.
\end{proposition}

Part~(a) shows that the mutual information is locally quadratic, and
Section~\ref{sec:apply} applies Theorem~\ref{hard} to both families.

Decision problems with few actions need no further analysis beyond the
limit, because Theorem~\ref{dec} computes their tradeoff exactly at every
privacy level. The next subsection therefore treats only the
$f$-informations and the locally quadratic utilities.

\subsection{Transfer Through a Norm}\label{sec:norm}
When the coefficients of $\sS$ and $\bar \sS$ agree, Theorem~\ref{leading}
shows that two blocks attain $U_\eps$ to first order. It leaves two
gaps, namely which two blocks attain the limit and what holds at a fixed
privacy level. Both gaps matter for the second part of \Qref{2}, which asks
whether $U_\eps$ can be approximated in polynomial time and within what
factor. To first order, Corollaries~\ref{forder} and~\ref{lqlead}
compare the column utilities with a function of the sign vector $\vz$ of
$\sS$. This function is $\|\tP_p\vz\|_p^p$ for an $f$-information and
$\vz^\top \mA\vz$ for a locally quadratic utility, and it does not change when
$\sS$ is replaced by $\bar \sS$. This subsection makes the comparison hold
within constant factors at every privacy level. Through this
comparison, an algorithm that approximates the maximum of the function
gives a grouping with two blocks and a guarantee for $U_\eps$, and a
hardness result for the maximum becomes a hardness result for
$U_\eps$. Because the maximum of such a function over $\sS$ is a power of
a matrix norm, such as $\|\tP_p\|_{\infty\to p}$ in
Corollary~\ref{forder}, we call the function a \emph{norm} of $\sS$, and
we give the same name to its positive multiples. The next lemma gives
the consequences of such a comparison at a fixed privacy level.

\begin{lemma}[Norm transfer]\label{transfer}
Let $\mu$ be a per-report utility, and let $N$ be a nonnegative function
on the subsets of $[k]$ with $N(\sS)=N(\bar \sS)$. Let
$0\le\underline K_\eps\le\overline K_\eps$ be constants with
$\overline K_\eps>0$, and suppose that every $\sS$ satisfies $\mu_\sS+\mu_{\bar \sS}\ge(a+2)\,\underline K_\eps\,N(\sS)$ and $\mu_\sS\le\overline K_\eps\,N(\sS)$.
Then the following hold.
\begin{enumerate}
\item[(a)] $\underline K_\eps\max_\sS N(\sS)\le G_\eps\le U_\eps\le\overline K_\eps\max_\sS N(\sS)$.
\item[(b)] If $N(\sS)\ge\omega\max_{\sS'}N(\sS')$ for some $\omega\in[0,1]$, then
randomized response on $\{\sS,\bar \sS\}$, or the channel with one output
when $\sS$ is empty or all of $[k]$, has utility at least
$\omega\,(\underline K_\eps/\overline K_\eps)\,U_\eps$.
\item[(c)] If a number between $\beta U_\eps$ and $U_\eps$ is known,
then this number divided by $\overline K_\eps$ lies between
$\beta(\underline K_\eps/\overline K_\eps)\max_\sS N(\sS)$ and $\max_\sS N(\sS)$.
\end{enumerate}
\end{lemma}

The upper bound of part~(a) comes from the ratio bound of
Lemma~\ref{ratio}, and its lower bound from randomized response on a complementary pair, whose
utility is $(\mu_\sS+\mu_{\bar \sS})/(a+2)$. Part~(b) turns an algorithm that
finds a set whose norm is at least $\omega\max N$ into a channel whose
utility is at least $\omega(\underline K_\eps/\overline K_\eps)U_\eps$. In
the other direction, to approximate a nonnegative quantity within a factor
$\beta\le1$ means to compute a number between $\beta$ times the quantity
and the quantity itself.
Part~(c) turns an approximation of $U_\eps$ within $\beta$ into an
approximation of $\max N$ within $\beta\underline K_\eps/\overline
K_\eps$. Hardness of approximating the norm within a factor therefore
gives hardness of approximating $U_\eps$ within that factor divided by
$\underline K_\eps/\overline K_\eps$. Both directions need
$\underline K_\eps>0$, and they lose less the closer the ratio
$\underline K_\eps/\overline K_\eps$ is to $1$.

For an $f$-information the norm is $N(\sS)=(a/2)^p\|\tP_p\vz\|_p^p$. It
equals $a^p(b_\sS+b_{\bar \sS})/(2\lambda)$, where
$b_\sS+b_{\bar \sS}=2\lambda2^{-p}\|\tP_p\vz\|_p^p$ is the sum from the
discussion of Corollary~\ref{forder}. The constants
come from comparing $h(s)$ with $|s|^p$ on the likelihood ratios of the
columns. With $h$ and $p$ as in
Definition~\ref{contact}, for $t>1$ let $\check\lambda_+(t)$ and
$\hat\lambda_+(t)$ be the infimum and the supremum of $h(s)/|s|^p$ over
$0<s\le t-1$, let $\check\lambda_-(t)$ and $\hat\lambda_-(t)$ be the same
over $1/t-1\le s<0$, and let
\begin{equation}\label{lamfun}
\hat\lambda(t)=\max\bigl(\hat\lambda_+(t),\hat\lambda_-(t)\bigr).
\end{equation}
The functions $\check\lambda_\pm$ and $\hat\lambda_\pm$ bound
$h(s)/|s|^p$ on the likelihood ratios $1+s\in[1/t,t]$, and they tend to
$\lambda_\pm$ as $t$ decreases to $1$. By Lemma~\ref{stair}, the
centered deviations of the columns of $\sS$ and $\bar \sS$ are opposite.
The likelihood ratio of each hypothesis therefore either equals $1$ in
both columns or lies above $1$ in one column and below $1$ in the other.
A hypothesis of the second kind thus meets the positive side of $h$ in
one column and the negative side in the other. A lower bound must then
combine the two columns of a complementary pair. When $p=1$, the
identity $\sum_j\pi_jd_j=0$ gives the positive and the negative
deviations within a single column the same total weight, so only the
average $\lambda$ enters. Call an instance \emph{paired} when its
hypotheses can be matched so that matched hypotheses have equal prior
weight and opposite rows of $\tP$. On a paired instance the
positive and the negative deviations within each column have the same
total weight for every $p$.

\begin{proposition}\label{twoblock}
Let $f$ have order of contact $p$, let $t\in(1,e^\eps]$, and suppose that
every column satisfies $u_{\sS,j}/\bar u_\sS\in[1/t,t]$, which always holds
with $t=e^\eps$. Then $\hat\lambda(t)<\infty$ and
$\check\lambda_+(t)+\check\lambda_-(t)>0$, and the hypotheses of
Lemma~\ref{transfer} hold with $N(\sS)=(a/2)^p\|\tP_p\vz\|_p^p$ and the
following constants.
\begin{enumerate}
\item[(a)] On every instance,
$\underline K_\eps=e^{(1-p)\eps}\bigl(\check\lambda_+(t)+\check\lambda_-(t)\bigr)/(a+2)$
and $\overline K_\eps=\hat\lambda(t)$.
\item[(b)] If $p=1$ or the instance is paired,
$\underline K_\eps=\frac12\bigl(\check\lambda_+(t)+\check\lambda_-(t)\bigr)\bigl(\frac2{a+2}\bigr)^p$
and
$\overline K_\eps=\frac12\bigl(\hat\lambda_+(t)+\hat\lambda_-(t)\bigr)$.
\end{enumerate}
In particular
$G_\eps\ge e^{(1-p)\eps}(\check\lambda_+(e^\eps)+\check\lambda_-(e^\eps))\,U_\eps/((a+2)\hat\lambda(e^\eps))$
at every $\eps>0$.
\end{proposition}

As $\eps\to0$ with $t=e^\eps$, the ratio $\underline K_\eps/\overline K_\eps$
of part~(a) tends to $\lambda/\max(\lambda_+,\lambda_-)$, which is $1$
when $\lambda_+=\lambda_-$. The ratio of part~(b) tends to $1$ in every
case, and part~(b) covers the other balanced case $p=1$.
Through Lemma~\ref{transfer}, the proposition therefore carries
algorithms and hardness for the norm to $U_\eps$ at every privacy level,
and the loss in the factor vanishes under strong privacy when the
constants are balanced or the instance is paired.

The proof starts from the continuity of $h(s)/|s|^p$ away from $0$ and
its limits $\lambda_\pm$ at $0$, which give $\hat\lambda(t)<\infty$. On
a side where the limit is positive, convexity keeps $h$ positive, since
$h\ge0$ and a zero of $h$ away from $0$ would force $h$ to vanish
between that zero and $0$. Compactness then keeps the infimum on that side positive. Because
each hypothesis meets the positive side of $h$ in one column of a
complementary pair and the negative side in the other, the two infima
add. In part~(a), because~\eqref{finfo} multiplies $f$ by $\bar u$, each column
utility carries a factor $\bar u_\sS^{1-p}$. Since $\bar u_\sS\le e^\eps$ and
$p\ge1$, this factor is at least $e^{(1-p)\eps}$.
In part~(b) the positive and the negative deviations already have the
same total weight within each column, and the convexity of
$s\mapsto s^{1-p}$ with $\bar u_\sS+\bar u_{\bar \sS}=a+2$ gives
$\bar u_\sS^{1-p}+\bar u_{\bar \sS}^{1-p}\ge2((a+2)/2)^{1-p}$.

For a locally quadratic utility the norm is
$N_\mM(\sS)=\frac12\vu_\sS^\top \mM\vu_\sS=\frac{a^2}8\vz^\top \mA\vz$ from
Section~\ref{sec:lead}. The constants come from the bounds $\kappa_\pm$
of Definition~\ref{lq} and from the weighted averages of a complementary
pair. The bounds apply with $t=e^\eps$ because every column lies in $\mathcal D_{e^\eps}$.
Since $\vu_\sS+\vu_{\bar \sS}=(a+2)\ind$ and $\vvarpi$ is a probability vector, the
averages satisfy $\bar u^{\vvarpi}_\sS+\bar u^{\vvarpi}_{\bar \sS}=a+2$.

\begin{proposition}\label{lqconst}
Let $\mu$ be locally quadratic with form $(\mM,\vvarpi)$ and bounds $\kappa_\pm$,
where $0<\kappa_+(e^\eps)<\infty$, and let $\vl$ be a vector as in
Definition~\ref{lq}. Then the hypotheses of Lemma~\ref{transfer} hold for the per-report
utility $\mu+\vl\cdot\vu$ with $N=N_\mM$, $\underline K_\eps=4\kappa_-(e^\eps)/(a+2)^2$
and $\overline K_\eps=\kappa_+(e^\eps)$. By Lemma~\ref{linear}, $\mu$ and
$\mu+\vl\cdot\vu$ give every channel the same utility, so the conclusions of
Lemma~\ref{transfer} hold for $\mu$, and
\begin{equation}\label{lqsand}
\frac{4\kappa_-(e^\eps)}{(a+2)^2}\max_\sS N_\mM(\sS)\ \le\ G_\eps\ \le\ U_\eps\ \le\ \kappa_+(e^\eps)\max_\sS N_\mM(\sS) .
\end{equation}
\end{proposition}

The ratio $\underline K_\eps/\overline K_\eps$ of the proposition is
$4\kappa_-(e^\eps)/((a+2)^2\kappa_+(e^\eps))$, and it tends to $1$ as $\eps\to0$
because $e^\eps$ and both bounds $\kappa_\pm(e^\eps)$ tend to $1$. An approximation
factor for the maximum of the quadratic form over sign vectors therefore
carries over to $U_\eps$
with no loss in the limit of strong privacy.

\parhead{Algorithms} For the second part of \Qref{2}, we first ask which
factors a polynomial-time algorithm can guarantee. By
Lemma~\ref{transfer}(b),
an algorithm that finds a sign vector whose norm is within a factor
$\omega$ of the maximum gives a grouping with two blocks whose utility is
within $\omega\underline K_\eps/\overline K_\eps$ of $U_\eps$. For an
$f$-information with $p=1$, the maximum of the norm is
$\frac a2\|\tP_1\|_{\infty\to1}$, and $\|\tP_1\|_{\infty\to1}$
is the value $\max_{\vs,\vz}\vs^\top\tP_1\vz$ of the Grothendieck problem
for the matrix $\tP_1$, where $\vs$ and $\vz$ range over sign vectors. Alon and Naor~\cite{an} give a rounding algorithm
for this problem based on Krivine's proof of Grothendieck's inequality,
and its approximation ratio is $\sigma_1=2\ln(1+\sqrt2)/\pi>0.561$.
For $1<p\le2$, Bhattiprolu, Ghosh, Guruswami, Lee and
Tulsiani~\cite{bggltk} generalize Krivine's rounding to the
$\infty\to p$ norm. Their analysis bounds a ratio of two expectations,
and this bound alone does not show that a single rounded vector comes
close to the maximum. Lemma~\ref{goodprob} in
Appendix~\ref{app:tradeoffs} shows that a rounded vector comes close
with probability at least a constant that depends only on $p$. For a
locally quadratic utility the norm is a positive semidefinite quadratic
form in the sign vector, and Nesterov~\cite{nesterov} approximates its
maximum within the factor $2/\pi$ by rounding a semidefinite
relaxation. The next theorem states the guarantees of these algorithms
for $U_\eps$. Part~(b) expresses the constant $\sigma_p$ through the
moments $\tau_r=(\mathbb E|Z_1|^r)^{1/r}$ of a random variable $Z_1$ drawn from
$\mathcal N(0,1)$.

\begin{theorem}\label{algp}
Let $\mP$, $\vpi$ and $e^\eps$ be rational, and let $\gamma>0$ be fixed.
\begin{enumerate}
\item[(a)] Let $f$ have order of contact $1$. A randomized
polynomial-time algorithm finds a set $\sS$ for which randomized response
on $\{\sS,\bar \sS\}$ has expected utility at least
\[
(\sigma_1-\gamma)\cdot\frac2{a+2}\cdot\frac{\check\lambda_+(e^\eps)+\check\lambda_-(e^\eps)}{\hat\lambda_+(e^\eps)+\hat\lambda_-(e^\eps)}\cdot U_\eps .
\]
\item[(b)] Let $f$ have order of contact $p$, where $1<p\le2$ is fixed
and can be computed to $b$ bits in time polynomial in $b$. There is a
constant $\sigma_p$ that depends only on $p$ and satisfies $\sigma_p\ge\ln(1+\sqrt2)\,\tau_1\tau_p/(1+\epsilon_0)$ with $\epsilon_0\le0.00863$.
For every fixed $\gamma$ with $0<\gamma<\sigma_p$, a randomized
polynomial-time algorithm finds a set $\sS$ for which, with
probability at least $1-2^{-k}$, randomized response on
$\{\sS,\bar \sS\}$ has utility at least
\[
(\sigma_p-\gamma)^p\cdot\frac{e^{(1-p)\eps}\bigl(\check\lambda_+(e^\eps)+\check\lambda_-(e^\eps)\bigr)}{(a+2)\,\hat\lambda(e^\eps)}\cdot U_\eps .
\]
\item[(c)] Let $\mu$ be locally quadratic with form $(\mM,\vvarpi)$ and bounds
$\kappa_\pm$, where $0<\kappa_+(e^\eps)<\infty$. Suppose that $\vvarpi$ and a
positive multiple of $\mM$ are rational and computable in polynomial time.
A randomized polynomial-time algorithm
finds a set $\sS$ for which randomized response on $\{\sS,\bar \sS\}$, or the
channel with one output when $\sS$ is empty or all of $[k]$, has expected
utility at least
\[
\Bigl(\frac2\pi-\gamma\Bigr)\cdot\frac{4}{(a+2)^2}\cdot\frac{\kappa_-(e^\eps)}{\kappa_+(e^\eps)}\cdot U_\eps .
\]
\end{enumerate}
\end{theorem}

None of the algorithms evaluates $\mu$ or uses $\eps$. Each returns a
sign vector that approximates the maximum of the norm.
Lemma~\ref{transfer}(b), with the constants of
Proposition~\ref{twoblock} or~\ref{lqconst}, converts this vector into
the stated guarantee. The guarantee holds at every privacy level, and it
does not require balanced constants. As $\eps\to0$ the factor of part~(a) tends
to $\sigma_1-\gamma$, that of part~(b) to
$(\sigma_p-\gamma)^p\lambda/\max(\lambda_+,\lambda_-)$, and that of
part~(c) to $\frac2\pi-\gamma$. The end of
Appendix~\ref{app:tradeoffs} shows that $\sigma_2^2=2/\pi$, so parts~(b)
and~(c) agree in the limit on the balanced $f$-informations of
order $2$.

\parhead{Hardness} The second part of \Qref{2} also asks which factors no
polynomial-time algorithm can guarantee. For the $f$-informations,
Lemma~\ref{transfer}(c) turns hardness of approximating the
$\infty\to p$ norm of a matrix into hardness of approximating $U_\eps$,
because every instance of the norm problem can be encoded as an
instance of~\eqref{lp}, and the encoding loses only a little in the
factor. Bhattiprolu et al.~\cite[Thm.~1.3]{bggltn} prove that it is
NP-hard to approximate the $\infty\to p$ norm within any factor larger
than $\tau_1\tau_p$ when $1\le p\le2$. Bhaskara and Vijayaraghavan~\cite[Thm.~6.11]{bhv} prove
that it is NP-hard to approximate it within any constant factor when
$p>2$. Raghavendra and Steurer~\cite[Thm.~1.1]{rs} prove that it is
NP-hard under the Unique Games Conjecture to approximate the
Grothendieck problem within any constant factor larger than $1/K_G$, where $K_G$ is
Grothendieck's constant.

\begin{theorem}\label{hardp}
Let $f$ have order of contact $p$, where $p$ and
$\lambda=(\lambda_++\lambda_-)/2$ are rational, let the prior be
uniform, let $e^\eps$ be rational, and let $\gamma>0$.
\begin{enumerate}
\item[(a)] If $1\le p\le2$ and
$\beta_{\eps,p}=\bigl(\tau_1\tau_p(a+2)/2\bigr)^p<1$, it is NP-hard to
approximate $U_\eps$ within a factor $\beta_{\eps,p}+\gamma$.
\item[(b)] If $p>2$, it is NP-hard to approximate $U_\eps$ within any
constant factor.
\item[(c)] If $p=1$ and the Unique Games Conjecture holds, it is NP-hard
to approximate $U_\eps$ within a factor $(a+2)/(2K_G)+\gamma$.
\end{enumerate}
\end{theorem}

The reduction starts from a matrix on which the $\infty\to p$ norm is
hard to approximate. It doubles this matrix so that its rows and columns
sum to zero, and it adds $\delta$ times the result to the uniform
distribution on the symbols, for a small $\delta>0$. The resulting instance is paired, and every likelihood
ratio of its columns lies in $[1/(1+a\delta),1+a\delta]$, so
Proposition~\ref{twoblock}(b) applies with $t=1+a\delta$. As
$\delta\to0$ the lower constant of part~(b) tends to
$\lambda(2/(a+2))^p$ and the upper constant to $\lambda$, so
Lemma~\ref{transfer}(c) loses only the factor $(2/(a+2))^p$ in the
limit. A rational $\delta$ that depends only on $f$, $\eps$ and $\gamma$
makes the remaining loss smaller than $\gamma$. The constants need not
be balanced, because in a paired instance the positive and the negative
deviations have the same total weight in every column.

For locally quadratic utilities the same transfer works with
Proposition~\ref{lqconst} in place of Proposition~\ref{twoblock}. The
hard problem is to maximize $\|\mW\vz\|_2^2$ over sign vectors $\vz$ for a given
matrix $\mW$. Bri\"et, Regev and Saket~\cite{brs} showed that this problem
is NP-hard to approximate within any factor larger than $2/\pi$. The
next theorem applies the transfer to the families whose form is a
multiple of $\mI-\frac1m\ind\ind^\top$ with uniform weights $\vvarpi$. Its privacy range is limited, because the
lower constant $4/(a+2)^2$ of Proposition~\ref{lqconst} must stay above
$2/\pi$.

\begin{theorem}\label{hard}
Let $(\mu_m)$ be a uniformly locally quadratic family with bounds
$\kappa_\pm$, defined for every even $m$. Suppose that $\mu_m$ has form
$\bigl(\alpha_m(\mI-\frac1m\ind\ind^\top),\frac1m\ind\bigr)$ for a positive
rational $\alpha_m$ computable in time polynomial in $m$, and let the prior
be uniform. Let $e^\eps$ be rational with $\frac{(a+2)^2}4<\frac\pi2$, that
is, $\eps<\ln(\sqrt{2\pi}-1)\approx0.4099$, and let
$\beta_\eps=\frac2\pi\cdot\frac{(a+2)^2}4$. For every $\gamma>0$ it is
NP-hard to approximate $U_\eps$ within a factor $\beta_\eps+\gamma$.
Suppose, in addition, that the utility of a channel can be computed in
polynomial time to within any additive error. If a randomized
polynomial-time algorithm returns $\eps$-LDP channels whose expected
utility is at least $(\beta_\eps+\gamma)U_\eps$, then NP${}={}$RP.
\end{theorem}

Comparing Theorem~\ref{algp} with Theorems~\ref{hardp} and~\ref{hard}
shows how close the algorithms come to the best possible factor in each
range of the exponent. For $p=1$, the
factor of Theorem~\ref{algp}(a) tends to $\sigma_1>0.561$ as
$\eps\to0$, and the hardness threshold of Theorem~\ref{hardp}(a) tends
to $\tau_1^2=2/\pi\approx0.637$. As cited by Bhattiprolu et
al.~\cite{bggltk}, Krivine's bound $K_G\le1/\sigma_1$ and Reeds' bound
$K_G\ge1.676$ place $1/K_G$ in $[\sigma_1,0.597]$. Under the Unique
Games Conjecture the algorithm is therefore within a factor of $0.94$ of
the best possible in the limit. For
$1<p<2$, the proved lower bound on $\sigma_p^p$ stays below the
threshold $(\tau_1\tau_p)^p$. The algorithm and the hardness do not
meet even for the norm problem itself, so closing the gap for $U_\eps$
through Lemma~\ref{transfer} needs a better algorithm or a stronger
hardness result for the norm. For $p=2$, $\tau_2=1$ and $\tau_1^2=2/\pi$, so the algorithm and the
hardness meet at $2/\pi$ in the limit of strong privacy. They meet under
a uniform prior, for the balanced $f$-informations of order $2$ with
rational $\lambda$ and for the families of Theorem~\ref{hard}, and only
in this limit. The hardness results apply only for $\eps<0.41$ in
Theorem~\ref{hard} and for $\beta_{\eps,2}<1$ in Theorem~\ref{hardp}, and
the two conditions describe the same range. The best factor at a fixed
larger $\eps$ is open. For $p>2$, Theorem~\ref{hardp}(b) rules out every
constant factor unless P${}={}$NP, when $p$ and $\lambda$ are rational,
the prior is uniform and $e^\eps$ is a fixed rational number. The theorem
thus separates the functions $f$ with zero curvature at $1$, such as
$(t-1)^4$, from those with
$p\le2$, for which Theorem~\ref{algp} gives a factor independent of $m$
and $k$.

The results of this section hold for whole classes of utilities, and
the next subsection applies them to the running example of each class.

\subsection{Rates, Algorithms and Hardness for the Running Examples}\label{sec:apply}
In Section~\ref{sec:intro} we chose one running example from each of the
three classes, namely guessing for the decision problems, the total
variation information for the $f$-informations and the mutual information
for the locally quadratic utilities. We now apply the results of this
section to each of them. Because the classes overlap, each example also
inherits the results of every other class it belongs to. The total
variation information is a decision problem with $2^m$ actions, and the
mutual information is an $f$-information with order of contact $2$ and
balanced constants. In addition, we prove that computing $U_\eps$
exactly for the mutual information is NP-hard at every $\eps$ with
$e^\eps$ rational.

\parhead{Guessing} Guessing is a decision problem with $m$ actions, so
Theorem~\ref{dec} applies directly. In the linear
program~\eqref{declp} of Theorem~\ref{dec}, the variables are then
the probabilities $Q(j\mid x)$ of naming hypothesis $j$ after observing
$x$, and the risk is one minus the probability of a correct guess.

\begin{corollary}\label{bayes}
For every prior, the largest probability of a correct guess over
$\eps$-LDP channels is the value of the linear program
\begin{equation}\label{guesslp}
\text{maximize}\ \sum_{j=1}^m\sum_{x=1}^k\pi_jp_j(x)\,Q(j\mid x)
\quad\text{subject to}\quad Q(j\mid x)\le e^\eps\,Q(j\mid x'),\ \ \sum_jQ(j\mid x)=1,\ \ \mQ\ge\vzero,
\end{equation}
with $mk$ variables, and $U_\eps$ for guessing is this value minus
$\pi_{\max}$.
\end{corollary}

Recall from Proposition~\ref{zerodec} that $U_\eps=0$ for guessing on
every instance exactly when $e^\eps\le\pi_{(1)}/\pi_{(2)}$, where
$\pi_{(1)}\ge\pi_{(2)}$ are the two largest prior probabilities.
Fig.~\ref{fig:tradeoffs}(a) shows an instance under the prior
$(1/2,1/3,1/6)$, whose threshold is $\ln(3/2)\approx0.405$. Its
$U_\eps$ stays zero until $\eps$ is near $1.0$, because past the
threshold Proposition~\ref{zerodec} makes $U_\eps$ positive on some
instances only. When the two most probable hypotheses are tied, the
threshold is zero. A uniform prior is such a case. There
$\mu_{\mathrm{guess}}(\vu_\sS)=a\,b_\sS$ exactly, with
$b_\sS=(\max_jp_j(\sS)-\bar p(\sS))/m$, so Theorem~\ref{leading} applies with
$p=1$. These coefficients can differ for $\sS$ and $\bar \sS$, so
Theorem~\ref{leading} does not show that two blocks attain $U_\eps$ to
first order. Guessing does not need the comparison with a norm of
Section~\ref{sec:norm}, because Corollary~\ref{bayes} gives $U_\eps$
exactly in polynomial time. The next proposition bounds $U_\eps$ in
closed form at every privacy level instead, through the largest total
variation distance between two hypotheses.

\begin{proposition}\label{guesslin}
Consider guessing under a uniform prior, and let
$\Delta=\max_{j,j'}\TV(\vp_j,\vp_{j'})$. Then
\[
\frac{a\,\Delta}{m\,(a+2)}\ \le\ U_\eps\ \le\ \frac{a\,\Delta}{m}.
\]
More generally, under any prior, $U_\eps\le\pi_{\max}a\Delta$. If the
set $\mathcal J^*$ of hypotheses of largest prior weight has at least two
members, and $\Delta^*$ is the largest total variation distance between
two hypotheses in $\mathcal J^*$, then $U_\eps\ge\pi_{\max}a\Delta^*/(a+2)$.
\end{proposition}

Under a uniform prior both bounds are of order $\eps$ when $\Delta>0$,
and under a general prior they are of order $\eps$ when $\Delta^*>0$.
The lower bound comes from randomized
response on the set of symbols where $\vp_j$ exceeds $\vp_{j'}$, for a pair
$j,j'$ that attains $\Delta$, or $\Delta^*$ under a general prior. This
channel is a grouping with two blocks. Computing $U_\eps$ for guessing
needs no search over high sets, because the program of
Corollary~\ref{bayes} has only $mk$ variables.
Theorem~\ref{detround}(b) in Section~\ref{sec:grouping} uses this
program to find good groupings with more blocks.

\parhead{Total variation information} The total variation information
is the $f$-information with $f(t)=|t-1|$. Taking the subgradient $f'(1)=0$
in Definition~\ref{contact} gives $h(s)=|s|$, so
$\check\lambda_\pm(t)=\hat\lambda_\pm(t)=1$ for every $t$, and the
constants of Proposition~\ref{twoblock}(b) are $\underline
K_\eps=2/(a+2)$ and $\overline K_\eps=1$ at every privacy level. With
$N_{\mathrm{TV}}=\frac a2\|\diag(\vpi)\tP\|_{\infty\to1}$,
Lemma~\ref{transfer} gives $2N_{\mathrm{TV}}/(a+2)\le G_\eps\le U_\eps\le N_{\mathrm{TV}}$,
so $U_\eps$ grows linearly in $\eps$ near zero whenever some hypothesis
of positive prior weight differs from $\bar\vp$, and a grouping with two
blocks keeps the fraction $2/(a+2)$ of $U_\eps$ on every instance.
The algorithm of Theorem~\ref{algp}(a) finds in polynomial time a
grouping with two blocks whose expected utility is at least
$(\sigma_1-\gamma)\cdot2/(a+2)\cdot U_\eps$. Under a uniform prior,
Theorem~\ref{hardp}(a) shows that approximating $U_\eps$ within the
factor $\beta_{\eps,1}+\gamma$, where $\beta_{\eps,1}=(a+2)/\pi$, is NP-hard
whenever $\beta_{\eps,1}<1$, that is, whenever
$\eps<\ln(\pi-1)\approx0.762$. Under the Unique Games Conjecture,
part~(c) lowers this factor to $(a+2)/(2K_G)+\gamma$. Theorem~\ref{dec}
gives an exact algorithm, but its running time is polynomial in $2^m$,
because the total variation information has $2^m$ actions. The factor
$2/(a+2)$ decays as $\eps$ grows, and Section~\ref{sec:const} gives a
grouping guarantee that does better when $\eps$ is large.

\parhead{Mutual information} The mutual information is the
$f$-information with $f(t)=t\ln t$, which has order of contact $2$ with
$\lambda_\pm=1/2$. By Proposition~\ref{examples}(a) it is also locally
quadratic with form $(\diag\vpi-\vpi\vpi^\top,\vpi)$ and bounds
$\check\chi_f(t)=\chi_f(t)$ and $\hat\chi_f(t)=\chi_f(1/t)$ from Lemma~\ref{chif}. Its leading term
is the quadratic form of Corollary~\ref{lqlead}, with
$\vz^\top \mA\vz=\|\tP_2\vz\|_2^2$, where, as in Corollary~\ref{forder},
$\tP_2=\diag(\vpi)^{1/2}\tP$. Hence
$U_\eps/a^2\to\frac18\|\tP_2\|_{\infty\to2}^2$, and $U_\eps$
is of exact order $\eps^2$ whenever $\tP_2\ne0$. Since
$\hat\chi_f(e^\eps)=\chi_f(e^{-\eps})$ is positive and finite, Theorem~\ref{algp}(c)
applies, and its algorithm has the factor $(2/\pi-\gamma)\cdot4\chi_f(e^\eps)/\bigl((a+2)^2\chi_f(e^{-\eps})\bigr)$.
Ignoring $\gamma$, this factor is about $0.54$ at $\eps=0.1$ and $0.45$
at $\eps=0.2$, and it tends to $2/\pi$ as $\eps\to0$. The next corollary
shows that Theorem~\ref{hard} applies to the mutual information and to the
other members of the two families of Proposition~\ref{examples}.

\begin{corollary}\label{hardex}
Under a uniform prior, Theorem~\ref{hard} applies to the $f$-information
and to the average pairwise $f$-divergence for every convex $f$ with
$f(1)=0$ that is twice differentiable at $1$, has $f''(1)$ positive and
rational, and can be evaluated to any given accuracy in polynomial
time. In particular it applies to the mutual information.
\end{corollary}

The factor $2/\pi$ of Theorem~\ref{algp}(c) is therefore the best that a
randomized polynomial-time algorithm can guarantee for the mutual
information, under a uniform prior and in the limit of strong privacy,
unless NP${}={}$RP. The hardness of Corollary~\ref{hardex} concerns
approximation and needs rational $e^\eps$ with $\eps<0.41$. Computing
$U_\eps$ exactly for the mutual information is hard at every rational
$e^\eps$. The next theorem proves this by a reduction from Max-Cut that does
not pass through the strong-privacy limit.

\begin{theorem}\label{cuthard}
Fix any $\eps>0$ with $e^\eps$ rational. Given rational
$\vp_1,\dots,\vp_m$, a rational prior $\vpi$ and a rational threshold, it is
NP-hard to decide whether some $\eps$-LDP channel has $I(J;Y)$ at least
this threshold. The
same holds if the channel is restricted to a grouping.
\end{theorem}

The idea of the reduction is to encode the edges of a graph as pairs of
hypotheses. Let $\mathcal G_1(\mathcal V_1,\mathcal E_1)$ be a graph on $n$ vertices. Give
every vertex $i$ a twin $i'$, and let $\mathcal G_2(\mathcal V_2,\mathcal E_2)$ be the graph
on these $2n$ vertices whose edges are those of $\mathcal G_1$, each of weight $1$, and the $n$ twin edges
$\{i,i'\}$, each of a large integer weight. The symbols are the vertices of $\mathcal G_2$, and each
edge of $\mathcal G_2$ contributes two hypotheses that move a small amount of probability
between its two ends in opposite directions. An output whose high set
contains exactly one end of an edge separates the two hypotheses of that
edge, and an output whose high set contains both ends or neither does
not. The mutual information of a staircase channel is therefore an
average over its high sets $\sS$, with the weights $\theta_\sS\bar u_\sS$, of
the cut values $\cut_{\mathcal G_2}(\sS)$, each multiplied by a factor that depends on
$\sS$ only through the prior average $\bar u_\sS$ of its column. The heavy twin
edges force every good high set to contain exactly one vertex of each
twin pair, and all such sets have the same prior average. Among
them, only the cut in $\mathcal G_1$ distinguishes one set from another, so the
optimum reveals the size of the largest cut. When $\eps$ is large, the
dependence of this factor on $\bar u_\sS$ would favor high sets with fewer
vertices. An extra symbol that carries most of the probability makes
$\bar u_\sS$ nearly $1$ for every set of vertices, and linear programming
duality bounds the contribution of the sets that contain it. Both
constructions attain the lower bound with a grouping of two or three
blocks, so the hardness also holds when the channel is restricted to a
grouping. Theorem~\ref{wone} of Section~\ref{sec:depm} complements
Theorem~\ref{cuthard}. It covers the mutual information, which
satisfies~\eqref{curved} with $p=2$, and shows that no algorithm computes
$U_\eps$ within an additive error $\alpha$ in time bounded by a function
of $m$ times a polynomial in the input length and $1/\alpha$, unless
FPT${}={}$W[1].

Apart from the decision problems with few actions, for which
Theorem~\ref{dec} gives an exact algorithm, the results of this section answer
\Qref{2} through groupings with two blocks. Under strong privacy, two
blocks keep nearly all of $U_\eps$ for the balanced $f$-informations and
the locally quadratic utilities. Choosing the two blocks is a norm
problem, so the fraction of $U_\eps$ that a polynomial-time algorithm
can find depends on how well this norm can be approximated. At a fixed
privacy level, the guarantees for two blocks include the factor
$\underline K_\eps/\overline K_\eps$ of Lemma~\ref{transfer}. This
factor contains $2e^{(1-p)\eps}/(a+2)$ for the $f$-informations in general,
$(2/(a+2))^p$ for those of order $1$ and for paired instances, and
$4/(a+2)^2$ for the locally quadratic utilities, so it decays as $\eps$
grows. Question \Qref{3} asks what fraction of $U_\eps$ the best
grouping keeps over the full privacy range when it may use any number of
blocks. Section~\ref{sec:grouping} answers it with a bound that does not
decay to zero. Its argument randomizes over many high sets instead of
comparing with a norm.

\section{The Cost of Grouping}\label{sec:grouping}
Section~\ref{sec:tradeoffs} closed with \Qref{3} of Section~\ref{sec:intro}.
This question asks what fraction of $U_\eps$ the best grouping keeps at a
fixed privacy level. For two hypotheses the best grouping keeps all of
$U_\eps$, because Ghazi et al.~\cite{spr} showed that $G_\eps=U_\eps$ for
every $f$-divergence. With three hypotheses a grouping can lose a
constant fraction of $U_\eps$ (Example~\ref{three} and
Proposition~\ref{pent}), and the loss comes from overlap. An optimal
staircase channel may place a symbol in the high sets of several
outputs, whereas a grouping places each symbol in exactly one block.
This section answers \Qref{3} through one rounding procedure that turns
overlapping high sets into disjoint blocks. The fraction of $U_\eps$ that
the procedure keeps depends on a nonnegative per-report utility only
through an exponent, which measures how fast the utility of a column
falls when its high set shrinks. For each exponent and each privacy
level, the procedure thus yields a lower bound on the fraction of
$U_\eps$ that the best grouping keeps, and the bound holds for all $m$,
$k$ and priors. The procedure can be made deterministic, and for guessing
the bound is the best possible. Proofs are in Appendix~\ref{app:grouping}. We start from
the procedure itself, because the exponent is defined by the loss that
the procedure incurs.

\subsection{One Rounding Procedure}\label{sec:round}
To turn overlapping high sets into disjoint blocks, we draw high sets at
random and assign each symbol to the first drawn set that contains it. A
drawn set loses the symbols that earlier draws have claimed, so it
enters the grouping as a random subset of itself. Suppose that
each symbol of a drawn set $\sS$ survives the earlier draws with
probability $\rho$. The mean indicator vector of the surviving block is
then $\rho\ind_\sS$. Since $\mu$ is convex, the expected utility of this
block is at least the utility of the column
$\ind+\rho a\ind_\sS$, whose likelihood vector is $(1-\rho)\ind+\rho \vu_\sS$.
The procedure therefore keeps a fraction of $\mu_\sS$ that depends on how
fast $\mu$ falls along the segment from $\ind$ to $\vu_\sS$, and the next
definition measures this rate.

\begin{definition}\label{def:shrink}
A per-report utility $\mu$ \emph{shrinks with exponent} $r>0$ if
\begin{equation}\label{shrinkeq}
\mu\bigl((1-\rho)\ind+\rho \vu\bigr)\ \ge\ \rho^{\,r}\mu(\vu)
\end{equation}
for every $0\le\rho\le1$ and every $\vu\in\R^m$ whose entries are all at
least $1$.
\end{definition}

Every column $\vu_\sS$ has entries at least $1$, so~\eqref{shrinkeq} applies
to every high set. A smaller exponent means a slower fall, and a nonnegative utility that shrinks with exponent $r$ shrinks with every larger exponent too, because $\rho^{r'}\le\rho^r$ for $r'\ge r$. An exponent
below one is possible only for a utility that vanishes at every $\vu$ with
entries at least $1$. Indeed, convexity and $\mu(\ind)=0$ give
$\mu((1-\rho)\ind+\rho \vu)\le\rho\,\mu(\vu)$, which is smaller than
$\rho^r\mu(\vu)$ when $r<1$, $0<\rho<1$ and $\mu(\vu)>0$. We therefore
consider exponents $r\ge1$.

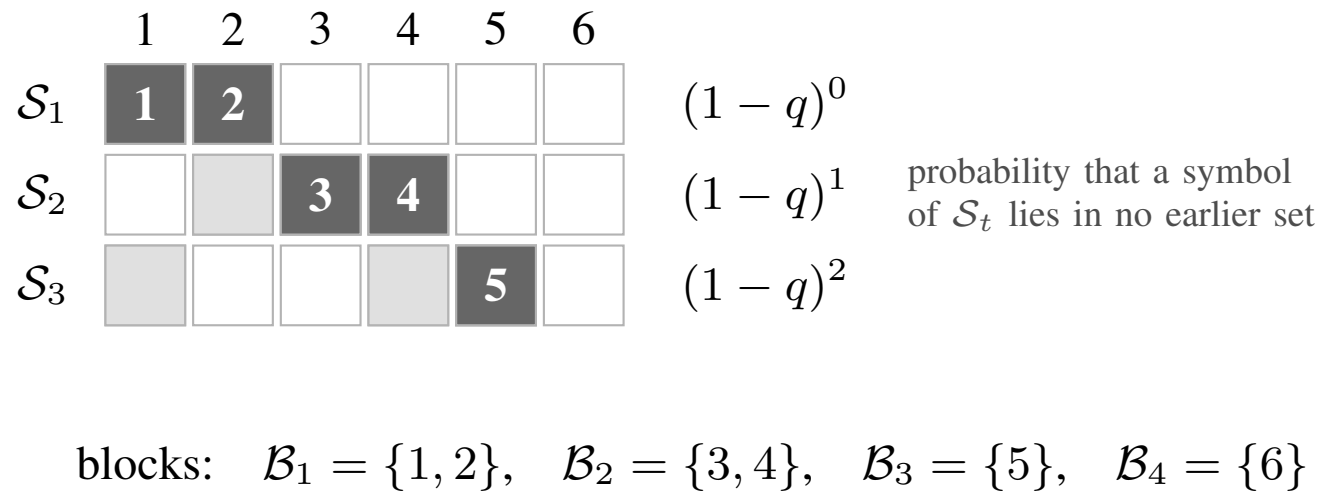
\begin{figure}[!htb]
\centering
\begin{tikzpicture}[
  cell/.style={minimum size=15pt,inner sep=0pt,draw=black!30,font=\small},
  setc/.style={cell,fill=black!12},
  hit/.style={cell,fill=black!60,text=white,font=\small\bfseries},
  emptyc/.style={cell,fill=white}]
\def\w{0.58}
\foreach \c in {1,...,6} \node[font=\small] at ({\c*\w},0.5) {\c};
\foreach \t/\members/\hits in {1/{1,2}/{1,2},2/{2,3,4}/{3,4},3/{1,4,5}/{5}} {
  \node[anchor=east,font=\small] at (0.2,{-(\t-1)*0.6}) {$\sS_{\t}$};
  \foreach \c in {1,...,6} \node[emptyc] at ({\c*\w},{-(\t-1)*0.6}) {};
  \foreach \c in \members \node[setc] at ({\c*\w},{-(\t-1)*0.6}) {};
  \foreach \c in \hits \node[hit] at ({\c*\w},{-(\t-1)*0.6}) {\c};
}
\node[anchor=west,font=\small] at (4.0,0) {$(1-q)^{0}$};
\node[anchor=west,font=\small] at (4.0,-0.6) {$(1-q)^{1}$};
\node[anchor=west,font=\small] at (4.0,-1.2) {$(1-q)^{2}$};
\node[anchor=west,font=\scriptsize,align=left,text=black!70] at (5.5,-0.6) {probability that a symbol\\ of $\sS_t$ lies in no earlier set};
\node[anchor=west,font=\small] at (0.0,-2.4) {blocks:\quad $\sB_1=\{1,2\}$,\quad $\sB_2=\{3,4\}$,\quad $\sB_3=\{5\}$,\quad $\sB_4=\{6\}$};
\end{tikzpicture}
\caption{The rounding procedure of Lemma~\ref{round} with $n=3$ draws on
six symbols. Each row is a drawn high set (shaded), and each symbol
joins the block of the first drawn set that contains it (dark). Symbol
$6$ lies in no drawn set and forms the final block $\sB_4$. A symbol of
$\sS_t$ lies in no earlier drawn set with probability $(1-q)^{t-1}$,
which~\eqref{shrinkeq} raises to the power $r$ in the sum $A_{r,n}(q)$
of~\eqref{avg}.}
\label{fig:round}
\end{figure}

With the exponent defined, we make the rounding procedure precise. We start
from a feasible solution $\vtheta$ of~\eqref{lp} and draw $n$ high sets
independently,
each equal to $\sS$ with probability proportional to $\theta_\sS$. Each symbol joins the
first drawn set that contains it, and the symbols that no drawn set
contains form a final block. We discard the empty blocks and apply
randomized response to the resulting partition. Figure~\ref{fig:round}
shows the procedure with three draws on six symbols. Symbol~$2$ lies in
the first two drawn sets and joins the block of the first, so the second
drawn set enters the grouping without it. Symbol~$6$ lies in no drawn
set and forms the final block on its own.

To bound what the procedure keeps, we need the probability that a
symbol of a drawn set escapes the earlier draws. Recall from
Section~\ref{sec:stair} that, by~\eqref{coverage}, a drawn set contains
each symbol with the same probability $q=(1-\thtot)/(a\thtot)$, where
$\thtot=\sum_\sS\theta_\sS$. This holds whatever the dependence among the symbols
of one draw. The expected column utility of a drawn set is
$\sum_\sS\theta_\sS\mu_\sS/\thtot=(1+aq)V(\vtheta)$. Since the draws are independent, a
symbol of the $t$-th drawn set escapes the $t-1$ earlier draws with
probability $(1-q)^{t-1}$. Applying~\eqref{shrinkeq} with this $\rho$ to
each drawn set turns their column utilities into a geometric sum. Finally, the
procedure produces at most $n+1$ blocks, so randomized response gives
each output the weight $1/(a+s)$ in~\eqref{groupval}, where $s\le n+1$
is the number of blocks, and this weight is at least $1/(a+n+1)$. These
three steps give the factor in the next lemma.

\begin{lemma}[Random groupings]\label{round}
Let $\mu\ge0$ be a per-report utility that shrinks with exponent $r$. Let
$\vtheta$ be feasible in~\eqref{lp} with utility
$V(\vtheta)=\sum_\sS\theta_\sS\mu_\sS>0$, and let $\thtot=\sum_\sS\theta_\sS$. Then
$q=(1-\thtot)/(a\thtot)$ lies in $(0,1)$, and for every $n\ge1$ the rounding
procedure with $n$ draws produces a random grouping whose expected
utility is at least $F_r(n)\,V(\vtheta)$, where
\begin{equation}\label{avg}
F_r(n)=\frac{1+aq}{a+n+1}\,A_{r,n}(q),\qquad
A_{r,n}(q)=\sum_{t=0}^{n-1}(1-q)^{rt}.
\end{equation}
In particular, some grouping has utility at least $F_r(n)\,V(\vtheta)$.
\end{lemma}

The proof of Lemma~\ref{round} uses four properties of $\mu$. It is sublinear,
it vanishes at $\ind$, it is nonnegative, and it shrinks with exponent
$r$. Nonnegativity lets the proof ignore the final block, whose utility
the bound does not track. The last property is the reason we assume a uniform prior for guessing. Suppose that the prior is not uniform, that hypothesis $j_0$ is the only most probable one, and that another hypothesis has positive probability. Then $\mu_{\mathrm{guess}}$ can be negative, but adding $\pi_{j_0}(\bar u-u_{j_0})$, which changes the utility of no channel by Lemma~\ref{linear}, gives the nonnegative utility $\max_j\pi_ju_j-\pi_{j_0}u_{j_0}$. This utility vanishes near $\ind$, where the analyst still names $j_0$, and is positive at a column on which some $j\ne j_0$ has $\pi_ju_j>\pi_{j_0}u_{j_0}$, so along the segment between them it is zero at first and positive farther on. No finite exponent satisfies~\eqref{shrinkeq} on such a segment.

Lemma~\ref{round} leaves the number of draws free, and the factor
depends on the solution only through $q$. Choosing the number of draws
balances two effects. More draws cover more symbols, whereas each draw
may add a block, and every added block lowers the guaranteed weight
$1/(a+n+1)$. The best
factor has no closed form in general, so the next lemma gives two lower
bounds on it.

\begin{lemma}[Number of draws]\label{draws}
Let $a>0$, $0<q<1$ and $r\ge1$, define $F_r$ by~\eqref{avg}, and extend it
to $n=0$ by the empty sum, so $F_r(0)=0$.
\begin{enumerate}
\item[(a)] If $T$ is a random nonnegative integer
with $\mathbb ET=1/q-1$, then
\begin{equation}\label{mixed}
\max_{n\ge1}F_r(n)\ \ge\ \frac{q\,(1-\mathbb E(1-q)^{rT})}{1-(1-q)^r},
\end{equation}
which equals $1-\mathbb E(1-q)^T$ for $r=1$ and
$(1-\mathbb E(1-q)^{2T})/(2-q)$ for $r=2$.
\item[(b)] For $n=\lfloor1/q\rfloor$, $F_r(n)\ge A_{r,n}(1/n)/(n+1)$.
\end{enumerate}
\end{lemma}

Part~(a) averages over a random number of draws when no single choice
is easy to analyze. The bound is an average of $F_r(T)$ weighted by
$a+T+1$, so it is a guarantee for the best fixed number of draws, and we
never run the procedure with a random number of draws. Part~(b) fixes
$n=\lfloor1/q\rfloor$, the largest number of draws for which each symbol
lies in at most one drawn set on average. Section~\ref{sec:const} uses
part~(b) to bound the constant of every exponent and part~(a) to sharpen
it for exponent two.

Lemma~\ref{round} applies to any utility whose exponent is known, so
before turning to constants we find the exponent of each running example
and of a family of $f$-informations that attains every exponent $r\ge1$.

\begin{lemma}[Shrinking]\label{shrink}
\begin{enumerate}
\item[(a)] If $\mu(\vu+t\ind)=\mu(\vu)$ whenever $\vu$ and $\vu+t\ind$ have
nonnegative entries, then $\mu$ shrinks with exponent $1$, and
\eqref{shrinkeq} holds with equality. Guessing under a uniform prior and
the total variation information under every prior have this property.
\item[(b)] For every $p\ge1$, the $f$-information with $f(t)=|t-1|^p$
shrinks with exponent $p$ under every prior. For $p=1$ it is the total
variation information, and for $p=2$ it is the $\chi^2$-information.
\item[(c)] The mutual information shrinks with exponent $2$ under every
prior.
\item[(d)] Let $\mu_f$ be an $f$-information with order of contact $p$,
and suppose that $\mu_f(\vu_\sS)>0$ for some $\sS$. If $\mu_f$ shrinks with
exponent $r$, then $r\ge p$.
\end{enumerate}
\end{lemma}

Part~(a) holds because a utility that ignores shifts along $\ind$ is
linear on the segment from $\ind$ to $\vu$. For the $f$-information of
part~(b), the utility at $(1-\rho)\ind+\rho \vu$ is $\rho^p$ times a quantity
that only grows as $\rho$ decreases. The mutual information and its
derivative along the segment both vanish at $\ind$, so the mutual
information grows at most quadratically at first. The proof in
Appendix~\ref{app:grouping} shows that the second derivative of the
mutual information along the segment is nonincreasing in $\rho$, and this
keeps the mutual information above $\rho^2\mu(\vu)$ for every $\rho$. Part~(d) holds because, along the segment from $\ind$ to $\vu_\sS$,
the utility of an $f$-information with order of contact $p$ is at most a
constant times $\rho^p$, so~\eqref{shrinkeq} fails for small $\rho$ when
$r<p$. The function $|t-1|^p$ has order of contact $p$ and the mutual
information has order of contact $2$, so the exponents of parts~(b)
and~(c) cannot be lowered on any instance with a column of positive
utility. Nor can guessing shrink with an exponent below one, because
such an exponent is possible only for a utility that vanishes at every
$\vu$ with entries at least $1$. With these exponents, Theorem~\ref{constthm} in
Section~\ref{sec:const} applies to each running example.

\subsection{Constants for Every Exponent}\label{sec:const}
For an optimal solution, $V(\vtheta)=U_\eps$, so Lemma~\ref{round}
bounds $G_\eps/U_\eps$ from below by a factor that depends on the
instance only through the coverage probability $q$. We choose the number
of draws that makes the factor largest, and then we take the worst case
over $q$. For $\eps>0$ and $r\ge1$ these two steps define
\begin{equation}\label{cconst}
C_r(\eps)=\inf_{0<q<1}\ \max_{n\ge1}\ F_r(n),
\end{equation}
where $F_r$ is the factor~\eqref{avg} with $a=e^\eps-1$. The maximum over $n$
exists, because $F_r(1)>0$ and $A_{r,n}(q)\le1/(1-(1-q)^r)$ for every
$n$, so that $F_r(n)\to0$ as $n\to\infty$. The next theorem shows that $C_r(\eps)$ bounds
$G_\eps/U_\eps$ from below for every utility that shrinks with exponent
$r$. Because $C_r(\eps)$ has no closed form in general, the theorem adds a
lower bound $\underline C_r$ that holds at every privacy level. The theorem bounds
$G_\eps$ from below, rather than the ratio $G_\eps/U_\eps$, so
that it covers the instances with $U_\eps=0$.

\begin{theorem}\label{constthm}
Let $r\ge1$, and let $\mu\ge0$ be a per-report utility that shrinks with
exponent $r$. Then, for every $m$, $k$, $\eps>0$, prior and
$\vp_1,\dots,\vp_m$,
\[
G_\eps\ \ge\ C_r(\eps)\,U_\eps .
\]
Moreover, $C_r(\eps)\ge \underline C_r$ for every $\eps>0$, where
\begin{equation}\label{cr}
\underline C_r=\inf_{n\ge1}\frac{A_{r,n}(1/n)}{n+1}>0 .
\end{equation}
In particular, the bound holds with $r=1$ for guessing under a uniform
prior. Under every prior, it holds with $r=1$ for the total variation
information, with $r=2$ for the mutual information and the
$\chi^2$-information, and with $r=p$ for the $f$-information with
$f(t)=|t-1|^p$.
\end{theorem}

The theorem answers \Qref{3} for every utility whose exponent is known.
Whatever $m$, $k$ and the prior, the best grouping keeps at least the
fraction $C_r(\eps)$ of $U_\eps$, and this fraction is never below
$\underline C_r$. The proof applies Lemma~\ref{round} to an optimal solution, with
the number of draws that is best for its coverage probability $q$. For the bound
$\underline C_r$, the proof fixes $q$ and uses the $\lfloor1/q\rfloor$ draws of
Lemma~\ref{draws}(b). The terms of~\eqref{cr} tend to $(1-e^{-r})/r$ as
$n\to\infty$, so $\underline C_r\le1/r$. The designs of Section~\ref{sec:groupex}
show that $C_1(\eps)$ is sharp. For every exponent $r>1$ it is open whether
some utility that shrinks with exponent $r$ has instances on which the
best grouping keeps only about the fraction $C_r(\eps)$ of $U_\eps$.

To evaluate $C_r(\eps)$, we need the maximizing number of draws
in~\eqref{cconst}. Lemma~\ref{unimodal} in Appendix~\ref{app:grouping}
shows that $F_r(n)$ is unimodal in $n$, so this maximum is attained at
the first integer $n\ge1$ with $(1-q)^{rn}(a+n+1)\le A_{r,n}(q)$.

For exponent one we write the constant in terms of $s=n+1$, the largest
number of blocks that the procedure can produce, because
Section~\ref{sec:groupex} compares the guarantee of the procedure with
the best grouping that has $s$ blocks. Then $F_1(n)=v_s(q)$, where
\begin{equation}\label{cguess}
C(\eps)=C_1(\eps)=\inf_{0<q<1}\ \max_{s\ge2}\ v_s(q),\qquad
v_s(q)=\frac{1+aq}{a+s}\sum_{j=0}^{s-2}(1-q)^j .
\end{equation}
For this exponent, part~(b) of Lemma~\ref{unimodal} shows that the infimum over
$q$ is attained where two consecutive guarantees $v_s$ and $v_{s+1}$ tie,
which reduces the computation of $C(\eps)$ to one equation in $q$ for each
$s$. Theorem~\ref{constthm} does not say how large these constants are,
or how they change with the privacy level and the exponent. The next
proposition describes this dependence and sharpens the bound $\underline C_r$ for
the exponents one and two.

\begin{proposition}\label{cprops}
Let $\eps>0$.
\begin{enumerate}
\item[(a)] For every $r\ge1$, $1/(a+2)\le C_r(\eps)\le C(\eps)\le e^\eps/2$, so
$C_r(\eps)\to1/2$ as $\eps\to0$. Moreover, $C_r(\eps)$ is nonincreasing in $r$.
\item[(b)] $\underline C_1=1/2$, so $C(\eps)\ge1/2$. The function $C$ is strictly
increasing on $(0,\infty)$, $C(\ln2)=5/9$, and $C(\eps)\to1-1/e$ as
$\eps\to\infty$.
\item[(c)] $C_2(\eps)\ge(1-e^{-2})/2\approx0.432$.
\end{enumerate}
\end{proposition}

By part~(a), the guarantees $C_r(\eps)$ of all exponents have the same limit, one half, as $\eps\to0$. For
exponent one, a weaker privacy constraint always raises $C(\eps)$, but by
part~(b) it tends only to $1-1/e$. On a fixed instance of guessing with $U_\eps>0$ for some $\eps$, the ratio $G_\eps/U_\eps$ does tend to one as $\eps\to\infty$, because randomized
response on the blocks of the maximum a posteriori grouping reports the
correct block with probability tending to one. The two statements agree
because the hard instances change with $\eps$. Under weak privacy, no
grouping keeps much more than the fraction $1-1/e$ on the designs of
Section~\ref{sec:groupex} whose coverage probability is close to
$(e-2)/a$, and this coverage probability shrinks as $\eps$ grows.

For exponent two, part~(c) improves on $\underline C_2$, which is at most the term
$133/324\approx0.410$ of~\eqref{cr} with $n=3$. The proof of part~(c) uses
Lemma~\ref{draws}(a) instead of Lemma~\ref{draws}(b). If $q\ge1/2$, one draw already
gives the factor $1/2$. Otherwise the proof averages over the two
integers next to $1/q-1$ and bounds~\eqref{mixed} separately for
$q\le1/3$ and for $1/3\le q\le1/2$.

Theorem~\ref{constthm} shows that some grouping keeps at least the
fraction $C_r(\eps)$ of $U_\eps$, because a random grouping keeps this
fraction in expectation. The theorem gives no way to find such a grouping
without sampling.

\subsection{Deterministic Rounding}\label{sec:det}
The method of conditional expectations gives a deterministic algorithm
that meets the guarantee of Theorem~\ref{constthm} whenever an optimal
solution with polynomially many high sets can be found. We fix the draws
one at a time and track a potential, which adds the column utilities of
the blocks formed so far to a lower estimate of what the remaining draws
contribute. The estimate replaces each
future block by its mean column. Let $\mathcal X$ be the set of symbols that no
draw has claimed yet. A set $\sS$ chosen $t$ steps after the next draw keeps
each symbol of $\sS\cap \mathcal X$ with probability $(1-q)^t$, so, by convexity,
the expected utility of its block is at least the utility of the column
$\ind+a(1-q)^t\ind_{\sS\cap \mathcal X}$. The average of the potential over the
next draw is at least its current value, so some candidate for the next
draw keeps the potential from falling. At the start the potential is at least the bound of
Lemma~\ref{round}, and at the end it is the sum of the column utilities of the blocks that the draws form. The final block of unclaimed symbols is left out of the potential, which is safe because its utility is nonnegative.

The potential averages over the high sets of the solution, so the
algorithm needs a solution with polynomially many high sets, and two
settings supply such a solution. For a fixed number of hypotheses,
Theorem~\ref{fixedalg} computes a channel within $\alpha$ of $U_\eps$.
For guessing, the program of Corollary~\ref{bayes} computes an optimal
channel with $m$ outputs for any $m$. In both cases, splitting each
column along the level sets of its entries, as in
Section~\ref{sec:stair}, gives a feasible solution of~\eqref{lp} with at
most $k+1$ high sets per column. Combining the potential with these
solutions gives the next theorem.

\begin{theorem}[Deterministic rounding]\label{detround}
Let $\mP$ and $e^\eps>1$ be rational.
\begin{enumerate}
\item[(a)] Fix $m$ and an integer $r\ge1$, and let $\mu\ge0$ be a
per-report utility that shrinks with exponent $r$ and meets the
hypothesis of Theorem~\ref{fixedalg}. For every rational $\alpha>0$, a
grouping with utility at least $C_r(\eps)\,(U_\eps-\alpha)$ can be computed
deterministically in time polynomial in $k$, $\log(1/\alpha)$ and the
length of $\mP$ and $e^\eps$.
\item[(b)] For guessing under a uniform prior, a grouping with utility
at least $C(\eps)\,U_\eps\ge U_\eps/2$ can be computed deterministically in
time polynomial in $m$, $k$ and the length of $\mP$ and $e^\eps$.
\end{enumerate}
\end{theorem}

The theorem turns the existence statement of Theorem~\ref{constthm} into
an algorithm, at the cost of the additive error $\alpha$ in part~(a).
Part~(a) asks for an integer exponent because the algorithm compares
the factors $F_r(n)$ exactly, and these factors are rational when $r$
is an integer. By the remark after Definition~\ref{def:shrink}, a utility
that shrinks with exponent $r$ shrinks with exponent $\lceil r\rceil$,
so part~(a) applies to every exponent, with
the constant $C_{\lceil r\rceil}(\eps)$. In part~(a) the additive error
$\alpha$ comes only from
Theorem~\ref{fixedalg} and from the approximate values of $\mu$. In
part~(b) both sources disappear, because the program of
Corollary~\ref{bayes} is solved exactly and the guessing utility of a
rational column is a rational number. By Proposition~\ref{upper} below,
no algorithm that returns a grouping can guarantee a larger fraction than
$C(\eps)$ on every instance of guessing with a uniform prior, so part~(b)
is best possible among such algorithms.

\subsection{Grouping Constants for the Running Examples}\label{sec:groupex}
Theorem~\ref{constthm} gives each running example a guarantee once
Lemma~\ref{shrink} supplies its exponent. To know whether a guarantee
can be improved, we need instances on which every grouping loses part of
$U_\eps$, ideally as much as the guarantee allows, and we look for them
in each running example. For guessing these instances show that $C(\eps)$
is sharp. For the total variation information the two-block bound of
Section~\ref{sec:apply} is larger than $C(\eps)$ under strong privacy, and
for the mutual information a gap remains between the guarantee and the
instances we find.

\parhead{Guessing} Guessing under a uniform prior shrinks with exponent
one, so Theorem~\ref{constthm} applies with $r=1$ and gives
$G_\eps\ge C(\eps)\,U_\eps\ge U_\eps/2$. To see that a grouping can
lose any part of $U_\eps$, we start from a smallest instance on which every grouping is strictly suboptimal, which has three symbols and three hypotheses.

\begin{example}\label{three}
Consider guessing under a uniform prior with three symbols and three
hypotheses, in which each hypothesis is uniform on a different pair of
symbols. An optimal channel has three outputs whose high sets are the
three pairs of symbols, so every symbol lies in the high sets of two
outputs. The best grouping has blocks of sizes $2$ and $1$, and $G_\eps/U_\eps=(a+3/2)/(a+2)=(2e^\eps+1)/(2e^\eps+2)$,
which is below one for every $\eps>0$ and tends to $3/4$ as $\eps\to0$.
\end{example}

In Example~\ref{three} a grouping loses because it cannot place a symbol
in two high sets. The instance does not reach the bound of
Theorem~\ref{constthm}, because $(2e^\eps+1)/(2e^\eps+2)$ exceeds $C(\eps)$ at every
privacy level. To show that $C(\eps)$ is sharp, we need, for every
$\gamma>0$, an instance on which every grouping keeps at most the fraction
$C(\eps)+\gamma$ of $U_\eps$. This requires the exact value of $U_\eps$
and an upper bound on every grouping, including the groupings that the procedure
never produces. For guessing there is a closed form for $U_\eps$ when
each hypothesis is uniform on a set of symbols, the sets have a common
size, and every symbol lies in the same number of these sets.

\begin{lemma}[Design instances]\label{design}
Consider guessing under a uniform prior. Let
$\sS_1,\dots,\sS_m\subseteq[k]$ be sets of size $qk$ such that every symbol
lies in exactly $qm$ of them, where $0<q<1$, and let $\vp_j$ be uniform on
$\sS_j$. Then $\bar{\vp}$ is uniform, an optimal channel has one output for
each $j$, with high set $\sS_j$ and weight $1/(m(1+aq))$, and $U_\eps=(a/m)(1-q)/(1+aq)$.
\end{lemma}

The proof bounds the ratio $\mu_\sS/\bar u_\sS$ of Lemma~\ref{ratio} by a
function of $|\sS|$ alone, which is largest when $\sS$ has $qk$ symbols, as
each $\sS_j$ does. With $U_\eps$ known on a design, it remains to bound
every grouping. In the optimal channel of Lemma~\ref{design}, each symbol lies in the high sets
of $qm$ outputs, one for each hypothesis whose set contains it. A
grouping instead puts each symbol in a single block. On the output of
each block the analyst names a single hypothesis, and we say that the
grouping guesses that hypothesis. A grouping with $s$ blocks therefore
guesses at most $s$ hypotheses, and it can guess correctly only on the
symbols in the union of their sets. The baseline term $\pi_{\max}\bar u$
of $\mu_{\mathrm{guess}}$, however, is subtracted on every symbol. To bound every
grouping on a design, it is enough to bound the fraction of symbols that
the sets of any $s$ hypotheses cover.

The definition of $C(\eps)$ determines how small this fraction must be. By
Lemma~\ref{round}, $v_s(q)$ is the guarantee of the procedure with $s-1$
draws, each of which contains a given symbol with probability $q$. For
the best grouping to keep no more than this guarantee, the sets of any
$s$ hypotheses should cover no more symbols than $s$ independent draws
would, that is, at most the fraction $1-(1-q)^s$. We therefore need
designs in which the sets of the guessed hypotheses behave like
independent random draws.

The subset design has this property in the limit of many
hypotheses. For a $q$ such that $qm$ is an integer, we take the symbols to be the $qm$-element subsets of
$[m]$, so that each symbol is a set of hypotheses, and we let hypothesis
$j$ be uniform on the symbols that contain $j$. Every symbol then lies in
$qm$ of these sets, so Lemma~\ref{design} applies. A
symbol lies outside the sets of $s$ given hypotheses exactly when it
contains none of them. As $m$ grows with $q$ fixed, the fraction
of such symbols tends to $(1-q)^s$, which is the probability that $s$
independent draws all miss a given symbol. For finite $m$ this fraction
is the product of the $s$ factors $(m-qm-t)/(m-t)$ for $0\le t<s$. Each
factor is at most $1-q$, so the sets of the guessed hypotheses cover somewhat more
symbols than independent draws would. The instance of
Example~\ref{three} is the member with $m=3$ and $q=2/3$.

\begin{figure}[t]
\centering
\begin{tikzpicture}[scale=1.5,
  lab/.style={circle,draw,thick,minimum size=7mm,inner sep=0pt},
  hit/.style={line width=1.6pt},
  both/.style={line width=1.2pt,double,double distance=2.2pt},
  miss/.style={thin,dashed,black!55},
  sym/.style={font=\footnotesize,fill=white,inner sep=1.5pt}]
\node[lab,fill=black!18,very thick] (1) at (0,2) {$1$};
\node[lab,fill=black!18,very thick] (2) at (2,2) {$2$};
\node[lab] (3) at (2,0) {$3$};
\node[lab] (4) at (0,0) {$4$};
\draw[both] (1) -- node[sym,above=1pt,fill=none] {$\{1,2\}$} (2);
\draw[hit] (1) -- node[sym,left=1pt,fill=none] {$\{1,4\}$} (4);
\draw[hit] (2) -- node[sym,right=1pt,fill=none] {$\{2,3\}$} (3);
\draw[hit] (1) -- node[sym,pos=0.25] {$\{1,3\}$} (3);
\draw[hit] (2) -- node[sym,pos=0.25] {$\{2,4\}$} (4);
\draw[miss] (3) -- node[sym,below=1pt,fill=none] {$\{3,4\}$} (4);
\end{tikzpicture}
\caption{The subset design of Proposition~\ref{upper} with $m=4$
and $q=1/2$. The hypotheses are the vertices, the six symbols are the
edges, and hypothesis $j$ is uniform on the three edges at vertex $j$. The guessed hypotheses $1$ and $2$ are shaded, and the edges
that meet them are thick. The edge $\{1,2\}$, which both of their sets
contain, is drawn double, and the edge $\{3,4\}$, which neither set
contains, is dashed.}
\label{fig:design}
\end{figure}
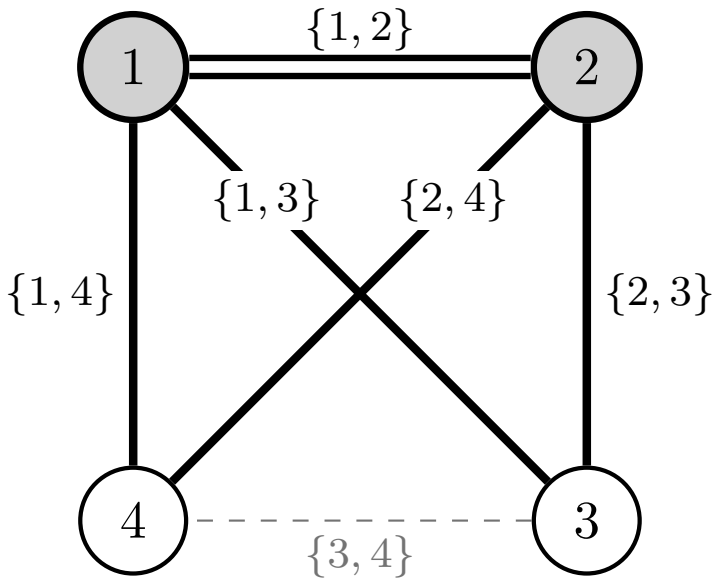

Figure~\ref{fig:design} shows the case $m=4$ and $q=1/2$, in which the
symbols are the six edges of a complete graph on the four hypotheses and
each hypothesis is uniform on the three edges at its vertex. In the optimal channel of Lemma~\ref{design}, every edge lies in the high sets of two outputs, one
for each of its endpoints. A grouping that guesses hypotheses $1$ and $2$
can guess correctly only on the edges that meet one of them. There are
five such edges, fewer than $3+3=6$ because both sets contain the edge
$\{1,2\}$. Their share $5/6$ of the edges exceeds the share $3/4$ that
two independent draws with $q=1/2$ would cover, and the difference is the
excess of a finite design described in the previous paragraph. The edge $\{3,4\}$ adds nothing to the
probability of a correct guess, yet it still counts in the baseline
term.

It remains to compute the fraction of $U_\eps$ that a grouping keeps on
these designs. The baseline term cancels exactly the gain on the symbols
that one guessed hypothesis covers, which make up the fraction $q$ of all
symbols. A grouping with one block therefore keeps nothing, and a
grouping with $s$ blocks keeps only the gain on the symbols that the
other $s-1$ guessed hypotheses add. Among the symbols that the first
guessed hypothesis misses, these hypotheses cover a fraction that tends
to $1-(1-q)^{s-1}$ as $m$ grows. This limit is the probability that $s-1$
independent draws cover a given symbol. Randomized response gives each of
the $s$ outputs the weight $1/(a+s)$. Dividing by $U_\eps$ from Lemma~\ref{design} then bounds the fraction of $U_\eps$ that any grouping with $s$ blocks keeps, and for each fixed $s$ this bound tends to $v_s(q)$. The proof of the next proposition also controls the groupings with many blocks, so in the limit no grouping on these designs keeps more than the procedure guarantees. The proposition then chooses $q$ so that $\max_{s\ge2}v_s(q)$ is close to $C(\eps)$.

\begin{proposition}\label{upper}
Consider guessing under a uniform prior. For every $\eps>0$ and $\gamma>0$,
some subset design satisfies
$G_\eps\le(C(\eps)+\gamma)\,U_\eps$ with $U_\eps>0$.
\end{proposition}

Together with Theorem~\ref{constthm}, Proposition~\ref{upper} shows that
$C(\eps)$ is the infimum of $G_\eps/U_\eps$ over instances of guessing with
a uniform prior and $U_\eps>0$. Since guessing under a uniform prior
shrinks with exponent one, no constant larger than $C(\eps)$ can hold in
Theorem~\ref{constthm} for the whole class of utilities that shrink with
exponent one. By Proposition~\ref{cprops}(b), $C$ is strictly increasing
with limit $1-1/e$, so $C(\eps)<1-1/e$. At every privacy level,
Proposition~\ref{upper} then gives instances of guessing on which every
grouping loses more than the fraction $1/e\approx0.368$ of $U_\eps$, and
under strong privacy the loss approaches one half.

\parhead{Total variation information} The total variation information
shrinks with exponent one under every prior, so Theorem~\ref{constthm}
applies to it with $r=1$ as well. Section~\ref{sec:apply} gave the bound
$G_\eps\ge\frac2{a+2}U_\eps$ through two blocks. Together the two results
give $G_\eps/U_\eps\ge\max\{2/(a+2),\,C(\eps)\}$
on every instance with $U_\eps>0$. The bound $2/(a+2)$ tends to one under
strong privacy, so in that limit a grouping with two blocks keeps nearly
all of the total variation information, whereas for guessing the best
grouping can lose almost half of $U_\eps$. As $\eps$ grows, the bound
$2/(a+2)$ decays while $C(\eps)$ increases, so $C(\eps)$ is the better of the
two bounds under weak privacy. Guessing and the total variation information
shrink with the same exponent, so the exponent alone does not decide how
much grouping loses under strong privacy. We do not know whether either
bound is sharp for the total variation information.

\parhead{Mutual information} The mutual information shrinks with
exponent two, so Theorem~\ref{constthm} and Proposition~\ref{cprops}(c)
give $G_\eps\ge C_2(\eps)\,U_\eps\ge\frac{1-e^{-2}}2\,U_\eps$.
Unlike $C(\eps)$ for guessing, this bound is not known to be attained on
any instance, so we look for instances on which a grouping loses part of
the mutual information. Three hypotheses already suffice for a grouping
to lose a constant fraction. The next instance places five symbols around a
circle. In the limit of weak signals every $f$-information with
order of contact two and balanced constants reduces to the same
quadratic form, so the instance serves all of them at once.

\begin{proposition}\label{pent}
Let $k=5$, $m=3$ and $\vpi$ uniform, and let
$p_j(x)=\bigl(1+\delta\cos(2\pi x/5-2\pi j/3)\bigr)/5$. Let $\mu_f$ be an
$f$-information with order of contact $2$ and balanced constants, for
example the mutual information. For $\eps=1$,
\[
\limsup_{\delta\to0}\frac{G_\eps}{U_\eps}\ \le\ \frac{2(2e+3)}{5(e+2)}\Bigl(1+\frac{2e+3}{(3+\sqrt5)(e+4)}\Bigr)\ <\ 0.89 ,
\]
and therefore $G_\eps\le0.89\,U_\eps$ for every sufficiently small
$\delta>0$.
\end{proposition}

On this instance a grouping thus loses at least the fraction $0.11$ of
$U_\eps$ for every such $f$-information. The proof represents symbol $x$
by the unit vector of $\R^2$ at the angle $2\pi x/5$. As
$\delta\to0$, the column utility of a high set $\sS$ divided by $\delta^2$
then tends to a multiple of the squared length of the sum of these
vectors over $\sS$, divided by $\bar u_\sS$. The channel whose five outputs
have the five pairs of neighbors on the circle as high sets is feasible,
because every symbol lies in exactly two of these pairs. A grouping
cannot reproduce this overlap, and in the limit every grouping keeps less
than $0.89$ of the utility of the overlapping channel. We do not claim
that the overlapping channel is optimal. The bound needs only that
$U_\eps$ is at least its utility.

To show that grouping can lose more of the mutual information than on
the five-symbol instance, we return to the subset designs of
Proposition~\ref{upper}. Lemma~\ref{design} gives $U_\eps$ on these
designs only for guessing, but their symmetry is enough to evaluate
$U_\eps$ for the mutual information too. Recall that Lemma~\ref{ratio}
bounds $U_\eps$ from above by $\max_\sS\mu_\sS/\bar u_\sS$. When permutations
of the symbols can take any symbol to any other without changing the
problem, this bound is attained.

\begin{lemma}[Symmetric instances]\label{symm}
Let $\mathfrak G$ be a group of permutations of $[k]$ that acts transitively
on the symbols. Suppose that for each $\mathfrak g\in\mathfrak G$ there is a
permutation $j\mapsto\mathfrak gj$ of the hypotheses such that
$\pi_{\mathfrak gj}=\pi_j$ and $p_{\mathfrak gj}(\mathfrak gx)=p_j(x)$ for every $j$ and
every $x\in[k]$, and such that $\mu$ is unchanged when this permutation permutes
the entries of its argument. Then $U_\eps=\max_{\sS\subseteq[k]}\mu_\sS/\bar u_\sS$.
\end{lemma}

All three running examples meet the condition on $\mu$, because each
treats the hypotheses alike apart from the prior and the permutation $j\mapsto\mathfrak gj$ preserves
the prior. The proof builds a feasible channel from the
relabelings $\mathfrak g\sS$ of a single set $\sS$ with the largest ratio. The relabelings
preserve the ratio, and transitivity spreads them evenly over the alphabet,
so every symbol is covered equally. On a subset design, the
permutations of the $m$ hypotheses provide the group $\mathfrak G$. Any
single set $\sS$ then gives the lower bound $U_\eps\ge\mu_\sS/\bar u_\sS$, which
we compare with an upper bound on every grouping.

\begin{proposition}\label{cert}
On the subset design with $m=6$ and $q=2/3$, which has $15$
symbols, under a uniform prior and at $e^\eps=14/3$, the mutual information
satisfies $G_\eps<0.799\,U_\eps$.
\end{proposition}

The proof in Appendix~\ref{app:grouping} bounds $U_\eps$ from below
through Lemma~\ref{symm} with one set $\sS$ and bounds $G_\eps$ from above
by a recurrence over the blocks of a grouping. It encloses every
logarithm between a truncated series and that series plus a bound on its
tail. At this privacy level, the worst case of
$G_\eps/U_\eps$ for the mutual information therefore lies between
$C_2(\eps)$ and $0.799$, where $C_2(\eps)\ge(1-e^{-2})/2\approx0.432$ by
Proposition~\ref{cprops}(c). The exact worst case, as a function of
$\eps$, remains open.

\section{Conclusion}\label{sec:conclusion}
This paper studied how to design one locally private report when an
analyst must decide among three or more hypotheses. For two hypotheses
and any $f$-divergence objective, an optimal channel ranks the symbols
by their likelihood ratio and applies randomized response to blocks of
the ranking, and Ghazi et al.~\cite{spr} asked whether a comparable
characterization holds with more hypotheses. Our answer is that
hyperplanes take the place of the ranking. Leaving aside symbols that
never occur, each high set of an optimal staircase channel contains
every symbol strictly on one side of a hyperplane in the
likelihood-ratio space augmented by a dual price, and no symbol strictly
on the other side. This geometry is what makes the problem tractable for
a fixed number of hypotheses. At each trial dual vector, the algorithm
needs to check only polynomially many candidate high sets. Suppose that the hypotheses and $e^\eps$ are rational and that the utility can be evaluated at a rational vector to $b$ bits in time polynomial in $b$ and the length of the vector. The algorithm then computes an exactly private channel within any additive error $\alpha$ of the optimal utility in time polynomial in the alphabet size, $\log(1/\alpha)$ and the input length. The degree of this polynomial grows with the number of hypotheses. For an $f$-information that is curved at one, under the hypotheses of Theorem~\ref{wone} and unless
FPT${}={}$W[1], no algorithm computes the optimal utility within
$\alpha$ in a running time bounded by a computable function of the
number of hypotheses times a polynomial in the input length and
$1/\alpha$. Unlike blocks of a ranking, the high sets of different
outputs can overlap, and on some instances every grouping is strictly
suboptimal.

As the number of hypotheses grows, the utility decides how closely an
efficient algorithm can approach the optimum, and a different feature
of the utility governs each class of Fig.~\ref{fig:classes}. For a
decision problem, the finite set of actions turns channel design into an
exact linear program whose size is polynomial in the number of actions,
the number of hypotheses and the alphabet size. For an $f$-information,
the order $p$ at which $f$ leaves its tangent at one sets the scaling of the optimal utility under strong privacy, since its ratio to $(e^\eps-1)^p$ converges as $\eps\to0$. At every privacy level, the $p$-th power of the $\infty\to p$ norm of a matrix built from the hypotheses and the prior determines the optimal utility and the utility of the best grouping up to multiples that depend only on $f$ and $\eps$. For a locally quadratic
utility, a quadratic form plays the role of the norm. These bounds let
the approximation algorithms and hardness results for the norm and the
quadratic form apply to channel design. For the mutual information
under a uniform prior, a randomized polynomial-time algorithm attains an
expected approximation factor that tends to $2/\pi$ as privacy
strengthens, and unless NP${}={}$RP no such algorithm attains a larger limiting factor. For an $f$-information with $p>2$ under the hypotheses of Theorem~\ref{hardp}, no constant factor is attainable unless P${}={}$NP. With the rational prior given as part of the input, computing the optimal mutual information exactly is NP-hard at each fixed rational $e^\eps$, even among
groupings.

When a grouping is required, our randomized rounding procedure produces
a grouping whose expected utility is at least $C_r(\eps)\,U_\eps$ for
every nonnegative utility that shrinks with exponent $r$. The method of
conditional expectations removes the randomness. For a fixed number of hypotheses and an integer exponent $r$, under the assumptions of Theorem~\ref{detround}, it finds a grouping with utility at least
$C_r(\eps)(U_\eps-\alpha)$, and for guessing under a uniform prior it
finds one with utility at least $C(\eps)\,U_\eps$. For guessing the
exponent is one, and the fraction $C(\eps)$ is sharp. It rises from one
half under strong privacy to $1-1/e$ under weak privacy, so the best
grouping never loses more than half of the optimal utility but can lose
more than the fraction $1/e$.

Our results concern one private report of a single observation under
pure, non-interactive local privacy, with a finite alphabet and
hypotheses known to the designer.  Within
our setting, it is open for every exponent $r>1$ whether some utility
has instances on which the best grouping keeps only about the fraction
$C_r(\eps)$. The question we consider most important concerns the
mutual information, which shrinks with exponent two. The best grouping
keeps at least $C_2(\eps)\ge(1-e^{-2})/2\approx0.432$ of the optimal
mutual information at every privacy level, and on a subset design with
six hypotheses at $e^\eps=14/3$ it keeps less than $0.799$. What
fraction of the optimal mutual information does the best grouping keep
in the worst case, as a function of $\eps$?

\appendices
\section{Proofs for Section~\ref{sec:problem}}\label{app:problem}
We prove the lemmas of Section~\ref{sec:problem} in the order in which
they appear. Throughout, $0\log0=0$. When $\bar u=0$, every $u_j$ with $\pi_j>0$ is
zero, and $\mu_{\mathrm{MI}}(\vu)=0$ by definition.

\begin{proof}[Proof of Lemma~\ref{linear}]
The likelihood vectors of the outputs sum to $\ind$, as noted after the
definition of $\vu(y)$, so linearity gives
$\sum_y\vl\cdot\vu(y)=\vl\cdot\bigl(\sum_y\vu(y)\bigr)=\vl\cdot\ind$. If $\vl\cdot\ind=0$, the
utilities of $\mu$ and $\mu+\vl\cdot\vu$ therefore differ by zero on every
channel.
\end{proof}

\begin{proof}[Proof of Lemma~\ref{scores}]
We check sublinearity and the value at $\ind$ for each function, and
then nonnegativity. The guessing utility is a maximum of linear
functions minus a linear function, so it is positively homogeneous and
subadditive, and $\mu_{\mathrm{guess}}(\ind)=\pi_{\max}-\pi_{\max}=0$.
The total variation information is a nonnegative combination of absolute
values of linear functions, so it is sublinear and nonnegative, and every
term vanishes at $\ind$. For the mutual information, scaling $\vu$ leaves every ratio $u_j/\bar u$
unchanged, which gives homogeneity. The log-sum inequality, applied to
the pairs $(u_j,u'_j)$ and $(\bar u,\bar u')$, bounds the term of $\vu+\vu'$
for hypothesis $j$ by the sum of the terms of $\vu$ and $\vu'$, and summing
with the weights $\pi_j$ gives subadditivity. At $\ind$ every logarithm
vanishes, so $\mu_{\mathrm{MI}}(\ind)=0$. All three functions are finite
on the whole orthant. For $\mu_{\mathrm{MI}}$ this holds because $\pi_j>0$
and $u_j>0$ give $\bar u\ge\pi_ju_j>0$, and a term with $u_j=0$ is zero.
All three vanish at $\vzero$, so all three are per-report utilities.

For nonnegativity, suppose that $\bar u>0$, since $\mu_{\mathrm{MI}}(\vu)=0$
otherwise. The posterior probabilities $\zeta_j=\pi_ju_j/\bar u$ then give $\mu_{\mathrm{MI}}(\vu)=\bar u\sum_{j:\,\pi_j>0}\zeta_j\log(\zeta_j/\pi_j)$,
which is $\bar u$ times the relative entropy between the posterior and
the prior, and so is nonnegative. Under a uniform prior,
$\mu_{\mathrm{guess}}(\vu)=(\max_ju_j-\bar u)/m\ge0$ because the largest
entry of $\vu$ is at least its average.
\end{proof}

\begin{proof}[Proof of Lemma~\ref{disjoint}]
We show that the channel described by $\vtheta$ applies a grouping, except
that it may also report an output that carries no information. The empty
set has column utility $\mu_\emptyset=\mu(\ind)=0$, so if $\theta_\sS=0$ for
every nonempty $\sS$, the utility is $0\le G_\eps$. Otherwise, let
$\sB_1,\dots,\sB_s$ be the nonempty sets with positive weight, and let
$\thtot=\sum_\sS\theta_\sS$. The constraint of~\eqref{lp} at a symbol $x$ reads
$\thtot+a\sum_{\sS\ni x}\theta_\sS=1$, so the high sets that contain $x$ have total
weight $(1-\thtot)/a$, which does not depend on $x$. This weight is positive,
because it is at least the weight of $\sB_1$ when $x\in \sB_1$. Every symbol
therefore lies in some $\sB_t$, and in only one of them, because they are
disjoint. Hence $\sB_1,\dots,\sB_s$ partition $[k]$, and each of them has weight
$(1-\thtot)/a$. Summing the weights gives $\thtot=\theta_\emptyset+s(1-\thtot)/a$, and
solving for $\thtot$ gives $(1-\thtot)/a=(1-\theta_\emptyset)/(a+s)$.
Let $\mQ$ be the grouping with blocks $\sB_1,\dots,\sB_s$. By~\eqref{groupval},
the utility of $\vtheta$ is
\[
\frac{1-\theta_\emptyset}{a+s}\sum_{t=1}^s\mu_{\sB_t}=(1-\theta_\emptyset)\,V(\mQ)\le(1-\theta_\emptyset)\,G_\eps\le G_\eps ,
\]
where the inequalities hold because $0\le\theta_\emptyset\le1$ and
$G_\eps\ge0$.
\end{proof}

\begin{proof}[Proof of Lemma~\ref{ratio}]
We show that the marginal probabilities of the outputs sum to one, which
makes the utility an average of ratios. Since $\sum_\sS\theta_\sS\vc_\sS=\ind$ and
$\mP\ind=\ind$, the weights satisfy $\sum_\sS\theta_\sS\,\bar u_\sS=\vpi\cdot \mP(\sum_\sS\theta_\sS\vc_\sS)=\vpi\cdot\ind=1$.
Every entry of $\vu_\sS$ is at least $1$, so $\bar u_\sS\ge1>0$, and the utility
$\sum_\sS\theta_\sS\bar u_\sS\cdot(\mu_\sS/\bar u_\sS)$ is an average of the ratios
$\mu_\sS/\bar u_\sS$ with weights that sum to one. It is therefore at most their
maximum, and by~\eqref{lp} so is $U_\eps$.
\end{proof}

\begin{proof}[Proof of Lemma~\ref{pairs}]
We prove the four inequalities from left to right. If $\sS$ is empty or
equal to $[k]$, then $\mu_\sS+\mu_{\bar \sS}=\mu(\ind)+\mu((a+1)\ind)=0$, and the
grouping with one block has utility $\mu((a+1)\ind)/(a+1)=0$, so $G_\eps\ge0$
covers this case. Otherwise randomized response on $\{\sS,\bar \sS\}$ is a
grouping with utility $(\mu_\sS+\mu_{\bar \sS})/(a+2)$ by~\eqref{groupval},
which gives the first inequality. The second holds because every
grouping is $\eps$-LDP. For the third, Lemma~\ref{ratio} gives $U_\eps\le\max_\sS\mu_\sS/\bar u_\sS$, and $\mu_\sS/\bar u_\sS\le\mu_\sS$
because $\mu_\sS\ge0$ and $\bar u_\sS\ge1$. The fourth holds because
$\mu_{\bar \sS}\ge0$.
\end{proof}

\section{Proofs for Section~\ref{sec:fixed}}\label{app:fixedm}
We prove Theorem~\ref{halfspace} on the structure of the high sets. The same
argument at arbitrary prices gives Lemma~\ref{candidates}, which is the
separation step in the proof of Theorem~\ref{fixedalg}. We then prove
Theorem~\ref{dec} for decision problems by merging outputs. Finally, we
prove Theorem~\ref{wone} by a reduction from a clique problem.

\subsection{The High Sets of an Optimal Channel}

\begin{proof}[Proof of Theorem~\ref{halfspace}]
We show that $\sS$ maximizes $\mu_{\mathcal T}-\vnu\cdot\vc_{\mathcal T}$ over all $\mathcal T\subseteq[k]$, and
that a subgradient of $\mu$ at $\vu_\sS$ turns this maximization into one for a
linear function of the column, whose coefficients give the two inclusions.
Dual feasibility makes $\mu_{\mathcal T}-\vnu\cdot\vc_{\mathcal T}$ at most zero for every $\mathcal T$, and
complementary slackness makes it zero for $\mathcal T=\sS$, since $\theta_\sS>0$. Hence
$\sS$ is a maximizer.

Next, we choose the subgradient. The function
$\mu$ is convex on $[0,\infty)^m$ and finite on the open orthant
$(0,\infty)^m$, and every entry of $\vu_\sS$ is at least $1$, so $\vu_\sS$ is an
interior point of the set where $\mu$ is finite, and $\mu$ has a
subgradient $\vg$ at $\vu_\sS$. For every $\vv\in[0,\infty)^m$,
$\mu(\vv)\ge\vg\cdot\vv$. To see this, apply the subgradient inequality at
$t\vu_\sS$ for $t>0$, which gives $(t-1)\mu(\vu_\sS)\ge(t-1)\vg\cdot\vu_\sS$ by
homogeneity, so $\mu(\vu_\sS)=\vg\cdot\vu_\sS$, and then
$\mu(\vv)\ge\mu(\vu_\sS)+\vg\cdot(\vv-\vu_\sS)=\vg\cdot\vv$, which holds trivially where
$\mu(\vv)=+\infty$. For every $\mathcal T\subseteq[k]$, this inequality at $\vv=\vu_{\mathcal T}$ and
the choice of $\sS$ give
\begin{equation}\label{linchain}
\vg\cdot\vu_{\mathcal T}-\vnu\cdot\vc_{\mathcal T}\ \le\ \mu_{\mathcal T}-\vnu\cdot\vc_{\mathcal T}\ \le\ \mu_\sS-\vnu\cdot\vc_\sS
\ =\ \vg\cdot\vu_\sS-\vnu\cdot\vc_\sS .
\end{equation}
Since $\vu_{\mathcal T}=\mP\vc_{\mathcal T}$, the column $\vc_\sS$ therefore maximizes $\sum_{x\in[k]}(\vg\cdot\vp(x)-\nu_x)c_x$
over $\vc\in\{1,e^\eps\}^k$. A maximizer takes $c_x=e^\eps$ wherever the coefficient
is positive and $c_x=1$ wherever it is negative, which gives
the inclusions~\eqref{halfrule}. For a symbol with $\bar p(x)>0$, dividing
by $\bar p(x)$ turns $\vg\cdot\vp(x)>\nu_x$ into
$\nu_x/\bar p(x)<\vg\cdot\vL(x)$, which says that the point
$\bigl(\vL(x),\nu_x/\bar p(x)\bigr)$ lies strictly below the hyperplane, and
turns $\vg\cdot\vp(x)<\nu_x$ into the statement that it lies strictly above.
This gives the second claim.
\end{proof}

\subsection{An Algorithm for a Fixed Number of Hypotheses}

\begin{proof}[Proof of Lemma~\ref{candidates}]
We show that every region into which the hyperplanes
$\mathcal H_x=\{\vg\in\R^m:\vg\cdot\vp(x)=\nu_x\}$ with $\vp(x)\ne\vzero$ cut $\R^m$ gives one set
of the form~\eqref{candform}, that one of these sets is a maximizer, and that
the regions can be counted and listed.

\emph{A maximizer from a region.} Let $\sS$ maximize $\mu_{\mathcal T}-\vnu\cdot\vc_{\mathcal T}$ over
$\mathcal T\subseteq[k]$, and let $\vg_0$ be a subgradient of $\mu$ at $\vu_\sS$. The
chain~\eqref{linchain} uses only that $\sS$ is a maximizer, so it holds for
$\vg=\vg_0$, and $\sS$ satisfies~\eqref{halfrule} with $\vg=\vg_0$. Let $\mathcal T$ be any set
with $\{x:\ \vg_0\cdot\vp(x)>\nu_x\}\subseteq\mathcal T\subseteq\{x:\ \vg_0\cdot\vp(x)\ge\nu_x\}$.
The sets $\sS$ and $\mathcal T$ differ only in symbols with $\vg_0\cdot\vp(x)=\nu_x$, so the
two ends of~\eqref{linchain} are equal. The middle term is then equal to them,
and $\mathcal T$ is a maximizer as well. The hyperplanes $\mathcal H_x$ do not cover any open
set, so we can choose $\vg$ outside all of them and so close to $\vg_0$ that
$\vg\cdot\vp(x)-\nu_x$ has the same sign as $\vg_0\cdot\vp(x)-\nu_x$ whenever the latter
is not zero. The set $\mathcal T=\{x:\vg\cdot\vp(x)>\nu_x\}$ lies between the two sets
above, so it is a maximizer. Every $\vg$ in the same region gives the same set
$\mathcal T$, because the sign of $\vg\cdot\vp(x)-\nu_x$ is constant on the region when
$\vp(x)\ne\vzero$ and does not depend on $\vg$ when $\vp(x)=\vzero$.

\emph{The number of regions.} Let $n_{\mathrm{reg}}(n,m)$ be the largest number of regions
into which $n$ hyperplanes cut $\R^m$. The regions that a further hyperplane
$\mathcal H$ splits in two correspond to the regions into which the other hyperplanes
cut $\mathcal H$, which is a copy of $\R^{m-1}$. Hence
$n_{\mathrm{reg}}(n,m)\le n_{\mathrm{reg}}(n-1,m)+n_{\mathrm{reg}}(n-1,m-1)$, and with $n_{\mathrm{reg}}(0,m)=n_{\mathrm{reg}}(n,0)=1$
induction gives $n_{\mathrm{reg}}(n,m)\le\sum_{i=0}^m\binom ni$. For $n\le k$ this is at
most $(k+1)^m$, because the subsets of $[k]$ with at most $m$ elements are
the images of the maps from $[m]$ to $[k]\cup\{0\}$ after $0$ is removed.

\emph{The list.} We add the hyperplanes one at a time and keep, for every
region, the side of each hyperplane on which it lies. A new hyperplane offers
two sides for each region on the list. A side is described by one strict
inequality, either $\vg\cdot\vp(x)-\nu_x>0$ or $\vg\cdot\vp(x)-\nu_x<0$, for each
hyperplane added so far. We maximize $t$ subject to $t\le1$ and, for these $x$,
to $\vg\cdot\vp(x)-\nu_x\ge t$ or $\nu_x-\vg\cdot\vp(x)\ge t$ according to the side, which is a linear
program in the $m+1$ variables $\vg$ and $t$, and we keep the side as a region
exactly when the maximum is positive. The list never holds more than $(k+1)^m$ regions, so for a fixed
$m$ the total time is polynomial in $k$ and the length of $\mP$ and $\vnu$.
\end{proof}

\begin{proof}[Proof of Theorem~\ref{fixedalg}]
We solve the dual~\eqref{dual} by the ellipsoid method with an approximate
separation step, which Lemma~\ref{candidates} makes polynomial for fixed
$m$, and then recover a channel from the constraints that the method has
generated. Write $\mu_{\vc}=\mu(\mP\vc)$. In this notation the dual is to minimize
$\ind\cdot\vnu$ over $\vnu\in\R^k$ subject to $\vnu\cdot\vc\ge\mu_{\vc}$ for all
$\vc\in\{1,e^\eps\}^k$, and its value is $U_\eps$. At rational prices $\vnu$, we call
the columns $\vc_\sS$ of the high sets on the list of Lemma~\ref{candidates} the
\emph{candidates} at $\vnu$. There are at most $(k+1)^m$ of them, and one of
them attains $\max_{\vc}(\mu_{\vc}-\vnu\cdot\vc)$.

\emph{Approximate separation.} Let $\eta>0$ be rational. For each
candidate we compute a rational $\underline\mu_{\vc}$ with
$\mu_{\vc}-\eta\le\underline\mu_{\vc}\le\mu_{\vc}$. We compute $\underline\mu_{\vc}$ once for
each vector $\vc$ and store it, and we use the same value whenever $\vc$
appears again, both here and in the restricted programs below. If
$\vnu\cdot\vc<\underline\mu_{\vc}$ for some candidate, we return $\vc$, and then every
$\vnu'$ with $\vnu'\cdot\vc\ge\underline\mu_{\vc}$, in particular every feasible $\vnu'$,
satisfies $\vnu'\cdot\vc>\vnu\cdot\vc$. If no candidate is returned, we say that
$\vnu$ \emph{passes}. Then $\vnu\cdot\vc\ge\mu_{\vc}-\eta$ for every candidate, and
hence for every $\vc\in\{1,e^\eps\}^k$. Since $\ind\cdot\vc\ge k$, the point
$\vnu+(\eta/k)\ind$ is feasible, and therefore
\begin{equation}\label{pass}
U_\eps\le\ind\cdot\vnu+\eta\qquad\text{whenever $\vnu$ passes}.
\end{equation}

\emph{Cutting planes.} Let $\mathcal C_0$ consist of $\ind$ and the $k$
vectors $\ind+a\ind_{\{x\}}$. For any list $\mathcal C\supseteq\mathcal
C_0$, the restricted dual is to minimize $\ind\cdot\vnu$ subject to
$\vnu\cdot\vc\ge\underline\mu_{\vc}$ for $\vc\in\mathcal C$. Its value is at least
$\underline\mu_{\ind}$, and the vectors $\ind+a\ind_{\{x\}}$ are linearly
independent, so an optimal vertex exists. Such a vertex solves $k$ linearly
independent equations $\vnu\cdot\vc=\underline\mu_{\vc}$ whose coefficients are $1$ and
$e^\eps$. Each $\underline\mu_{\vc}$ is computed in time polynomial in the input length
and $\log(1/\eta)$, so its length is polynomial in these quantities as well.
By Cramer's rule every entry of the vertex is a ratio of two determinants of
order $k$ with entries of this length, so the vertex has norm at most some $\varrho_0$
that does not depend on $\mathcal C$ and whose logarithm is polynomial in $k$,
the input length and $\log(1/\eta)$. We run the
central-cut ellipsoid method~\cite{gls} from the ball of radius $\varrho_0+1$
about the origin. At a center $\vnu$, if the separation step returns $\vc$,
we add $\vc$ to the list and keep the halfspace $\vnu'\cdot\vc\ge\vnu\cdot\vc$.
If $\vnu$ passes, we keep the halfspace $\ind\cdot\vnu'\le\ind\cdot\vnu$. We
stop when the volume is below that of a ball of radius $\eps_0$. The number
of steps is polynomial in $k$, $\log\varrho_0$ and $\log(1/\eps_0)$, and the
rounding of the centers is handled as in~\cite{gls}.

\emph{Recovering a channel.} Let $\mathcal C$ be the final list together
with $\mathcal C_0$, let $v_{\mathcal C}$ be the value of its restricted
dual, and let $\vnu_{\mathcal C}$ be an optimal vertex. Consider the ball of
radius $\eps_0$ about $\vnu_{\mathcal C}+\eps_0e^\eps\ind$. For $\vc\in\mathcal C$ and a vector $\vv$ of norm
at most $\eps_0$, we have $(\eps_0e^\eps\ind+\vv)\cdot\vc\ge\eps_0e^\eps k-\eps_0e^\eps\sqrt k\ge0$,
so every point of this ball satisfies all the constraints in $\mathcal
C$. Since $\|\vnu_{\mathcal C}\|\le\varrho_0$ and $\|\eps_0e^\eps\ind\|=\eps_0e^\eps\sqrt k$, the
ball lies in the starting ball once
$\eps_0(e^\eps\sqrt k+1)\le1$, which we require as well. By the volume bound,
some $\vnu'$ in this ball was cut off. Cuts from the separation step keep
every point that satisfies the constraints in $\mathcal C$, so $\vnu'$ was
cut off at a center $\vnu_0$ that passes, and
$\ind\cdot\vnu_0<\ind\cdot\vnu'\le v_{\mathcal C}+\eps_0(e^\eps+1)k$.
By~\eqref{pass}, $U_\eps\le v_{\mathcal C}+\eta+\eps_0(e^\eps+1)k$. We choose
$\eta=\alpha/2$ and a rational $\eps_0$ with $\eps_0\le\alpha/(2k(e^\eps+1))$ and
$\eps_0(e^\eps\sqrt k+1)\le1$, so that $v_{\mathcal C}\ge U_\eps-\alpha$. The
primal of the restricted program is to maximize
$\sum_{\vc\in\mathcal C}\theta_{\vc}\underline\mu_{\vc}$ subject to $\vtheta\ge\vzero$ and
$\sum_{\vc\in\mathcal C}\theta_{\vc}\vc=\ind$. It is a rational linear program of
polynomial size with value $v_{\mathcal C}$. An exact optimal solution
is an exactly $\eps$-LDP channel, and its utility is at least
$v_{\mathcal C}$ because $\mu_{\vc}\ge\underline\mu_{\vc}$.
\end{proof}

\subsection{Dependence on the Number of Hypotheses}

\begin{proof}[Proof of Theorem~\ref{dec}]
We merge the outputs of any channel by their Bayes actions, which shows
that the program~\eqref{declp} loses nothing, and then we bound its
size. Let $\mQ$ be an $\eps$-LDP channel. Fix an order on $\mathcal A$ and
let $b(y)$ be the first Bayes action on the output $y$. For each action
$b$, we merge the outputs $y$ with $b(y)=b$ into one output labeled $b$,
so that $Q'(b\mid x)=\sum_{y:\,b(y)=b}Q(y\mid x)$, with $Q'(b\mid x)=0$
for every $x$ when no output has $b(y)=b$. Each column $\vq_y$ satisfies
the privacy constraints, and so does a sum of such columns, so $\mQ'$ is
$\eps$-LDP. On each merged output $y$ and for every action $b'$, $\sum_j\pi_ju_j(y)\,\ell(b(y),j)\le\sum_j\pi_ju_j(y)\,\ell(b',j)$.
Adding these inequalities over the outputs with $b(y)=b$ gives the same
inequality for the merged output, so $b$ is a Bayes action on it. The
Bayes risk of $\mQ'$ is therefore
$\sum_b\sum_{y:\,b(y)=b}\sum_j\pi_ju_j(y)\,\ell(b,j)=R(\mQ)$, and this
equals the objective of~\eqref{declp} at $\mQ'$. The value
of~\eqref{declp} is therefore at most the smallest Bayes risk.
Conversely, every feasible solution of~\eqref{declp} is an $\eps$-LDP
channel with outputs labeled by $\mathcal A$, and taking the action $b$
on the output $b$ incurs an expected loss equal to the objective. The
Bayes risk of this channel is no larger, so the smallest Bayes risk is at
most the value of~\eqref{declp}.

The program has $|\mathcal A|k$ variables and $|\mathcal A|k(k-1)+k$
constraints besides nonnegativity. Its coefficients are $1$, $-e^\eps$ and
the numbers $\sum_j\pi_jp_j(x)\ell(b,j)$, which take $O(|\mathcal A|km)$
arithmetic operations on numbers of polynomial length. A linear program
with rational data can be solved exactly, with an optimal vertex, in time
polynomial in its size~\cite{gls}.
\end{proof}

\parhead{Proof of Theorem~\ref{wone}}
We reduce the problem of finding a clique in a graph to the computation of
$U_\eps$, through the matrix problem of Cao, Qi and Wang. Lemma~\ref{wbound}
computes the optimal utility of the resulting instance up to a small error, and
we then choose the parameters so that this error does not hide the answer.
Here $K\ge1$ is a constant that depends only on $f$, $p$, $\gamma$ and $e^\eps$ and that
may increase from one use to the next. We may assume $\gamma\le1$,
because~\eqref{curved} with some $\gamma$ implies it for every smaller one.

\emph{The function of a pair.} Two hypotheses of equal prior weight whose
probabilities of a report are $\bar u(1\pm t)$ contribute to $\mu_f$ through
the function $\psi(t)=\tfrac12[f(1+t)+f(1-t)]$ for $0\le t<1$.
It is convex with $\psi(0)=f(1)=0$, and $\psi\ge0$ by the convexity of $f$.
Hence $\psi(t)/t$ is nondecreasing, which gives
\begin{equation}\label{psimono}
\psi(\kappa t)\ge \kappa\,\psi(t)\ \text{ for }\kappa\ge1\text{ and }\kappa t<1,\qquad
u\mapsto u\,\psi(t/u)\ \text{ is nonincreasing on }u>t .
\end{equation}
The linear terms of~\eqref{curved} cancel in $\psi$, so with
$\lambda=(\lambda_++\lambda_-)/2>0$ we have
$|\psi(t)-\lambda t^p|\le Kt^{p+\gamma}$ for $t\le1/K$. After increasing $K$,
we obtain for $0<t\le1/K$ that
\begin{equation}\label{psiscale}
\begin{aligned}
\bigl|\psi(\kappa t)-\kappa^p\psi(t)\bigr|&\le Kt^\gamma\psi(t)&&\text{for }0\le \kappa\le1,\\
\psi(\kappa t)&\le K\kappa^p\psi(t)&&\text{for }\kappa\ge1\text{ and }\kappa t\le1/K .
\end{aligned}
\end{equation}
Since $\psi$ is convex, $\psi((1+z)t)\le(1-z)\psi(t)+z\psi(2t)$ for
$0\le z\le1$. When $2t\le1/K$, the second line of~\eqref{psiscale} with $\kappa=2$
gives $\psi(2t)\le2^pK\psi(t)$, so the right-hand side is at most
$(1+2^pKz)\psi(t)$. Since $2^pK\ge2K$, replacing $K$ by $2^pK$ gives
\begin{equation}\label{psinear}
\psi\bigl((1+z)t\bigr)\le(1+Kz)\,\psi(t)\qquad\text{for }0\le z\le1\text{ and }t\le1/K .
\end{equation}

\emph{The matrix problem.} For a rational matrix $\mathbf R$ with $d$ rows and $n$
columns, let $\mathrm{OPT}_p(\mathbf R)=\max_{\vv\in\{0,1\}^n}\|\mathbf R\vv\|_p^p$. Consider a
graph whose vertices are divided into $k_{\mathrm c}$ color classes with at most
$n_{\mathrm c}$ vertices each. It is W[1]-hard with parameter $k_{\mathrm c}$ to decide
whether the graph has $k_{\mathrm c}$ pairwise adjacent vertices of different colors. Cao,
Qi and Wang~\cite[Thm.~3.4 and Lem.~4.4]{cqw} compute from the graph, in
polynomial time, a rational matrix $\mathbf R$ with $d=2k_{\mathrm c}+1$ rows and rational numbers
$y_1>y_0\ge0$ such that $\mathrm{OPT}_p(\mathbf R)\ge y_1$ if such vertices exist and
$\mathrm{OPT}_p(\mathbf R)\le y_0$ if they do not. These numbers satisfy $y_1\le k_{\mathrm c}+2$
and $y_1-y_0\ge1/(c_p\,k_{\mathrm c}^4n_{\mathrm c}^8)$ for a constant $c_p$ that depends
only on $p$. If $|A_{ji}|^p\ge y_1$ for some entry, then
$\mathrm{OPT}_p(\mathbf R)\ge y_1$, and if $\mathbf R=\vzero$, then $\mathrm{OPT}_p(\mathbf R)=0<y_1$. The
answer is then known, so we exclude both cases.

Let $\mathbf C=[\mathbf R,\,\mathbf R\ind]$, with $N=n+1$ columns, and let
$w_C=\max_{\mathbf s\in\{-1,1\}^N}\|\mathbf C\mathbf s\|_p^p$. Changing the sign of $\mathbf s$ does not change
$\|\mathbf C\mathbf s\|_p$, so we may take the last entry of $\mathbf s$ to be $1$. With $\mathbf s'$ the
vector of the other entries, $\mathbf C\mathbf s=\mathbf R(\mathbf s'+\ind)=2\mathbf R\vv$ for
$\vv=(\mathbf s'+\ind)/2\in\{0,1\}^n$. Hence $w_C=2^p\,\mathrm{OPT}_p(\mathbf R)$. Let
$\beta_C=\max_{j,i}|C_{ji}|>0$ and $\bar w_C=w_C/(N\beta_C)^p$. Each entry of
$\mathbf C\mathbf s$ is at most $N\beta_C$ in absolute value for $\mathbf s\in[-1,1]^N$, so
$\bar w_C\le d$. Since $\beta_C\le ny_1^{1/p}$, the values of $\bar w_C$ in
the two cases differ by at least
\begin{equation}\label{wgap}
\Delta_w=\frac{2^p(y_1-y_0)}{(N\beta_C)^p}\ \ge\ \frac{2^p(y_1-y_0)}{N^{2p}\,y_1},
\end{equation}
and $1/\Delta_w$ is at most a polynomial in the size of the graph.

\emph{The instance.} Let $\bar u_{1/2}=(e^\eps+1)/2$, let $K_\psi$ be the constant $K$
of~\eqref{psinear}, and let $\eta>0$ be rational with $d\eta\le1/K$ and
$2a\bar u_{1/2}d\eta\le1/K_\psi$. There are two anchor symbols
$x_0,x_1$ of base probability $(1-\eta)/2$ each and, for each $i\le N$,
two ordinary symbols $(i,+)$ and $(i,-)$ of base probability $\eta/(2N)$ each,
so $k=2N+2$. For each row $j$ of $\mathbf C$ and each choice of sign there is a
hypothesis that equals the base distribution except that it moves the
probability $\pm\eta C_{ji}/(4N\beta_C)$ from $(i,-)$ to $(i,+)$, for every $i$.
Two further hypotheses move the probability $\pm2\bar u_{1/2}d\eta$ from $x_1$ to $x_0$.
Hence $m=2d+2$, the prior is uniform, and the average of the hypotheses is the
base distribution. For $K$ large enough, all probabilities are positive. Every
argument of $\psi$ below is at most $2a\bar u_{1/2}d\eta$, so the second condition
on $\eta$ keeps it within the range of~\eqref{psiscale} and~\eqref{psinear}.

\emph{The utility of one column.} For a set $\sS$ we have
$\bar u_\sS=1+a\bar p(\sS)$. Let
$\varsigma_i=\ind_\sS((i,+))-\ind_\sS((i,-))\in\{-1,0,1\}$ and
$\delta_j(\sS)=\eta(\mathbf C\boldsymbol\varsigma)_j/(4N\beta_C)$. The two hypotheses of row $j$ give the
column the likelihoods $\bar u_\sS\pm a\delta_j(\sS)$. The anchor hypotheses give
$\bar u_\sS\pm 2a\bar u_{1/2}d\eta$ if $\sS$ contains exactly one anchor, in which case we say that
$\sS$ \emph{splits} the anchors, and $\bar u_\sS$ otherwise. Each pair of
hypotheses has prior weight $2/m=1/(d+1)$, so
\begin{equation}\label{wcol}
(d+1)\,\mu_\sS=\bar u_\sS\,\psi(2a\bar u_{1/2}d\eta/\bar u_\sS)\,\ind[\sS\text{ splits}]+\sum_{j=1}^d\bar u_\sS\,\psi\bigl(a|\delta_j(\sS)|/\bar u_\sS\bigr).
\end{equation}
Let $t_0=a\eta/(4\bar u_{1/2})$ and $\rho_W=\psi(t_0)$, so that
$2ad\eta=8\bar u_{1/2}dt_0$.

\begin{lemma}\label{wbound}
If $d\eta\le1/K$ and $2a\bar u_{1/2}d\eta\le1/K_\psi$, the optimal utility $U_\eps$ of this instance satisfies
\[
\Bigl|\frac{(d+1)U_\eps-\psi(2ad\eta)}{\rho_W}-\bar w_C\Bigr|\ \le\ Kd^p\eta^\gamma,
\]
and the same bound holds for $G_\eps$.
\end{lemma}

\begin{proof}
We bound $G_\eps$ from below by one grouping with two blocks, and we bound
$U_\eps$ from above with the constraints of~\eqref{lp} at the anchors. Since
$G_\eps\le U_\eps$, the two bounds prove both claims.

\emph{Lower bound.} Let $\mathbf s\in\{-1,1\}^N$ attain $w_C$. Let $\sS$ contain $x_0$
and, for each $i$, the symbol $(i,+)$ if $s_i=1$ and $(i,-)$ otherwise, and use
randomized response on $\{\sS,\bar\sS\}$, which gives each block the weight
$1/(e^\eps+1)=1/(2\bar u_{1/2})$. Both blocks have base probability $1/2$, so
$\bar u_\sS=\bar u_{\bar\sS}=1+a/2=\bar u_{1/2}$. Both split the anchors, and
$\boldsymbol\varsigma=\pm\mathbf s$, so $a|\delta_j|/\bar u_{1/2}=\kappa_jt_0$ with
$\kappa_j=|(\mathbf C\mathbf s)_j|/(N\beta_C)\le1$ and $\sum_j\kappa_j^p=\bar w_C$. By~\eqref{wcol}
and~\eqref{psiscale},
\[
(d+1)\,G_\eps\ \ge\ \psi(2ad\eta)+\sum_{j=1}^d\psi(\kappa_jt_0)\ \ge\ \psi(2ad\eta)+\bigl(\bar w_C-Kdt_0^\gamma\bigr)\rho_W ,
\]
and $dt_0^\gamma\le Kd^p\eta^\gamma$.

\emph{The weight of the splitting columns.} For the upper bound, fix a feasible
$\vtheta$, and let $\theta_{\mathrm{one}}$, $\theta_{\mathrm{none}}$ and $\theta_{\mathrm{both}}$ be the total weights of the
columns that contain one, neither and both anchors. The constraints
of~\eqref{lp} at the two anchors are
$\sum_\sS\theta_\sS+a\sum_{\sS\ni x}\theta_\sS=1$ for $x\in\{x_0,x_1\}$, and half
of their sum is
\begin{equation}\label{anchorweight}
\bar u_{1/2}\theta_{\mathrm{one}}+\theta_{\mathrm{none}}+e^\eps\theta_{\mathrm{both}}=1 .
\end{equation}
A column that splits the anchors has $\bar p(\sS)\ge(1-\eta)/2$, so
$\bar u_\sS\ge \bar u_{1/2}-a\eta/2$. For such a column and $0\le t\le1/K_\psi$, the
monotonicity in~\eqref{psimono} and then~\eqref{psinear} give
\begin{equation}\label{splitcol}
\bar u_\sS\,\psi(t/\bar u_\sS)\ \le\ \bar u_{1/2}\,\psi\Bigl(\frac t{\bar u_{1/2}-a\eta/2}\Bigr)\ \le\ (1+K\eta)\,\bar u_{1/2}\,\psi(t/\bar u_{1/2}).
\end{equation}

\emph{The anchor term.} By~\eqref{splitcol} with $t=2a\bar u_{1/2}d\eta$ and
by~\eqref{anchorweight}, the anchor term of~\eqref{wcol} contributes at most
\[
(1+K\eta)\,\bar u_{1/2}\theta_{\mathrm{one}}\,\psi(2ad\eta)\ \le\ (1+K\eta)\,\psi(2ad\eta)-(\theta_{\mathrm{none}}+\theta_{\mathrm{both}})\,\psi(2ad\eta)
\]
to $(d+1)\sum_\sS\theta_\sS\mu_\sS$. The last term is the loss from the columns that
do not split the anchors.

\emph{The ordinary terms.} We have $|\delta_j(\sS)|\le\eta/4$ for every $\sS$. A column
that does not split the anchors has $\bar u_\sS\ge1$, so by~\eqref{psimono} its
ordinary terms sum to at most $d\,\psi(a\eta/4)\le\tfrac18\,\psi(8d\cdot a\eta/4)=\tfrac18\,\psi(2ad\eta)$.
All these columns together contribute at most
$(\theta_{\mathrm{none}}+\theta_{\mathrm{both}})\psi(2ad\eta)/8$, and their loss in the anchor term is at least
as large. For a column that splits the anchors, let
$\kappa_j=|(\mathbf C\boldsymbol\varsigma)_j|/(N\beta_C)\le1$, so that $a|\delta_j|/\bar u_{1/2}=\kappa_jt_0$. The function
$\|\mathbf C\boldsymbol\varsigma\|_p^p$ is convex in $\boldsymbol\varsigma$ and attains its maximum over
$[-1,1]^N$ at a sign vector, so $\sum_j\kappa_j^p\le\bar w_C$.
By~\eqref{splitcol} and~\eqref{psiscale}, the ordinary terms of the column are
at most $(1+K\eta)\bar u_{1/2}(\bar w_C+Kdt_0^\gamma)\rho_W$. Since $\bar u_{1/2}\theta_{\mathrm{one}}\le1$,
$\bar w_C\le d$ and $\eta\le\eta^\gamma$, the splitting columns contribute at
most $(\bar w_C+Kd\eta^\gamma)\rho_W$.

Adding the contributions bounds $(d+1)\sum_\sS\theta_\sS\mu_\sS$ by
$(1+K\eta)\psi(2ad\eta)+(\bar w_C+Kd\eta^\gamma)\rho_W$. The upper bound
follows because the second line of~\eqref{psiscale} gives
$\psi(2ad\eta)=\psi(8\bar u_{1/2}dt_0)\le Kd^p\rho_W$.
\end{proof}

\begin{proof}[Proof of Theorem~\ref{wone}]
We choose $\eta$ and $\alpha$ so that the errors stay below the
difference~\eqref{wgap} between the two cases. Choose a rational $\eta$ with
$d\eta\le1/K$, $2a\bar u_{1/2}d\eta\le1/K_\psi$ and $Kd^p\eta^\gamma\le\Delta_w/8$. Since $f$, $p$, $\gamma$ and
$e^\eps$ are fixed, $1/\eta$ can be taken polynomial in the size of the graph, and
the instance then has polynomial length. Since
$\rho_W=\psi(t_0)\ge\lambda t_0^p/2$ by~\eqref{curved}, there is also a rational
$\alpha\le\rho_W\Delta_w/(8(d+1))$ whose inverse is polynomial.

Suppose that an algorithm returns a number $\widetilde U$ with
$|\widetilde U-U_\eps|\le\alpha$. The arguments $2ad\eta$ and $t_0$ are rational,
so $\psi(2ad\eta)$ and $\rho_W$ can be computed to any polynomial number of
bits in polynomial time. We evaluate
$\bigl((d+1)\widetilde U-\psi(2ad\eta)\bigr)/\rho_W$ within $\Delta_w/8$. By
Lemma~\ref{wbound} and the choice of $\alpha$, the computed value is within
$3\Delta_w/8$ of $\bar w_C$. This is less than half of the
difference~\eqref{wgap}, so it shows which of the two cases holds and whether
the graph has $k_{\mathrm c}$ pairwise adjacent vertices of different colors. The instance
has $m=2d+2=4k_{\mathrm c}+4$ hypotheses. An algorithm whose running time is a
computable function of $m$ times a polynomial in the length of the input and
$1/\alpha$ would therefore solve the clique problem in a running time bounded by
a computable function of $k_{\mathrm c}$ times a polynomial in the size of the graph, and
FPT${}={}$W[1] would follow. Lemma~\ref{wbound} gives the same bound for
$G_\eps$, so the argument applies to $G_\eps$ as well.
\end{proof}

\section{Proofs for Section~\ref{sec:tradeoffs}}\label{app:tradeoffs}
The proofs follow the order of Section~\ref{sec:tradeoffs}. We treat the
limit of strong privacy first, then the transfer through a norm with the
algorithms and hardness results that it carries, and finally the three
running examples, which end with the reduction from Max-Cut.

\subsection{The Limit of Strong Privacy}

\begin{proof}[Proof of Theorem~\ref{leading}]
We pass to distributions with uniform coverage, compare the objective
with its limit uniformly over these distributions, and use that the
factor $1+aq$ tends to $1$. Write $\mu'_\sS=\mu_\sS+\vl\cdot\vu_\sS$. For every
feasible $\vtheta$,
$\sum_\sS\theta_\sS\,\vl\cdot\vu_\sS=\vl\cdot\bigl(\mP\sum_\sS\theta_\sS\vc_\sS\bigr)=\vl\cdot \mP\ind=\vl\cdot\ind=0$,
so the objective of~\eqref{lp} is $\sum_\sS\theta_\sS\mu'_\sS$. The constraint
$\sum_\sS\theta_\sS\vc_\sS=\ind$ forces $\thtot=\sum_\sS\theta_\sS>0$, so by the
correspondence~\eqref{coverage}, $U_\eps=\max_{\vw\in\mathcal W}\sum_\sS w_\sS\mu'_\sS/(1+aq_{\vw})$,
where $q_{\vw}\in[0,1]$ is the coverage of $\vw$. The set $\mathcal W$ is
defined by finitely many linear equations and inequalities and is
bounded, so the maximum defining $B$ is attained. Since
$\mu'_\emptyset=\mu(\ind)+\vl\cdot\ind=0$, $b_\emptyset=0$, and the point mass
on $\emptyset$ gives $B\ge0$.

Let $\eta>0$. There are finitely many sets, so for all small enough
$\eps$ every $\sS$ has $|\mu'_\sS/a^p-b_\sS|\le\eta$. Then for every
$\vw\in\mathcal W$, $\sum_\sS w_\sS\mu'_\sS\le a^p(B+\eta)$. Dividing by
$1+aq_{\vw}\ge1$ keeps a nonnegative number below $a^p(B+\eta)$ and keeps a
negative number below $0\le a^p(B+\eta)$, so $U_\eps\le a^p(B+\eta)$.
For the lower bound, let $\vw^*$ attain $B$. If $B>\eta$, then
$U_\eps\ge\sum_\sS w^*_\sS\mu'_\sS/(1+aq_{\vw^*})\ge a^p(B-\eta)/(1+a)$. If
$B\le\eta$, then $U_\eps\ge0\ge a^p(B-\eta)$, because the channel with
one output has utility $0$. Hence
$B-\eta\le\liminf U_\eps/a^p\le\limsup U_\eps/a^p\le B+\eta$, and
$\eta$ is arbitrary.

Now let $b_\sS=b_{\bar \sS}$ for every $\sS$. Every $\vw$ has
$\sum_\sS w_\sS b_\sS\le\max_\sS b_\sS$. For any $\sS$, the distribution that draws $\sS$
or $\bar \sS$ with probability $1/2$ each puts every symbol in the drawn
set with probability $1/2$, so it lies in $\mathcal W$ and gives
$(b_\sS+b_{\bar \sS})/2=b_\sS$. Hence $B=\max_\sS b_\sS$. If $B>0$, a set $\sS$ that
attains it has $b_\sS>0=b_\emptyset=b_{[k]}$, where
$\mu'_{[k]}=e^\eps(\mu(\ind)+\vl\cdot\ind)=0$, so $\sS$ is neither empty nor all of
$[k]$, and randomized response on $\{\sS,\bar \sS\}$ is a grouping with
utility $(\mu_\sS+\mu_{\bar \sS})/(a+2)$. Since
$\vl\cdot\vu_\sS+\vl\cdot\vu_{\bar \sS}=\vl\cdot \mP(\vc_\sS+\vc_{\bar \sS})=(a+2)\,\vl\cdot\ind=0$,
this equals $(\mu'_\sS+\mu'_{\bar \sS})/(a+2)$, and divided by $a^p$ it tends
to $(b_\sS+b_{\bar \sS})/2=B$. Together with $G_\eps\le U_\eps$ this gives
$G_\eps/a^p\to B$. If $B=0$, then $0\le G_\eps\le U_\eps$ gives the same.
\end{proof}

\begin{proof}[Proof of Proposition~\ref{zerodec}]
We show that, below the threshold, $b_0$ is a Bayes action on every output
of every channel, so that the utility is a linear function that
vanishes. Above the threshold, a channel with two symbols separates the
hypotheses on which some action saves loss from the others. Let $\mQ$ be
$\eps$-LDP, let $y$ be an output, and let $Q_{\min}(y)=\min_xQ(y\mid x)$. Every
entry of the column $\vq_y$ lies in $[Q_{\min}(y),e^\eps\,Q_{\min}(y)]$, and each $\vp_j$ is a
distribution, so $u_j(y)=Q_{\min}(y)(1+\eta_j)$ with $\eta_j\in[0,a]$. For every action
$b$,
\[
\sum_j\pi_ju_j(y)\delta_b(j)=Q_{\min}(y)\bigl(\bar\delta_b+\sum_j\pi_j\eta_j\delta_b(j)\bigr)\ \ge\ Q_{\min}(y)\bigl(\bar\delta_b-a\sum_j\pi_j\bigl(\delta_b(j)\bigr)_-\bigr)=Q_{\min}(y)\,(\bar\delta_b-a\,n_b).
\]
If $n_b>0$, the right side is nonnegative when $a\le a^*$. If $n_b=0$, it
equals $Q_{\min}(y)\,\bar\delta_b\ge0$. In both cases
$\sum_j\pi_ju_j(y)\ell(b,j)\ge\sum_j\pi_ju_j(y)\ell(b_0,j)$, so $b_0$ is a
Bayes action on $y$. The per-report utility on every output of $\mQ$
therefore equals $-\vl\cdot \vu$, with $\vl$ the vector of
Section~\ref{sec:tradeoffs}, which has $\vl\cdot\ind=0$ by the choice of $b_0$, and
Lemma~\ref{linear} gives $V(\mQ)=0$.

If $b_0$ is the unique Bayes action under the prior, then $\bar\delta_b>0$
for every $b\ne b_0$, so $a^*>0$. For the converse, let $a>a^*$ and let
$b$ attain $a^*$, so that $n_b>0$ and $\bar\delta_b-a\,n_b<0$. Let $k=2$, let
$\vp_j$ be the point mass at symbol $1$ when $\delta_b(j)<0$ and at symbol $2$
otherwise, and use randomized response on $\{\{1\},\{2\}\}$. The output
that favors symbol $1$ has $u_j=e^\eps/(a+2)$ when $\delta_b(j)<0$ and
$u_j=1/(a+2)$ otherwise, so
$(a+2)\sum_j\pi_ju_j\delta_b(j)=\bar\delta_b-a\,n_b<0$, and $b$ has a strictly
smaller posterior loss than $b_0$ on this output. Hence $\mu(\vu(y))\ge
-\vl\cdot \vu(y)$ on both outputs, with strict inequality on this one, and
$V(\mQ)>-\sum_y\vl\cdot \vu(y)=0$.

For guessing, let $b_0=j_0$ be a most probable hypothesis. For $b\ne j_0$ the
excess loss is $\delta_b(b)=-1$, $\delta_b(j_0)=1$ and $\delta_b(j)=0$ otherwise, so
$\bar\delta_b=\pi_{j_0}-\pi_b$ and $n_b=\pi_b$. The smallest ratio
$\bar\delta_b/n_b=\pi_{j_0}/\pi_b-1$ comes from the second most probable
hypothesis, which gives $a^*=\pi_{(1)}/\pi_{(2)}-1$. If $\pi_{(2)}=0$,
then $n_b=\pi_b=0$ for every $b\ne j_0$, so no action has $n_b>0$ and
$a^*=\infty$. The construction of
the previous paragraph uses only $a>a^*$, so it applies even when the two
largest prior probabilities are tied, and the two parts together give the
equivalence.
\end{proof}

\begin{proof}[Proof of Lemma~\ref{stair}]
Since $\ind_\sS=(\ind+\vz)/2$ and $\mP\ind=\ind$, we have
$\vu_\sS=\mP(\ind+a\ind_\sS)=(1+\frac a2)\ind+\frac a2\mP\vz$ and
$\bar u_\sS=1+\frac a2+\frac a2\vpi^\top \mP\vz$. Subtracting the second identity
times $\ind$ from the first gives $\vu_\sS-\bar u_\sS\ind=\frac a2\tP\vz$.
The map $\sS\mapsto2\ind_\sS-\ind$ is a bijection onto $\{-1,1\}^k$.
Finally,
$\bar u_\sS+\bar u_{\bar \sS}=\vpi^\top \mP(\vc_\sS+\vc_{\bar \sS})=(a+2)\,\vpi^\top \mP\ind=a+2$.
\end{proof}

\begin{proof}[Proof of Corollary~\ref{forder}]
We write $\mu_f$ through $h$ and pass to the limit hypothesis by
hypothesis. Because $\sum_j\pi_j(u_j-\bar u)=0$, subtracting
$f'(1)\,(u_j/\bar u-1)$ from each $f(u_j/\bar u)$ leaves $\mu_f$ unchanged,
so $\mu_f(\vu)=\bar u\sum_j\pi_j\,h(\eta_j)$ with $\eta_j=u_j/\bar u-1$. On the
column of $\sS$, Lemma~\ref{stair} gives $\eta_j=\frac a2d_j/\bar u_\sS$, and
\[
\frac{\mu_\sS}{a^p}=\bar u_\sS^{1-p}\,2^{-p}\sum_{j:\,d_j\ne0}\pi_j\,\frac{h(\eta_j)}{|\eta_j|^p}\,|d_j|^p .
\]
As $\eps\to0$, $\bar u_\sS\to1$ and each $\eta_j$ with $d_j\ne0$ tends to $0$
with the sign of $d_j$, so $h(\eta_j)/|\eta_j|^p\to\lambda_{\sgn(d_j)}$
and $\mu_\sS/a^p\to b_\sS$. Theorem~\ref{leading} applies with $\vl=\vzero$.

Replacing $\sS$ by $\bar \sS$ replaces $\vd$ by $-\vd$, so
$b_\sS+b_{\bar \sS}=2^{-p}(\lambda_++\lambda_-)\sum_j\pi_j|d_j|^p=2\lambda2^{-p}\|\tP_p\vz\|_p^p$.
The distribution on $\sS$ and $\bar \sS$ lies in $\mathcal W$, so
$B_f\ge\lambda2^{-p}\|\tP_p\vz\|_p^p$ for every $\vz$, and the proof of
Theorem~\ref{leading} shows that randomized response on $\{\sS,\bar \sS\}$
has utility $a^p(b_\sS+b_{\bar \sS})/2+o(a^p)$, which gives the bound on
$\liminf G_\eps/a^p$. Every $b_\sS$ is at most
$\max(\lambda_+,\lambda_-)2^{-p}\|\tP_p\vz\|_p^p$, which gives the
upper bound. With balanced constants, $b_\sS=b_{\bar \sS}$. This is
immediate when $\lambda_+=\lambda_-$. When $p=1$, the positive and the
negative parts of $\vd$ have the same $\vpi$-weighted sum, because
$\vpi^\top\tP=0$, so
$b_\sS=\frac12(\lambda_+\sum_j\pi_j(d_j)_++\lambda_-\sum_j\pi_j(d_j)_-)=\frac\lambda2\|\tP_1\vz\|_1$.
The symmetric case of Theorem~\ref{leading} then gives the displayed
limit. If $\tP_p\ne0$, the lower bound on $B_f$ is positive, because
$\lambda>0$, and $a/\eps\to1$, so $U_\eps$ is of exact order $\eps^p$.
\end{proof}

\begin{proof}[Proof of Corollary~\ref{lqlead}]
Every $\vu_\sS$ lies in $\mathcal D_{e^\eps}$, so
$\kappa_-(e^\eps)N_\mM(\sS)/\bar u^{\vvarpi}_\sS\le\mu_\sS+\vl\cdot\vu_\sS\le\kappa_+(e^\eps)N_\mM(\sS)/\bar u^{\vvarpi}_\sS$,
and $\kappa_\pm(e^\eps)$ is finite for small $\eps$ because it tends to $1$.
Since $N_\mM(\sS)/a^2=\vz^\top \mA\vz/8$ and $\bar u^{\vvarpi}_\sS\to1$, the limit
$b_\sS=\vz^\top \mA\vz/8$ exists and equals $b_{\bar \sS}$. The symmetric case of
Theorem~\ref{leading} gives the claim.
\end{proof}

\begin{proof}[Proof of Lemma~\ref{chif}]
Continuity at $t\ne1$ holds because a convex function is continuous, and
continuity at $1$ with $\chi_f(1)=1$ is Taylor's theorem with the Peano
remainder. By convexity, $f(t)-f'(1)(t-1)\ge0$. If it vanished at some
$t\ne1$, convexity would make $f$ coincide with its tangent line on the
interval between $1$ and $t$, which contradicts $f''(1)>0$. Hence
$\chi_f$ is positive, and a positive continuous function on a compact
interval has a positive minimum and a finite maximum. Both bounds tend to
$\chi_f(1)=1$ by continuity. For $f(t)=t\ln t$, the formula follows from
$f'(1)=f''(1)=1$, and Taylor's theorem with the integral remainder gives
$\chi_f(t)=2\int_0^1(1-s)/(1+s(t-1))\,ds$, whose integrand decreases in
$t$.
\end{proof}

\begin{proof}[Proof of Proposition~\ref{examples}]
Both functions are sums of perspectives of convex functions, hence
sublinear on the strictly positive vectors. Both are finite there and
vanish at $\ind$. Extended to the boundary of the orthant by their limits
along segments from $\ind$, as in Section~\ref{sec:utility}, both are
per-report utilities. Let $\vu\in \mathcal D_t$.

(a) Since $\sum_j\pi_j(u_j-\bar u)=0$, replacing $f(t)$ by
$f(t)-f'(1)(t-1)$ does not change $\mu$, so we may assume $f'(1)=0$.
Then $f(t)=\frac{f''(1)}2\chi_f(t)(t-1)^2$, and the utility is $\mu(\vu)=(f''(1)/(2\bar u))\sum_j\pi_j\,\chi_f(u_j/\bar u)\,(u_j-\bar u)^2$.
Each ratio $u_j/\bar u$ lies in $[1/t,t]$, because $\bar u$ lies between the smallest
and the largest entry of $\vu$. Hence $\mu(\vu)$ lies between $\check\chi_f(t)$ and
$\hat\chi_f(t)$ times $\frac{f''(1)}{2\bar u}\sum_j\pi_j(u_j-\bar u)^2$. This
last expression is $\phi(\vu)$ for the stated form, because
$\vu^\top(\diag\,\vpi-\vpi\vpi^\top)\vu=\sum_j\pi_ju_j^2-\bar u^2=\sum_j\pi_j(u_j-\bar u)^2$.

(b) Since $\sum_{j,l}u_l(u_j/u_l-1)=0$, we may again assume $f'(1)=0$.
Then $u_lf(u_j/u_l)=\frac{f''(1)}2\chi_f(u_j/u_l)\,(u_j-u_l)^2/u_l$, with
$u_j/u_l\in[1/t,t]$. Let $\bar u$ be the average of the entries of $\vu$.
Since $\bar u/u_l\in[1/t,t]$, the term lies between $\check\chi_f(t)/t$ and
$t\,\hat\chi_f(t)$ times $\frac{f''(1)}2(u_j-u_l)^2/\bar u$. Summing, and using
$\sum_{j,l}(u_j-u_l)^2=2m\sum_j(u_j-\bar u)^2=2m\,\vu^\top(\mI-\frac1m\ind\ind^\top)\vu$,
gives the stated form.
\end{proof}

\subsection{Transfer Through a Norm}

\begin{proof}[Proof of Lemma~\ref{transfer}]
We bound every channel by the ratio bound and evaluate randomized
response on a complementary pair. By Lemma~\ref{ratio},
$U_\eps\le\max_\sS\mu_\sS/\bar u_\sS$. Every $\bar u_\sS$ is at least $1$, so
$\mu_\sS/\bar u_\sS\le\overline K_\eps N(\sS)$ when $\mu_\sS\ge0$, and
$\mu_\sS/\bar u_\sS<0\le\overline K_\eps N(\sS)$ otherwise. Hence
$U_\eps\le\overline K_\eps\max_\sS N(\sS)$.

Let $\sS$ be any set. If $\sS$ is neither empty nor all of $[k]$, randomized
response on $\{\sS,\bar \sS\}$ is a grouping with utility
$(\mu_\sS+\mu_{\bar \sS})/(a+2)\ge\underline K_\eps N(\sS)$. If $\sS$ is empty
or all of $[k]$, then $\mu_\sS+\mu_{\bar \sS}=\mu(\ind)+\mu(e^\eps\ind)=0$, so the
first hypothesis gives $\underline K_\eps N(\sS)\le0$, and the channel
with one output has utility $0\ge\underline K_\eps N(\sS)$. Taking $\sS$
that maximizes $N$ gives the lower bound of~(a), and $G_\eps\le U_\eps$
holds because groupings are channels. For~(b), the channel just
described has utility at least
$\underline K_\eps N(\sS)\ge\omega\underline K_\eps\max N\ge\omega(\underline K_\eps/\overline K_\eps)U_\eps$
by~(a). For~(c), the known number is at most $U_\eps\le\overline K_\eps\max N$ and at
least $\beta U_\eps\ge\beta\underline K_\eps\max N$, and dividing by
$\overline K_\eps$ gives the claim.
\end{proof}

\begin{proof}[Proof of Proposition~\ref{twoblock}]
We compare $h(s)$ with $|s|^p$ on the likelihood ratios of each column
and add the bounds for a complementary pair. The function $h$ is convex
with $h(0)=0$, and $h\ge0$ because $f'(1)$ is a subgradient of $f$ at $1$.
Since $f$ is finite and convex on $(0,\infty)$, the ratio $h(s)/|s|^p$
is continuous on $[1/t-1,t-1]\setminus\{0\}$, and it has the finite
limits $\lambda_\pm$ at $0$, so it is bounded there and
$\hat\lambda(t)<\infty$. Suppose that $\lambda_+>0$. If $h(s')=0$ for
some $s'>0$, then convexity and $h\ge0$ give $h=0$ on $[0,s']$, and
$h(s)/s^p$ would tend to $0$. Hence $h(s)/s^p$ is positive and
continuous on $(0,t-1]$ with a positive limit at $0$, and its infimum
$\check\lambda_+(t)$ is positive. The same argument gives
$\check\lambda_-(t)>0$ when $\lambda_->0$, and $\lambda_+$ and
$\lambda_-$ are not both zero.

Fix $\sS$, let $\vz=2\ind_\sS-\ind$ and $\vd=\tP\vz$. As in the proof of
Corollary~\ref{forder}, $\mu_\sS=\bar u_\sS\sum_j\pi_jh(\eta_j)$ with
$\eta_j=\frac a2d_j/\bar u_\sS$, and every $\eta_j$ lies in $[1/t-1,t-1]$ by
hypothesis. Let $n_+$ and $n_-$ be the sums of $\pi_j|d_j|^p$ over the
$j$ with $d_j>0$ and with $d_j<0$, so that $n_++n_-=\|\tP_p\vz\|_p^p$
and $N(\sS)=(a/2)^p(n_++n_-)$. The hypotheses with $d_j=0$ contribute
$h(0)=0$.

(a) In the column of $\sS$, the hypotheses with $d_j>0$ have a positive
argument of $h$ and those with $d_j<0$ a negative one, so
\[
\mu_\sS\ \ge\ \bar u_\sS^{1-p}(a/2)^p\bigl(\check\lambda_+(t)n_++\check\lambda_-(t)n_-\bigr)\ \ge\ e^{(1-p)\eps}(a/2)^p\bigl(\check\lambda_+(t)n_++\check\lambda_-(t)n_-\bigr),
\]
because $\bar u_\sS\le e^\eps$ and $p\ge1$. In the column of $\bar \sS$ the signs
are exchanged, and adding the two bounds gives
$\mu_\sS+\mu_{\bar \sS}\ge e^{(1-p)\eps}(\check\lambda_+(t)+\check\lambda_-(t))N(\sS)$.
For the upper bound, $h(s)\le\hat\lambda(t)|s|^p$ on $[1/t-1,t-1]$, so
$\mu_\sS\le\hat\lambda(t)\,\bar u_\sS^{1-p}N(\sS)\le\hat\lambda(t)N(\sS)$,
because $\bar u_\sS\ge1$.

(b) We show that within each column the two sides average, that is,
\[
\Bigl(\frac{\check\lambda_++\check\lambda_-}2\Bigr)\sum_j\pi_j|\eta_j|^p\ \le\ \sum_j\pi_jh(\eta_j)\ \le\ \Bigl(\frac{\hat\lambda_++\hat\lambda_-}2\Bigr)\sum_j\pi_j|\eta_j|^p,
\]
with the four functions evaluated at $t$. If $p=1$, then
$\sum_j\pi_j\eta_j=0$, so the positive and the negative parts of the numbers $\eta_j$ have
the same $\vpi$-weighted sum, namely half of $\sum_j\pi_j|\eta_j|$, and
bounding $h(\eta_j)$ on each side gives the claim. If the instance is
paired, matched hypotheses $j$ and $j'$ have $\pi_j=\pi_{j'}$ and
$d_{j'}=-d_j$, so $\eta_{j'}=-\eta_j$, and $h(\eta_j)+h(-\eta_j)$ lies between
$\check\lambda_++\check\lambda_-$ and $\hat\lambda_++\hat\lambda_-$
times $|\eta_j|^p$. Summing over matched pairs gives the claim. Multiplying
by $\bar u_\sS$ gives
$\mu_\sS\ge\frac12(\check\lambda_++\check\lambda_-)\bar u_\sS^{1-p}N(\sS)$ and
$\mu_\sS\le\frac12(\hat\lambda_++\hat\lambda_-)N(\sS)$, and the same for
$\bar \sS$, which has the same $N$. The function $s\mapsto s^{1-p}$ is
convex on $(0,\infty)$ for $p\ge1$, and $\bar u_\sS+\bar u_{\bar \sS}=a+2$ by
Lemma~\ref{stair}, so
$\bar u_\sS^{1-p}+\bar u_{\bar \sS}^{1-p}\ge2((a+2)/2)^{1-p}$. Hence
\[
\mu_\sS+\mu_{\bar \sS}\ \ge\ \bigl(\check\lambda_++\check\lambda_-\bigr)\Bigl(\frac{a+2}2\Bigr)^{1-p}N(\sS)=(a+2)\cdot\frac{\check\lambda_++\check\lambda_-}2\Bigl(\frac2{a+2}\Bigr)^pN(\sS).
\]
The last claim is Lemma~\ref{transfer}(a) with the constants of~(a) at
$t=e^\eps$.
\end{proof}

\begin{proof}[Proof of Proposition~\ref{lqconst}]
Let $\mu'(\vu)=\mu(\vu)+\vl\cdot \vu$. It is sublinear and vanishes at $\ind$, so it is a
per-report utility, and by Lemma~\ref{linear} it gives every channel the
same utility as $\mu$. Write $\mu'_\sS=\mu'(\vu_\sS)$ and $\bar u^{\vvarpi}_\sS=\vvarpi\cdot \vu_\sS$,
so that $\phi(\vu_\sS)=N_\mM(\sS)/\bar u^{\vvarpi}_\sS$. Each $\vu_\sS$ lies in $\mathcal D_{e^\eps}$, so
\begin{equation}\label{sand}
\kappa_-(e^\eps)\,N_\mM(\sS)/\bar u^{\vvarpi}_\sS\ \le\ \mu'_\sS\ \le\ \kappa_+(e^\eps)\,N_\mM(\sS)/\bar u^{\vvarpi}_\sS .
\end{equation}
Since $\bar u^{\vvarpi}_\sS\ge1$ and $N_\mM(\sS)\ge0$, the upper bound gives
$\mu'_\sS\le\kappa_+(e^\eps)N_\mM(\sS)$. Also
$\bar u^{\vvarpi}_\sS+\bar u^{\vvarpi}_{\bar \sS}=\vvarpi\cdot \mP(\vc_\sS+\vc_{\bar \sS})=a+2$, and
$N_\mM(\bar \sS)=N_\mM(\sS)$. By~\eqref{sand} and $\frac1t+\frac1{t'}\ge\frac4{t+t'}$,
\[
\mu'_\sS+\mu'_{\bar \sS}\ \ge\ \kappa_-(e^\eps)N_\mM(\sS)\Bigl(\frac1{\bar u^{\vvarpi}_\sS}+\frac1{\bar u^{\vvarpi}_{\bar \sS}}\Bigr)\ \ge\ \frac{4\kappa_-(e^\eps)}{a+2}\,N_\mM(\sS)=(a+2)\frac{4\kappa_-(e^\eps)}{(a+2)^2}N_\mM(\sS).
\]
Since $0<\kappa_+(e^\eps)<\infty$, these are the hypotheses of
Lemma~\ref{transfer} for $\mu'$ with $N=N_\mM$. The values $U_\eps$ and
$G_\eps$ are the same for $\mu'$ and $\mu$, so part~(a) of the lemma
gives~\eqref{lqsand}.
\end{proof}

\subsection{Algorithms for the Norm}

\begin{proof}[Proof of Theorem~\ref{algp}(a)]
The algorithm rounds the semidefinite relaxation of the Grothendieck
problem for $\mW=\diag(\vpi)\tP$, which is rational, and
Lemma~\ref{transfer}(b) converts the rounded sign vector into a channel.
For a fixed sign vector $\vz$, the best sign vector $\vs$ is the sign vector
of $\mW\vz$, so $\|\mW\|_{\infty\to1}=\max_{\vs,\vz}\vs^\top \mW\vz$. If $\mW=0$, then
$U_\eps=0$ by Lemma~\ref{transfer}(a) and Proposition~\ref{twoblock},
and any output will do. Otherwise we rescale $\mW$ so that the largest
$\ell_1$ norm of a row is $1$. This is a lower bound on
$\|\mW\|_{\infty\to1}$, attained at the sign vector of that row. We solve
the relaxation $\max\sum_{i,x}W_{ix}\,\mathbf v_i\cdot\mathbf v'_x$ over
unit vectors within the additive error $\gamma/2$. Alon and
Naor~\cite[Thm.~5.3]{an} give a randomized polynomial-time algorithm that
turns these unit vectors into sign vectors $\vs$ and $\vz$ with
$\mathbb E\,\vs^\top \mW\vz$ equal to $\sigma_1$ times the value of the
relaxation at the vectors. That value is at least
$\|\mW\|_{\infty\to1}-\gamma/2\ge(1-\gamma/2)\|\mW\|_{\infty\to1}$, so
$\mathbb E\|\mW\vz\|_1\ge\mathbb E\,\vs^\top \mW\vz\ge(\sigma_1-\gamma)\|\mW\|_{\infty\to1}$.
Let $\sS$ be the set where $\vz=1$, so that $N(\sS)=\frac a2\|\mW\vz\|_1$ up to the
scaling. By Proposition~\ref{twoblock}(b) with $p=1$ and $t=e^\eps$, the
channel of Lemma~\ref{transfer}(b) has utility at least $\underline
K_\eps N(\sS)$ for each outcome of $\vz$, so its expected utility is at
least $(\sigma_1-\gamma)\underline K_\eps\max N\ge(\sigma_1-\gamma)(\underline K_\eps/\overline K_\eps)U_\eps$,
which is the claim. If $\sS$ is empty or all of $[k]$, then $\mW\vz=\pm
\mW\ind=0$, and the channel with one output has utility $0$, which the
bound allows.
\end{proof}

\begin{proof}[Proof of Theorem~\ref{algp}(c)]
By Proposition~\ref{lqconst} and Lemma~\ref{transfer}(b), it suffices to find $\vz$ with
$\mathbb E\,\vz^\top \mA\vz\ge(\frac2\pi-\gamma)\max_\vz\vz^\top \mA\vz$, because the
lower bound of the channel is linear in $N_\mM(\sS)$. Averaging $\vz^\top \mA\vz$ over independent
uniform signs gives $\operatorname{tr}\mA$, so the maximum is at least
$\operatorname{tr}\mA$. If $\operatorname{tr}\mA=0$ then $\mA=0$, every $N_\mM(\sS)$
vanishes, $U_\eps=0$ by~\eqref{lqsand}, and again any output will do.
Otherwise we rescale $\mA$ so that $\operatorname{tr}\mA=1$, solve the
semidefinite relaxation of $\max_\vz\vz^\top \mA\vz$ within the additive error
$\gamma/2$, and round its solution by the signs of a Gaussian vector.
Nesterov~\cite{nesterov} showed that, for a positive semidefinite $\mA$
and every feasible point of the relaxation, the rounded vector has
expected value at least $2/\pi$ times the value of the relaxation at
that point, which gives the claim.
\end{proof}

For $1<p\le2$ we need two lemmas. The first turns a bound on a ratio of
expectations into a bound that holds with a probability bounded below by
a constant. For a vector $\vv$ write $\boldsymbol\psi_p(\vv)$ for the vector with
entries $\sgn(v_i)|v_i|^{p-1}$.

\begin{lemma}\label{goodprob}
Let $1<p\le2$, let $\mW$ be a real matrix with
$\|\mW\|_{\infty\to p}>0$, and let $\mathbf X$ be a random sign vector
and $\mathbf V$ a centered Gaussian vector that is not almost surely zero, on the
same probability space, with $\mathbb E\,\boldsymbol\psi_p(\mathbf V)^\top \mW\mathbf X\ge\sigma'\,\|\mW\|_{\infty\to p}\,\mathbb E\|\mathbf V\|_p^{p-1}$
for some $\sigma'\in(0,1]$. Then for every $\gamma\in(0,\sigma']$ the event
$\|\mW\mathbf X\|_p\ge(\sigma'-\gamma)\|\mW\|_{\infty\to p}$ has probability at least
$\gamma^2c_1^2/2$, where $c_1=(\tau_p/\tau_{2p})^{2p}/4$.
\end{lemma}

\begin{proof}
We split the left side over the event and its complement, and then bound
the second moment of the weight $D=\|\mathbf V\|_p^{p-1}$. The norm $\|\mW\mathbf X\|_p$
lies in $[0,\|\mW\|_{\infty\to p}]$, and we let $\mathcal E_{\mathrm{good}}$ be the event
$\|\mW\mathbf X\|_p\ge(\sigma'-\gamma)\|\mW\|_{\infty\to p}$. Since
$\|\boldsymbol\psi_p(\mathbf V)\|_{p/(p-1)}=\|\mathbf V\|_p^{p-1}$, H\"older's inequality gives
$\boldsymbol\psi_p(\mathbf V)^\top \mW\mathbf X\le D\|\mW\mathbf X\|_p$. Hence
\[
\begin{aligned}
\sigma'\|\mW\|_{\infty\to p}\,\mathbb ED\ &\le\ \mathbb E[D\|\mW\mathbf X\|_p]\ \le\ (\sigma'-\gamma)\|\mW\|_{\infty\to p}\,\mathbb E[D\ind_{\bar{\mathcal E}_{\mathrm{good}}}]+\|\mW\|_{\infty\to p}\,\mathbb E[D\ind_{\mathcal E_{\mathrm{good}}}]\\
&\le\ (\sigma'-\gamma)\|\mW\|_{\infty\to p}\,\mathbb ED+\|\mW\|_{\infty\to p}\,\mathbb E[D\ind_{\mathcal E_{\mathrm{good}}}],
\end{aligned}
\]
so $\mathbb E[D\ind_{\mathcal E_{\mathrm{good}}}]\ge\gamma\,\mathbb ED$. The
Cauchy--Schwarz inequality gives
$\mathbb E[D\ind_{\mathcal E_{\mathrm{good}}}]^2\le\mathbb E[D^2]\Pr(\mathcal E_{\mathrm{good}})$, and
therefore $\Pr(\mathcal E_{\mathrm{good}})\ge\gamma^2(\mathbb ED)^2/\mathbb E[D^2]$.

It remains to show that $(\mathbb ED)^2\ge c_1^2\,\mathbb E[D^2]/2$.
Let $\varsigma_i^2$ be the variance of $V_i$ and $T=\|\mathbf V\|_p^p$. Then
$\mathbb ET=\tau_p^p\sum_i\varsigma_i^p>0$, and the Cauchy--Schwarz inequality
gives
$\mathbb E[T^2]=\sum_{i,i'}\mathbb E|V_i|^p|V_{i'}|^p\le\tau_{2p}^{2p}\bigl(\sum_i\varsigma_i^p\bigr)^2$.
The Paley--Zygmund inequality then gives
$\Pr(T\ge\mathbb ET/2)\ge(\mathbb ET)^2/(4\,\mathbb E[T^2])\ge c_1$.
Since $D=T^{(p-1)/p}$, this gives
$\mathbb ED\ge c_1(\mathbb ET/2)^{(p-1)/p}$. Since $2(p-1)/p\le1$,
Jensen's inequality gives $\mathbb E[D^2]\le(\mathbb ET)^{2(p-1)/p}$.
Together these give
$(\mathbb ED)^2/\mathbb E[D^2]\ge c_1^2\,2^{-2(p-1)/p}\ge c_1^2/2$.
\end{proof}

The constant $c_1$ is small, with $c_1=1/12$ when $p=2$, but it does not depend
on the instance, so a number of independent draws that grows linearly in
$k$ finds a good sign vector except with probability $2^{-k}$. The
rounding computes correlations of Gaussian variables only approximately,
and the second lemma bounds the effect of such errors. For $1\le p\le2$
and $\varrho\in[-1,1]$ let $\varphi_{p-1}(\varrho)=\mathbb E\,\sgn(Z_1)|Z_1|^{p-1}\sgn(Z_2)$,
where $Z_1$ and $Z_2$ are random variables drawn from $\mathcal N(0,1)$ with correlation $\varrho$. This
is the function $\tilde f_{0,p-1}$ of~\cite[Sec.~2.2]{bggltk}.

\begin{lemma}\label{holder}
For $1\le p\le2$ and $\varrho,\varrho'\in[-1,1]$,
$|\varphi_{p-1}(\varrho)-\varphi_{p-1}(\varrho')|\le2^{3/4}|\varrho-\varrho'|^{1/4}$.
\end{lemma}

\begin{proof}
We couple the two pairs of Gaussians through a common $Z_1$ and bound the
probability that the two signs differ by the angle between them. Let
$Z_1$ and $Z_1'$ be independent random variables drawn from $\mathcal N(0,1)$,
$Z_2=\varrho Z_1+\sqrt{1-\varrho^2}\,Z_1'$ and $Z_2'=\varrho'Z_1+\sqrt{1-\varrho'^2}\,Z_1'$.
Then $(Z_1,Z_2)$ and $(Z_1,Z_2')$ have correlations $\varrho$ and $\varrho'$, so
the Cauchy--Schwarz inequality gives
\[
|\varphi_{p-1}(\varrho)-\varphi_{p-1}(\varrho')|\ \le\ \mathbb E\,|Z_1|^{p-1}\,|\sgn(Z_2)-\sgn(Z_2')|\ \le\ \bigl(\mathbb E|Z_1|^{2(p-1)}\bigr)^{1/2}\bigl(4\Pr(\sgn(Z_2)\ne\sgn(Z_2'))\bigr)^{1/2}.
\]
Jensen's inequality gives $\mathbb E|Z_1|^{2(p-1)}\le(\mathbb EZ_1^2)^{p-1}=1$.
The variables $Z_2$ and $Z_2'$ are the inner products of $(Z_1,Z_1')$
with two unit vectors at the angle
$\vartheta=|\arccos\varrho-\arccos\varrho'|$, so their signs differ with
probability $\vartheta/\pi$. For $\varrho<\varrho'$, we write
$\arccos\varrho-\arccos\varrho'$ as the integral of $(1-t^2)^{-1/2}$ over $[\varrho,\varrho']$.
The integrand is even and increases with $|t|$, so among the intervals
in $[-1,1]$ of length $\varrho'-\varrho$ the integral is largest for $[1-(\varrho'-\varrho),1]$,
where it equals $\arccos(1-(\varrho'-\varrho))=2\arcsin\sqrt{(\varrho'-\varrho)/2}$. Since $\arcsin$ is
convex on $[0,1]$, $\arcsin t\le\pi t/2$ there, and hence
$\vartheta\le\pi\sqrt{|\varrho-\varrho'|/2}$. Together these give
$|\varphi_{p-1}(\varrho)-\varphi_{p-1}(\varrho')|\le2(\vartheta/\pi)^{1/2}\le2(|\varrho-\varrho'|/2)^{1/4}=2^{3/4}|\varrho-\varrho'|^{1/4}$.
\end{proof}

With these two lemmas, the rounding of~\cite{bggltk} gives
Theorem~\ref{algp}(b). The proof also carries out every step in finite
precision.

\begin{proof}[Proof of Theorem~\ref{algp}(b)]
The algorithm finds a sign vector $\vz$ with
$\|\tP_p\vz\|_p\ge(\sigma_p-\gamma)\|\tP_p\|_{\infty\to p}$ and
outputs the set $\sS$ where $\vz=1$, and Lemma~\ref{transfer}(b) with the
constants of Proposition~\ref{twoblock}(a) then gives the utility. Fix a rational $\eta\in(0,1)$ that depends only on $p$ and
$\gamma$, to be chosen at the end.

\emph{The relaxation.} The entries $\pi_j^{1/p}$ of
$\diag(\vpi)^{1/p}$ may be irrational. We compute rationals
$\pi'_j\in[(1-\eta)\pi_j^{1/p},\pi_j^{1/p}]$ and let
$\mW=\diag(\vpi')\tP$, so that
$(1-\eta)\|\tP_p\vz\|_p\le\|\mW\vz\|_p\le\|\tP_p\vz\|_p$ for every $\vz$.
If $\mW=0$, then $\tP_p=0$ and $U_\eps=0$ by Lemma~\ref{transfer}(a) and Proposition~\ref{twoblock}, and
any output will do. Otherwise $\|\mW\|_{\infty\to p}$ is at least
the largest $\ell_1$ norm $\|\mW\|_{\infty\to\infty}>0$ of a row of $\mW$, which the sign
vector of that row attains in that row's entry of $\mW\vz$. Bhattiprolu et
al.\ relax $\|\mW\|_{\infty\to p}$ to a convex program~\cite[Fig.~1]{bggltk}, here
with their exponents $\infty$ and $p$. It maximizes
$\sum_{i,x}W_{ix}\,\mathbf v_i\cdot\mathbf v'_x$ over vectors with
$\sum_i\|\mathbf v_i\|_2^{p/(p-1)}\le1$ and $\|\mathbf v'_x\|_2\le1$ for
every $x$. Its value $\mathrm{CP}(\mW)$ is at least $\|\mW\|_{\infty\to p}$, because a
sign vector $\vz^*$ that attains $\|\mW\|_{\infty\to p}$, together with the unit vector
$\boldsymbol\psi_p(\mW\vz^*)/\|\mW\vz^*\|_p^{p-1}$ of $\ell_{p/(p-1)}$, gives a feasible
point whose one-dimensional vectors $\mathbf v_i$ are the entries of this unit vector and
whose $\mathbf v'_x$ are the entries $z^*_x$, with value $\|\mW\vz^*\|_p$. The objective is linear in
each $\mathbf v'_x$, so its maximum over the unit ball is attained on the
unit sphere, and the value does not change if we require
$\|\mathbf v'_x\|_2=1$ for every $x$.

We solve this program over the Gram matrix $\mathbf K$ of the $n=m+k$ vectors,
a symmetric $n\times n$ matrix. With $\varsigma=p/(2(p-1))\ge1$, the
program maximizes the linear function $\sum_{i,x}W_{ix}K_{i,m+x}$ over
the set $\mathcal K$ of positive semidefinite $\mathbf K$ with
$\sum_{i\le m}K_{ii}^{\varsigma}\le1$ and $K_{m+x,m+x}=1$ for every $x$.
The set $\mathcal K$ lies in the affine subspace that fixes the last $k$ diagonal
entries, it is convex because $t\mapsto t^\varsigma$ is convex on
$[0,\infty)$, and it is bounded because every entry of a matrix in $\mathcal K$
has absolute value at most $1$. Within the subspace it contains the ball
of radius $1/(4m)$ around the diagonal matrix with entries $1/(2m)$ in
the first $m$ places and $1$ in the others, since every matrix in that
ball has smallest eigenvalue at least $1/(4m)$ and first $m$ diagonal
entries at most $3/(4m)$. A weak separation oracle for $\mathcal K$ is
polynomial. Given a rational $\mathbf K$, we test positive semidefiniteness
exactly by symmetric Gaussian elimination in rational arithmetic. If
it fails, the elimination yields a rational vector at which the quadratic
form of $\mathbf K$ is negative, and the hyperplane of the matrices whose quadratic
form vanishes at this vector separates $\mathbf K$ from $\mathcal K$. Otherwise let $\delta_s\in(0,1]$ be the rational tolerance of
the oracle, and let $g(\mathbf K)=\sum_{i\le m}K_{ii}^\varsigma$. We compute $g(\mathbf K)$ and the entries
$\varsigma K_{ii}^{\varsigma-1}$ of its gradient within
$\delta_s/(8nm^2(1+\max_iK_{ii}))$, which takes time polynomial in $\log(1/\delta_s)$
and the length of $\mathbf K$ because $p$ is computable. If the computed value of
$g(\mathbf K)$ is at most $1+\delta_s/(4n)$, then $g(\mathbf K)\le1+\delta_s/(2n)$.
Multiplying the first $m$ rows and columns of $\mathbf K$ by
$(1+\delta_s/(2n))^{-1/(2\varsigma)}$ then gives a matrix in $\mathcal K$. Each
entry of these rows and columns has absolute value at most $2$, so it
changes by at most $\delta_s/n$, and $\mathbf K$ lies within distance $\delta_s$
of $\mathcal K$. If the computed value exceeds $1+\delta_s/(4n)$, then $g(\mathbf K)>1$, and by
convexity every $\mathbf K'\in \mathcal K$ satisfies
$\sum_{i\le m}\varsigma K_{ii}^{\varsigma-1}(K'_{ii}-K_{ii})\le g(\mathbf K')-g(\mathbf K)<0$.
Some $K_{ii}$ is then at least $m^{-1/\varsigma}$, so the largest entry
of the gradient is at least $1/m$. The computed gradient, divided by its
largest entry, therefore gives a hyperplane that separates $\mathbf K$ from $\mathcal K$
up to an error of at most $\delta_s$, as the weak separation oracle
requires. The ellipsoid method in the weak form of Gr\"otschel,
Lov\'asz and Schrijver~\cite{gls} then returns, in polynomial time, a rational $\mathbf K$ within distance $\eta'$
of $\mathcal K$ whose value is at least $\mathrm{CP}(\mW)-\eta'$, for any rational
$\eta'>0$. We measure distance in the Frobenius norm, so every entry of
$\mathbf K$ is within $\eta'$ of the same entry of some $\mathbf K^0\in \mathcal K$, and the
smallest eigenvalue of $\mathbf K$ is at least $-\eta'$. We make $\mathbf K$ feasible in
three steps. Adding $\eta'\mI$ makes it positive semidefinite and changes
no off-diagonal entry. Each of the last $k$ diagonal entries then lies
in $[1,1+2\eta']$, so scaling the last $k$ rows and columns to unit
diagonal uses factors in $[1-\eta',1]$ and restores the equality
constraints. The first $m$ diagonal entries are now at most
$K^0_{ii}+2\eta'$, and Minkowski's inequality in $\ell_\varsigma$ gives
\[
\Bigl(\sum_{i\le m}K_{ii}^\varsigma\Bigr)^{1/\varsigma}\ \le\ \Bigl(\sum_{i\le m}(K^0_{ii})^\varsigma\Bigr)^{1/\varsigma}+2\eta'm^{1/\varsigma}\ \le\ 1+2m\eta'.
\]
Multiplying the first $m$ rows and columns by the factor
$(1+2m\eta')^{-1/2}\ge1-m\eta'$ therefore restores the power
constraint. The exponent $\varsigma$ cancels, so this factor does not depend on
$p$. The three steps keep positive semidefiniteness, and they multiply
each entry $K_{i,m+x}$ by a factor in $[1-2m\eta',1]$. When
$\eta'\le1$, every such entry satisfies
$|K_{i,m+x}|\le|K^0_{i,m+x}|+\eta'\le2$, so it changes by at most
$4m\eta'$. Each row of $\mW$ has $\ell_1$ norm at most $\|\mW\|_{\infty\to\infty}$, so
the value changes by at most
$4m\eta'\sum_{i,x}|W_{ix}|\le4m^2\eta'\|\mW\|_{\infty\to\infty}$. The value of the
feasible $\mathbf K$ is therefore at least
$\mathrm{CP}(\mW)-\eta'-4m^2\eta'\|\mW\|_{\infty\to\infty}$. The error $\eta'$ of the
ellipsoid method is absolute, so we scale it with $\|\mW\|_{\infty\to\infty}$, which
is a rational computed from $\mW$, and take
$\eta'=\eta\|\mW\|_{\infty\to\infty}/(1+4m^2\|\mW\|_{\infty\to\infty})$, which is less than $1$.
This gives a feasible $\mathbf K$
with value at least $\mathrm{CP}(\mW)-\eta\|\mW\|_{\infty\to\infty}\ge(1-\eta)\|\mW\|_{\infty\to p}$. It is the Gram
matrix of vectors $\mathbf v_i$ and unit vectors $\mathbf v'_x$ that are
feasible for the program, and the rest of the algorithm uses only $\mathbf K$,
never the vectors.

\emph{The constant.} Bhattiprolu et al.\ show that
$\varphi_{p-1}$ has an inverse with a power series
$\varphi_{p-1}^{-1}(s)=\sum_l\varkappa_ls^l$ over odd $l$, and that there is a
unique $\sigma_p>0$ with $\sigma_p\tau_p^{p-1}\le1$ and $\sum_l|\varkappa_l|(\sigma_p\tau_p^{p-1})^l=1$.
They call $\sigma_p\tau_p^{p-1}$ the constant $c_{0,p-1}$~\cite[Secs.~2.3 and~2.4]{bggltk}. With their exponents $\infty$ and $p$, the
last lines of the proof of their Lemma~2.7 show that $1/\sigma_p$ is
their bound on $\mathrm{CP}(\mW)/\|\mW\|_{\infty\to p}$, and their Theorem~1.1 gives
the stated lower bound on $\sigma_p$.

\emph{The rounding.} Bhattiprolu et al.\ compute the rounding from the
power series truncated after polynomially many
terms~\cite[Remark~2.3]{bggltk}, and we bound the effect of the
truncation as follows. Fix a rational
$c_3\in[(1-\eta)^2\sigma_p\tau_p^{p-1},(1-\eta)\sigma_p\tau_p^{p-1}]$, which depends only on $p$ and
$\eta$, and let $[\varphi_{p-1}^{-1}]_{\le l_{\max}}(s)=\sum_{l\le l_{\max}}\varkappa_ls^l$ be the truncated series and, as in~\cite[Sec.~1.5]{bggltk},
$\operatorname{abs}([\varphi_{p-1}^{-1}]_{\le l_{\max}})(s)=\sum_{l\le l_{\max}}|\varkappa_l|s^l$, for an integer $l_{\max}$ chosen
below. For $|s|\le c_3$,
\begin{equation}\label{trunc}
|[\varphi_{p-1}^{-1}]_{\le l_{\max}}(s)-\varphi_{p-1}^{-1}(s)|\ \le\ \sum_{l>l_{\max}}|\varkappa_l|c_3^{\,l}\ \le\ (1-\eta)^{l_{\max}}\sum_l|\varkappa_l|(\sigma_p\tau_p^{p-1})^l\ =\ (1-\eta)^{l_{\max}}.
\end{equation}
Let $\hat{\mathbf v}_i=\mathbf v_i/\|\mathbf v_i\|_2$, or any unit
vector if $\mathbf v_i=0$, and let $n=m+k$. Let $\boldsymbol\Gamma$ be the $n\times n$ matrix with the entries
\[
\operatorname{abs}([\varphi_{p-1}^{-1}]_{\le l_{\max}})(c_3\,\hat{\mathbf v}_i\cdot\hat{\mathbf v}_{i'}),\qquad
[\varphi_{p-1}^{-1}]_{\le l_{\max}}(c_3\,\hat{\mathbf v}_i\cdot\mathbf v'_x)\qquad\text{and}\qquad
\operatorname{abs}([\varphi_{p-1}^{-1}]_{\le l_{\max}})(c_3\,\mathbf v'_x\cdot\mathbf v'_{x'})
\]
in its three blocks, plus $(1-\operatorname{abs}([\varphi_{p-1}^{-1}]_{\le l_{\max}})(c_3))\mI$. It is the Gram matrix of the vectors
\begin{gather*}
\bigoplus_{l\le l_{\max}}\sqrt{|\varkappa_l|}\,\bigl(\sqrt{c_3}\,\hat{\mathbf v}_i\bigr)^{\otimes l}\oplus\sqrt{1-\operatorname{abs}([\varphi_{p-1}^{-1}]_{\le l_{\max}})(c_3)}\,\mathbf e_i\quad\text{and}\\
\bigoplus_{l\le l_{\max}}\sgn(\varkappa_l)\sqrt{|\varkappa_l|}\,\bigl(\sqrt{c_3}\,\mathbf v'_x\bigr)^{\otimes l}\oplus\sqrt{1-\operatorname{abs}([\varphi_{p-1}^{-1}]_{\le l_{\max}})(c_3)}\,\mathbf e_{m+x},
\end{gather*}
where $\mathbf e_1,\dots,\mathbf e_n$ are orthonormal, so it is positive semidefinite,
and its diagonal entries are $1$ because $\operatorname{abs}([\varphi_{p-1}^{-1}]_{\le l_{\max}})(c_3)\le1$. The
algorithm computes a symmetric rational matrix $\tilde{\boldsymbol\Gamma}$ whose
entries are within $\delta$ of those of $\boldsymbol\Gamma$, for a rational
$\delta>0$ chosen below. For this it uses the Gram matrix of the vectors
$\mathbf v_i$ and $\mathbf v'_x$ and the coefficients $\varkappa_l$ for
$l\le l_{\max}$, which come from the explicit Taylor coefficients of
$\varphi_{p-1}$ by series reversion in time polynomial in
$l_{\max}$~\cite[Remark~2.3]{bggltk}. The operator norm of
$\tilde{\boldsymbol\Gamma}-\boldsymbol\Gamma$ is at most $n\delta$, so the rational matrix
$\boldsymbol\Sigma=\tilde{\boldsymbol\Gamma}+2n\delta\mI$ is positive definite with smallest
eigenvalue at least $n\delta$, and its diagonal entries lie in
$[1+(2n-1)\delta,1+(2n+1)\delta]$. Let $\boldsymbol\Gamma'$ be the correlation
matrix of $\boldsymbol\Sigma$, obtained by scaling it to unit diagonal. An
off-diagonal entry changes by at most $\delta$ before the scaling and by
at most $(1+\delta)(2n+1)\delta$ in the scaling, so when
$(2n+1)\delta\le1$ the entries of $\boldsymbol\Gamma'$ are within $(2n+3)\delta$ of
those of $\boldsymbol\Gamma$. Let $\mathbf G$ be a centered Gaussian vector with
covariance $\boldsymbol\Sigma$, and write it as $(\mathbf Z_1,\mathbf Z_2)\in\R^m\times\R^k$
after dividing each coordinate by its standard deviation, so that
$(\mathbf Z_1,\mathbf Z_2)$ has covariance $\boldsymbol\Gamma'$. The algorithm aims at the sign
vector $\mathbf X=\sgn(\mathbf Z_2)$, which is also the sign vector of the last
$k$ coordinates of $\mathbf G$, and it computes this vector in finite
precision, as the repetition step describes. The Gaussian vector $\mathbf V$
with $V_i=\|\mathbf v_i\|_2^{1/(p-1)}Z_{1,i}$ enters only the analysis.

\emph{The expected value.} For every $i$ and $x$, the variables $Z_{1,i}$
and $Z_{2,x}$ are standard Gaussians with correlation
$\Gamma'_{i,m+x}$. Since the entries of $\boldsymbol\psi_p(\mathbf V)$ are
$\|\mathbf v_i\|_2\,\sgn(Z_{1,i})|Z_{1,i}|^{p-1}$, we have $\mathbb E\,\boldsymbol\psi_p(\mathbf V)^\top \mW\mathbf X=\sum_{i,x}W_{ix}\,\|\mathbf v_i\|_2\,\varphi_{p-1}(\Gamma'_{i,m+x})$.
With the correlations
$\varrho_{ix}=\varphi_{p-1}^{-1}(c_3\,\hat{\mathbf v}_i\cdot\mathbf v'_x)$ in place
of $\Gamma'_{i,m+x}$, the right side would be
$c_3\sum_{i,x}W_{ix}\,\mathbf v_i\cdot\mathbf v'_x\ge c_3(1-\eta)\|\mW\|_{\infty\to p}$.
By~\eqref{trunc},
$|\Gamma'_{i,m+x}-\varrho_{ix}|\le(1-\eta)^{l_{\max}}+(2n+3)\delta$, so
Lemma~\ref{holder} gives
\[
\mathbb E\,\boldsymbol\psi_p(\mathbf V)^\top \mW\mathbf X\ \ge\ c_3(1-\eta)\|\mW\|_{\infty\to p}-2^{3/4}\bigl((1-\eta)^{l_{\max}}+(2n+3)\delta\bigr)^{1/4}\sum_{i,x}|W_{ix}|\,\|\mathbf v_i\|_2.
\]
Each $\|\mathbf v_i\|_2$ is at most $1$, and each row of $\mW$ has $\ell_1$
norm at most $\|\mW\|_{\infty\to\infty}\le\|\mW\|_{\infty\to p}$, so the sum is at most
$m\|\mW\|_{\infty\to p}$. An $l_{\max}$ of order $\log(m/\eta)/\eta$ and a $1/\delta$
polynomial in $n$ and $1/\eta$ make the subtracted term at most
$\eta c_3\|\mW\|_{\infty\to p}$, and then
$\mathbb E\,\boldsymbol\psi_p(\mathbf V)^\top \mW\mathbf X\ge(1-2\eta)c_3\|\mW\|_{\infty\to p}\ge(1-2\eta)(1-\eta)^2\tau_p^{p-1}\sigma_p\|\mW\|_{\infty\to p}$.
Each $V_i$ is a centered Gaussian with standard deviation
$\|\mathbf v_i\|_2^{1/(p-1)}$, so Jensen's inequality gives
\[
\mathbb E\|\mathbf V\|_p^{p-1}\ \le\ \bigl(\mathbb E\|\mathbf V\|_p^p\bigr)^{(p-1)/p}=\tau_p^{p-1}\Bigl(\sum_i\|\mathbf v_i\|_2^{p/(p-1)}\Bigr)^{(p-1)/p}\le\tau_p^{p-1},
\]
which is their Lemma~2.6 in this case.

\emph{Repetition.} Together these give
$\mathbb E\,\boldsymbol\psi_p(\mathbf V)^\top \mW\mathbf X\ge\sigma'\|\mW\|_{\infty\to p}\,\mathbb E\|\mathbf V\|_p^{p-1}$
with $\sigma'=(1-2\eta)(1-\eta)^2\sigma_p$, and $\mathbf V$ is not almost surely
zero because the left side is positive. Lemma~\ref{goodprob} with
$\gamma/4$ in place of $\gamma$ shows that the exact sign vector
$\mathbf X=\sgn(\mathbf Z_2)$ satisfies $\|\mW\mathbf X\|_p\ge(\sigma'-\gamma/4)\|\mW\|_{\infty\to p}$
with probability at least $c_2=\gamma^2c_1^2/32$.

The algorithm computes $\mathbf X$ only approximately, and we couple each
computed draw with an exact one. Symmetric Gaussian elimination in
rational arithmetic writes $\boldsymbol\Sigma=\mathbf T\mathbf D\mathbf T^\top$ in polynomial time, with
$\mathbf T$ unit lower triangular and $\mathbf D$ diagonal with positive entries, so
$\mathbf G=\mathbf T\mathbf D^{1/2}\mathbf N$ for a standard Gaussian vector
$\mathbf N\in\R^n$. The algorithm replaces $\mathbf D^{1/2}$ by a rational
$\tilde{\mathbf D}^{1/2}$ whose entries are within $2^{-b_1}$ of it, and each
$N_l$ by a rational $\tilde N_l$ that it obtains by inverting the
standard Gaussian distribution function at a uniform random number given
to $b_2$ bits. This couples $\tilde N_l$ with an exact $N_l$. Let
$t_{\max}=\sqrt{2\ln(8n/c_2)}$, so that $|N_l|\le t_{\max}$ for every $l$ except with
probability at most $ne^{-t_{\max}^2/2}=c_2/8$, because each $N_l$
satisfies $\Pr(|N_l|>t_{\max})=\mathrm{erfc}(t_{\max}/\sqrt2)\le e^{-t_{\max}^2/2}$. On this event the inverse
distribution function has slope at most $\sqrt{2\pi}e^{(t_{\max}+1)^2/2}$ on
the interval of uniform numbers that share the drawn bits, once
$2^{-b_2}$ is below the Gaussian density at $t_{\max}+1$, so for $b_2$
polynomial in $\log(1/c_2)$ and $b_3$, every $|\tilde N_l-N_l|$ is at
most $2^{-b_3}$. The entries of $\mathbf T$ and $\mathbf D$ have
polynomial length, so for $b_1$ and $b_3$ polynomial in $n$,
$\log(1/c_2)$ and the length of $\boldsymbol\Sigma$, the computed vector
$\tilde{\mathbf G}=\mathbf T\tilde{\mathbf D}^{1/2}\tilde{\mathbf N}$ satisfies
$|\tilde G_l-G_l|\le c_2/(4k)$ for every $l$
except with probability at most $c_2/4$. Each of the last $k$
coordinates of $\mathbf G$ has variance at least $1$, so its density is
below $1/2$ and $|G_{m+x}|\le c_2/(4k)$ with probability at most
$c_2/(4k)$. Outside these events, the computed sign vector $\tilde{\mathbf X}$ of the
last $k$ coordinates of $\tilde{\mathbf G}$ equals $\mathbf X$, so
$\Pr(\tilde{\mathbf X}\ne\mathbf X)\le k\,c_2/(4k)+c_2/4=c_2/2$, and each computed draw
satisfies $\|\mW\tilde{\mathbf X}\|_p\ge(\sigma'-\gamma/4)\|\mW\|_{\infty\to p}$ with
probability at least $c_2/2$.

The algorithm makes $\lceil2k\ln2/c_2\rceil$ independent computed draws
and keeps the $\tilde{\mathbf X}$ with the largest $\|\mW\tilde{\mathbf X}\|_p$, computed to
relative accuracy $\eta$, so it fails with probability at most
$(1-c_2/2)^{2k\ln2/c_2}\le2^{-k}$. On success, the kept $\vz=\tilde{\mathbf X}$
satisfies
$\|\tP_p\vz\|_p\ge(1-\eta)^3(\sigma'-\gamma/4)\|\tP_p\|_{\infty\to p}$,
and a small enough $\eta$ makes this at least
$(\sigma_p-\gamma)\|\tP_p\|_{\infty\to p}$. Finally, the norm of
Proposition~\ref{twoblock} satisfies
$N(\sS)=(a/2)^p\|\tP_p\vz\|_p^p\ge(\sigma_p-\gamma)^p\max_{\sS'}N(\sS')$,
and Lemma~\ref{transfer}(b) with $\omega=(\sigma_p-\gamma)^p$ and the
constants of Proposition~\ref{twoblock}(a) at $t=e^\eps$ gives the claim.
\end{proof}

For $p=2$, $\varphi_1(\varrho)=\sqrt{2/\pi}\,\varrho$ and $\tau_2=1$, so
$\sigma_2^2=2/\pi$, as stated after Theorem~\ref{algp}.

\subsection{Hardness for the Matrix Norm}
The embedding of a norm instance needs a matrix whose rows and columns
sum to zero, so that it can be added to the uniform matrix without
leaving the simplex. The following doubling makes such a matrix from any
matrix at the cost of a known factor.

\begin{lemma}\label{double}
For a real $m'\times n$ matrix $\mW$, let
\[
\mW'=\begin{pmatrix}\mW&-\mW\\-\mW&\mW\end{pmatrix}.
\]
Then every row and every column of $\mW'$ sums to zero, and
$\|\mW'\|_{\infty\to p}^p=2^{p+1}\|\mW\|_{\infty\to p}^p$ for every $p\ge1$.
\end{lemma}

\begin{proof}
Each row and each column of $\mW'$ consists of a row or column of $\mW$ and
its negative, so it sums to zero. For $\vs,\vs'\in\{-1,1\}^n$,
$\mW'(\vs;\vs')=(\mW(\vs-\vs');-\mW(\vs-\vs'))$, so
$\|\mW'(\vs;\vs')\|_p^p=2\|\mW(\vs-\vs')\|_p^p$. As $\vs$ and $\vs'$ range over
$\{-1,1\}^n$, $\vs-\vs'$ ranges over $\{-2,0,2\}^n$, so the largest value is
$2\cdot2^p\max_{\vv\in\{-1,0,1\}^n}\|\mW\vv\|_p^p$. The maximum over
$\{-1,0,1\}^n$ equals the maximum over $\{-1,1\}^n$, because
$\|\mW\vv\|_p^p$ is convex in $\vv$.
\end{proof}

\begin{proof}[Proof of Theorem~\ref{hardp}]
We embed a hard instance of the norm problem with Lemma~\ref{double} and
compare the two sides through Lemma~\ref{transfer} with the constants of
Proposition~\ref{twoblock}(b). Let $\mW$ be a nonzero rational $m'\times n$
matrix, let $\|\mW\|_{\max}$ be its largest absolute entry, and let $\delta$ be
rational with $0<\delta\le\min(1,1/a)$. Take $k=2n$ symbols, $m=2m'$
hypotheses with a uniform prior, and $\mP=\ind\ind^\top/k+(\delta/(k\|\mW\|_{\max}))\mW'$.
Its entries lie in $[(1-\delta)/k,(1+\delta)/k]$, and its rows sum to
$1$ by Lemma~\ref{double}. The columns of $\mW'$ also sum to zero, so
$\vpi^\top \mP=\ind^\top/k$, $\tP=\frac{\delta}{k\|\mW\|_{\max}}\mW'$ and
$\tP_p=m^{-1/p}\frac{\delta}{k\|\mW\|_{\max}}\mW'$. By Lemma~\ref{double},
the norm $N(\sS)=(a/2)^p\|\tP_p\vz\|_p^p$ of Proposition~\ref{twoblock}
has $\max_\sS N(\sS)=c_4\|\mW\|_{\infty\to p}^p$ with $c_4=(a\delta/(2k\|\mW\|_{\max}))^p\,2^{p+1}/m$.
Rows $j$ and $j+m'$ of $\mW'$ are negatives of each other and the prior is
uniform, so the instance is paired. Each entry of $\mW'\vz$ is at most
$k\|\mW\|_{\max}$ in absolute value, so $|u_{\sS,j}-\bar u_\sS|\le a\delta/2$ by
Lemma~\ref{stair}, and since $\bar u_\sS\ge1$, every ratio
$u_{\sS,j}/\bar u_\sS$ lies in $[1-a\delta/2,1+a\delta/2]$. With
$t=1+a\delta\le e^\eps$ this interval lies in $[1/t,t]$, because
$(1+a\delta)(1-a\delta/2)=1+\frac{a\delta}2(1-a\delta)\ge1$. Hence
Proposition~\ref{twoblock}(b) applies with this $t$.

Fix a rational $\eta\in(0,1)$. As $\delta\to0$, $t\to1$, and the four
functions defined before~\eqref{lamfun} tend to $\lambda_\pm$, so the
constants of Proposition~\ref{twoblock}(b) satisfy $\underline K_\eps\ge(1-\eta)\lambda(2/(a+2))^p$ and $\overline K_\eps\le(1+\eta)\lambda$
for a rational $\delta$ that depends only on $f$, $\eps$ and $\eta$, and not
on $\mW$. Suppose that a number $U'$ with $\beta U_\eps\le U'\le U_\eps$ can
be computed in polynomial time. By Lemma~\ref{transfer}(a),
\[
\beta(1-\eta)\lambda\Bigl(\frac2{a+2}\Bigr)^pc_4\|\mW\|_{\infty\to p}^p\ \le\ U'\ \le\ (1+\eta)\lambda\,c_4\|\mW\|_{\infty\to p}^p,
\]
so $U'/((1+\eta)\lambda c_4)$ lies between
$\beta\frac{1-\eta}{1+\eta}(2/(a+2))^p\|\mW\|_{\infty\to p}^p$ and $\|\mW\|_{\infty\to p}^p$. Since $\lambda$, $\eta$ and $p$ are
rational, $(1+\eta)\lambda c_4$ can be computed to any relative accuracy
in polynomial time.

(a) With $\beta=\beta_{\eps,p}+\gamma$, we have
$\beta(2/(a+2))^p=(\tau_1\tau_p)^p+\gamma(2/(a+2))^p$. We choose $\eta$
so that $(1-\eta)/(1+\eta)$ times this number exceeds $(\tau_1\tau_p+\eta')^p$ for some
$\eta'>0$. Taking the $p$-th root then approximates $\|\mW\|_{\infty\to p}$
within $\tau_1\tau_p+\eta'$, which is NP-hard~\cite[Thm.~1.3]{bggltn}.

(b) We take $\eta=1/2$, so that $(1-\eta)/(1+\eta)=1/3$. An approximation of $U_\eps$
within a constant $\beta$ then gives an approximation of
$\|\mW\|_{\infty\to p}$ within the constant $(\beta/3)^{1/p}\,2/(a+2)$,
which is NP-hard~\cite[Thm.~6.11]{bhv}.

(c) With $p=1$ and $\beta=(a+2)/(2K_G)+\gamma$, we have
$\beta\cdot2/(a+2)=1/K_G+2\gamma/(a+2)$, and the argument of (a)
approximates the Grothendieck problem for $\mW$ within a constant factor
larger than $1/K_G$, which is NP-hard under the Unique Games
Conjecture~\cite[Thm.~1.1]{rs}.
\end{proof}

\begin{proof}[Proof of Theorem~\ref{hard}]
We embed the problem of maximizing $\|\mW\vz\|_2^2$ over sign vectors, whose
hardness is due to Bri\"et, Regev and Saket, as a small perturbation of
the uniform distribution, and we compare with the bounds in the proof of
Proposition~\ref{lqconst}. Let $\mW$ be a nonzero rational matrix with $m'$ rows
and $n$ columns. Bri\"et, Regev and
Saket~\cite[Thm.~1.3]{brs} prove that for every $\eta>0$ it is NP-hard to
approximate $\max_{\vz\in\{-1,1\}^n}\|\mW\vz\|_2$ within a factor
$\sqrt{2/\pi}+\eta$, in the real commutative case of their theorem. A
number between $\beta t^2$ and $t^2$ has a square root between
$\sqrt\beta\,t$ and $t$, so it is also NP-hard to approximate
$\max_{\vz\in\{-1,1\}^n}\|\mW\vz\|_2^2$ within a factor $\frac2\pi+\eta$ for
every $\eta>0$.

Let $\|\mW\|_{\max}$ be the largest absolute entry of $\mW$ and let
$0<\delta\le1$ be rational. Take symbols $1,\dots,n$ and $1',\dots,n'$,
and for each row $i$ and sign $\varsigma=\pm1$ a hypothesis
$(i,\varsigma)$ that gives probability
$\frac1{2n}(1+\varsigma\delta W_{ix}/\|\mW\|_{\max})$ to $x$ and
$\frac1{2n}(1-\varsigma\delta W_{ix}/\|\mW\|_{\max})$ to $x'$. There are $m=2m'$
hypotheses, with a uniform prior. For a set $\sS$ of symbols let
$\vv$ have the entries $v_x=\ind_\sS(x)-\ind_\sS(x')$. Then $p_{i,\varsigma}(\sS)=|\sS|/(2n)+\varsigma\delta\,(\mW\vv)_i/(2n\|\mW\|_{\max})$,
the average of $p_{i,\varsigma}(\sS)$ over the hypotheses is $|\sS|/(2n)$, and
$u_{i,\varsigma}-\bar u=a\varsigma\delta(\mW\vv)_i/(2n\|\mW\|_{\max})$. Hence
\[
N_\mM(\sS)=\frac{\alpha_m}2\sum_{i,\varsigma}(u_{i,\varsigma}-\bar u)^2=\alpha_m\Bigl(\frac{a\delta}{2n\|\mW\|_{\max}}\Bigr)^2\|\mW\vv\|_2^2 .
\]
Every $\vv\in\{-1,0,1\}^n$ arises from some $\sS$, and $\|\mW\vv\|_2^2$ is convex in
$\vv$, so
\[
\max_\sS N_\mM(\sS)=\alpha_m\Bigl(\frac{a\delta}{2n\|\mW\|_{\max}}\Bigr)^2\max_{\vz\in\{-1,1\}^n}\|\mW\vz\|_2^2 .
\]
Since $|(\mW\vv)_i|\le n\|\mW\|_{\max}$
and $\bar u\ge1$, every entry of $\vu_\sS/\bar u_\sS$ lies in
$[1-\frac{a\delta}2,1+\frac{a\delta}2]$, so $\vu_\sS\in \mathcal D_{t_\delta}$ with
$t_\delta=(1+\frac{a\delta}2)/(1-\frac{a\delta}2)$, which tends to $1$ as
$\delta\to0$. The proof of Proposition~\ref{lqconst}, with $\kappa_\pm(t_\delta)$
in place of $\kappa_\pm(e^\eps)$, gives $4\kappa_-(t_\delta)\max_\sS N_\mM(\sS)/(a+2)^2\le U_\eps\le\kappa_+(t_\delta)\,\max_\sS N_\mM(\sS)$.
Suppose that a number $U'$ with $(\beta_\eps+\gamma)U_\eps\le U'\le U_\eps$
can be computed in polynomial time. Then $U'/\kappa_+(t_\delta)$ lies
between $\frac{\kappa_-(t_\delta)}{\kappa_+(t_\delta)}(\frac2\pi+\frac{4\gamma}{(a+2)^2})\max_\sS N_\mM(\sS)$ and $\max_\sS N_\mM(\sS)$. The bounds do not
depend on $m$, so a rational $\delta$ that depends only on $\eps$, $\gamma$
and the family makes $\kappa_-(t_\delta)/\kappa_+(t_\delta)$ so close to $1$ that
$\frac{\kappa_-(t_\delta)}{\kappa_+(t_\delta)}(\frac2\pi+\frac{4\gamma}{(a+2)^2})>\frac2\pi+\eta$ for some
$\eta>0$. Replacing $\kappa_+(t_\delta)$ by a slightly larger rational
keeps this inequality. Dividing by the rational factor
$\alpha_m(\frac{a\delta}{2n\|\mW\|_{\max}})^2$ then approximates
$\max_{\vz}\|\mW\vz\|_2^2$ within $\frac2\pi+\eta$, which is NP-hard.

For the second claim, the hardness in~\cite{brs} is for a gap problem
whose instances are rational matrices of polynomial length, so the
reduction produces rational $\mP$ of polynomial length. By the first part
there are rational thresholds $y_0<y_1$ such that $U_\eps\ge y_1$ on yes
instances and $U_\eps\le y_0$ on no instances, and $(\beta_\eps+\gamma)y_1$
exceeds $y_0$ by a constant factor. Fix rationals $y_-<y_+$ strictly between
$y_0$ and $(\beta_\eps+\gamma)y_1$, at a constant fraction of $y_1$ from both
ends. We run the algorithm, compute the utility of the returned channel
within $(y_+-y_-)/2$, and accept if the computed value exceeds $(y_-+y_+)/2$.
On a no instance every channel has utility at most $y_0<y_-$, so the
instance is never accepted. On a yes instance, let $\mQ'$ be
the returned channel. Then $V(\mQ')\le U_\eps$ and
$\mathbb EV(\mQ')\ge(\beta_\eps+\gamma)U_\eps$, so $\Pr(V(\mQ')>y_+)\ge(\mathbb EV(\mQ')-y_+)/U_\eps\ge\beta_\eps+\gamma-y_+/y_1$,
which is a positive constant, and the instance is accepted whenever
$V(\mQ')>y_+$. Repetition amplifies the probability of acceptance, which places
the gap problem in RP.
\end{proof}

\subsection{Rates, Algorithms and Hardness for the Running Examples}
The proofs of this subsection specialize the general results to the
three running examples.

\begin{proof}[Proof of Corollary~\ref{bayes}]
For guessing, $\mathcal A=[m]$ and
$\sum_j\pi_jp_j(x)\ell(b,j)=\bar p(x)-\pi_bp_b(x)$. Since
$\sum_bQ(b\mid x)=1$, the objective of~\eqref{declp} equals one minus the
objective of~\eqref{guesslp}, and the constraints agree. The smallest
Bayes risk is one minus the largest probability of a
correct guess, and $U_\eps$ is the largest amount by which this probability exceeds $\pi_{\max}$.
\end{proof}

\begin{proof}[Proof of Proposition~\ref{guesslin}]
The upper bounds come from the ratio bound and the lower bounds from
randomized response on the set where one hypothesis is more likely than
another. Under a uniform prior,
$\mu_{\mathrm{guess}}(\vu_\sS)=(\max_ju_{\sS,j}-\bar u_\sS)/m$, and
$u_{\sS,j}=1+ap_j(\sS)$, so
\[
\max_ju_{\sS,j}-\bar u_\sS=a\Bigl(\max_jp_j(\sS)-\frac1m\sum_{j'}p_{j'}(\sS)\Bigr)\le a\max_{j,j'}\bigl(p_j(\sS)-p_{j'}(\sS)\bigr)\le a\Delta .
\]
Lemma~\ref{ratio} and $\bar u_\sS\ge1$ give $U_\eps\le a\Delta/m$. For the
lower bound, let $j$ and $j'$ attain $\Delta$ and let
$\sS=\{x:p_j(x)>p_{j'}(x)\}$, so that $p_j(\sS)-p_{j'}(\sS)=\Delta$. If
$\Delta=0$ there is nothing to prove, so let $\sS$ be neither empty nor all
of $[k]$. Randomized response on $\{\sS,\bar \sS\}$ has utility
$(\mu_\sS+\mu_{\bar \sS})/(a+2)$, and
\[
m(\mu_\sS+\mu_{\bar \sS})\ \ge\ (u_{\sS,j}-\bar u_\sS)+(u_{\bar \sS,j'}-\bar u_{\bar \sS})=2+a\bigl(p_j(\sS)+1-p_{j'}(\sS)\bigr)-(a+2)=a\Delta,
\]
because $\bar u_\sS+\bar u_{\bar \sS}=a+2$. This gives
$U_\eps\ge G_\eps\ge a\Delta/(m(a+2))$.

For a general prior, take $j,j'\in \mathcal J^*$ that attain $\Delta^*$ and the
same $\sS$. Then $\mu_\sS\ge\pi_{\max}(u_{\sS,j}-\bar u_\sS)$ and
$\mu_{\bar \sS}\ge\pi_{\max}(u_{\bar \sS,j'}-\bar u_{\bar \sS})$, and the same
computation gives $\mu_\sS+\mu_{\bar \sS}\ge\pi_{\max}a\Delta^*$. For the
upper bound, $\pi_ju_{\sS,j}\le\pi_{\max}\max_{j'}u_{\sS,j'}$ for every $j$,
so $\mu_\sS\le\pi_{\max}(\max_ju_{\sS,j}-\bar u_\sS)$. Since
$\bar u_\sS=\sum_j\pi_ju_{\sS,j}$ is an average of the entries, the argument
above bounds the right side by $\pi_{\max}a\Delta$. The empty set has
$\mu_\emptyset=\mu(\ind)=0$ and every $\bar u_\sS$ is at least $1$, so the
largest ratio $\mu_\sS/\bar u_\sS$ is at most the largest $\mu_\sS$, and
Lemma~\ref{ratio} gives $U_\eps\le\pi_{\max}a\Delta$.
\end{proof}

\begin{proof}[Proof of Corollary~\ref{hardex}]
Under a uniform prior, the form in Proposition~\ref{examples}(a) is
$\frac{f''(1)}m(\mI-\frac1m\ind\ind^\top)$ with $\vvarpi=\frac1m\ind$, and the
form in Proposition~\ref{examples}(b) is
$\frac{2f''(1)}m(\mI-\frac1m\ind\ind^\top)$. Both are positive rational
multiples of $\mI-\frac1m\ind\ind^\top$, and the bounds do not depend on
$m$. The mutual information is the case $f(t)=t\ln t$ of~(a), with
$f''(1)=1$.
\end{proof}

\subsection{The Reduction from Max-Cut}
We now prove Theorem~\ref{cuthard}. Let $\mathcal G_1(\mathcal V_1,\mathcal E_1)$ be a graph on
$\mathcal V_1=\{1,\dots,n\}$ with $n_{\mathrm e}\ge1$ edges, and let $\mc$ be the size of its
largest cut. Give every vertex $i$ a twin $i'$, and let $\mathcal G_2(\mathcal V_2,\mathcal E_2)$ be the graph
on these $2n$ vertices consisting of the edges of $\mathcal G_1$ on $\mathcal V_1$, with weight
$1$, and the $n$ twin edges $\{i,i'\}$, with a large integer weight $K$.
We write $\wt(\{x,x'\})$ for the weight of an edge $\{x,x'\}$, and the total weight is $\wt(\mathcal G_2)=Kn+n_{\mathrm e}$. We use the function
\[
\psi(t)=\tfrac12\bigl[(1+t)\ln(1+t)+(1-t)\ln(1-t)\bigr]=\sum_{l\ge1}\frac{t^{2l}}{2l(2l-1)},\qquad0\le t<1,
\]
from Appendix~\ref{app:fixedm}. The series shows that $\psi(t)/t^2$ is
increasing, and that $t^2/2\le\psi(t)\le(t^2/2)(1+t^2/3)$ for
$t^2\le1/2$.

\emph{The instance.} The symbols are the $2n$ vertices, each of base
probability $\eta/(2n)$ for a number $\eta\in(0,1]$, and possibly one extra symbol $x_0$ of base probability
$1-\eta$. Each edge $\{x,x'\}$ of $\mathcal G_2$ gives two
hypotheses, each with prior weight $\wt(\{x,x'\})/(2\wt(\mathcal G_2))$. They equal the
base distribution except that one moves the probability $\eta/(6n)$ from
$x'$ to $x$ and the other moves the same probability from $x$ to $x'$.
The average of all the hypotheses is the base distribution.

\emph{An exact formula.} Let $\delta=a\eta/(6n)$. For a set $\sS$, let
$\bar u_\sS=1+a\Pr(\sS)$ under the base distribution, and let $\cut_{\mathcal G_2}(\sS)$ be
the total weight of the edges of $\mathcal G_2$ with exactly one end in $\sS$. If an
edge is not cut by $\sS$, its two hypotheses give the column the likelihood
$\bar u_\sS$. If it is cut, they give it $\bar u_\sS(1\pm\delta/\bar u_\sS)$.
Hence the mutual information of a staircase channel is
\begin{equation}\label{mieq}
I(J;Y)=\frac1{\wt(\mathcal G_2)}\sum_\sS\theta_\sS\,\bar u_\sS\,\psi(\delta/\bar u_\sS)\,\cut_{\mathcal G_2}(\sS),
\end{equation}
and $\sum_\sS\theta_\sS\bar u_\sS=1$ by Lemma~\ref{ratio}, so $I(J;Y)$ is an
average of the numbers $\psi(\delta/\bar u_\sS)\cut_{\mathcal G_2}(\sS)/\wt(\mathcal G_2)$. For a
set $\sS$, let $n_{\mathrm u}$ be the number of twin pairs that it does not split.
Let $\sS'$ be $\sS$ without the extra symbol, and let $\cut_{\mathcal G_1}(\sS)$ be the
number of cut edges of $\mathcal G_1$. Then $\cut_{\mathcal G_2}(\sS)=K(n-n_{\mathrm u})+\cut_{\mathcal G_1}(\sS)$ and
$|\sS'|\ge n-n_{\mathrm u}$. We call $\sS$ \emph{balanced} if $n_{\mathrm u}=0$, in which case
$|\sS'|=n$.

\begin{lemma}[$1<e^\eps\le5/2$]\label{cutA}
Take $\eta=1$, no extra symbol, and $K=44n_{\mathrm e}$. Let $u^*=(a+2)/2$.
Then $U_\eps=\psi(\delta/u^*)(Kn+\mc)/\wt(\mathcal G_2)$.
\end{lemma}

\begin{proof}
A balanced $\sS$ has $\bar u_\sS=1+a/2=u^*$, and its number
in~\eqref{mieq} is at most $\psi(\delta/u^*)(Kn+\mc)/\wt(\mathcal G_2)$. We show
that an unbalanced $\sS$ has a number below $\psi(\delta/u^*)Kn/\wt(\mathcal G_2)$.
Let $t=(n-n_{\mathrm u})/(2n)\le1/2$, so that $\bar u_\sS\ge1+at$. The function
$s\mapsto s/(1+as)^2$ has derivative $(1-as)/(1+as)^3$, which decreases in
$as$. Since $as\le3/4$ on $[0,1/2]$, the derivative is at least $1/22$ there.
Therefore
\[
\frac{K(n-n_{\mathrm u})}{\bar u_\sS^2}\le\frac{2nKt}{(1+at)^2}\le2nK\Bigl(\frac{1/2}{(1+a/2)^2}-\frac{n_{\mathrm u}}{44n}\Bigr)=\frac{Kn}{(u^*)^2}-\frac{Kn_{\mathrm u}}{22}.
\]
Also $\cut_{\mathcal G_1}(\sS)/\bar u_\sS^2\le n_{\mathrm e}$, and $Kn_{\mathrm u}/22\ge2n_{\mathrm e}$ because
$n_{\mathrm u}\ge1$. Since $\delta=a/(6n)\le1/(4n)$, the bounds on $\psi$ give
\[
\frac{\psi(\delta/\bar u_\sS)\cut_{\mathcal G_2}(\sS)}{\psi(\delta/u^*)}\le\Bigl(1+\frac{\delta^2}3\Bigr)(u^*)^2\Bigl(\frac{Kn}{(u^*)^2}-n_{\mathrm e}\Bigr)\le Kn+\frac{\delta^2}{3}Kn-n_{\mathrm e}(u^*)^2 .
\]
Here $\delta^2Kn/3\le44n_{\mathrm e}/(48n)<n_{\mathrm e}\le n_{\mathrm e}(u^*)^2$, so the right side is
below $Kn$.

The bound is attained. Let $\sS^*$ contain exactly one vertex of each twin
pair and cut $\mc$ edges of $\mathcal G_1$. Its complement has the same property.
Randomized response on $\{\sS^*,\overline{\sS^*}\}$ places the weight
$1/(a+2)$ on each, and all the weight in~\eqref{mieq} is on optimal sets.
\end{proof}

\begin{lemma}[$e^\eps\ge5/2$]\label{cutB}
Take $K=4\lceil e^\eps\rceil n_{\mathrm e}$ and $\eta=1/(10aKn)$, and
include the extra symbol $x_0$, of probability $1-\eta$. Then
\[
\frac{1}{1+a\eta/2}\cdot\frac{2(Kn+\mc)}{a+3}\ \le\ \frac{2\wt(\mathcal G_2)}{\delta^2}\,U_\eps\ \le\ \Bigl(1+\frac{\delta^2}3\Bigr)\frac{2(Kn+\mc)}{a+3}.
\]
\end{lemma}

\begin{proof}
\emph{Lower bound.} We use randomized response on the three blocks
$\{x_0\}$, $\sS^*$ and $\overline{\sS^*}$, where the complement is taken within
the $2n$ vertices. Each block has weight $1/(a+3)$. The last two blocks
each have $\bar u=1+a\eta/2$ and $\cut_{\mathcal G_2}=Kn+\mc$, and
$\psi(t)\ge t^2/2$, so~\eqref{mieq} gives the claim.

\emph{Upper bound.} By~\eqref{mieq},
$2\wt(\mathcal G_2)I(J;Y)/\delta^2\le(1+\delta^2/3)\sum_\sS\theta_\sS\cut_{\mathcal G_2}(\sS)/\bar u_\sS$.
Here $\bar u_\sS\ge1$ always, and $\bar u_\sS\ge e^\eps-a\eta$ if $x_0\in \sS$. By
linear programming duality it is enough to find $\vnu\in\R^{2n+1}$ with
$\nu_{x_0}+\sum_x\nu_x=2(Kn+\mc)/(a+3)$, where the sum is over the $2n$ vertices, and, for every $\sS$, $\vnu\cdot \vc_\sS\ge\cut_{\mathcal G_2}(\sS)$ if $x_0\notin \sS$ and $\vnu\cdot \vc_\sS\ge\cut_{\mathcal G_2}(\sS)/(e^\eps-a\eta)$ if $x_0\in \sS$.
We give every vertex $x$ the same value $\nu_x=e^\eps(Kn+\mc)/(an(a+3))$ and let
$\nu_{x_0}=-2n\nu_x/e^\eps$. The sum is $2n\nu_x(1-e^{-\eps})=2n\nu_xa/e^\eps=2(Kn+\mc)/(a+3)$, as
required.

Suppose $x_0\in \sS$. Then
$\vnu\cdot \vc_\sS=e^\eps\nu_{x_0}+\nu_x(2n+a|\sS'|)=a\nu_x|\sS'|=\frac{e^\eps(Kn+\mc)}{n(a+3)}|\sS'|\ge\frac{e^\eps K}{a+3}|\sS'|$.
On the other side, $n-n_{\mathrm u}\le|\sS'|$ and $\cut_{\mathcal G_1}(\sS)\le n_{\mathrm e}|\sS'|$, so
$\cut_{\mathcal G_2}(\sS)\le(K+n_{\mathrm e})|\sS'|\le\frac54K|\sS'|$. Since $a\eta\le1/10$ and
$e^\eps\ge5/2$, we have $e^\eps(e^\eps-a\eta)/(a+3)\ge4/3>5/4$, and the constraint
holds.

Suppose $x_0\notin \sS$. Then, using $|\sS'|\ge n-n_{\mathrm u}$,
\[
\vnu\cdot \vc_\sS=\frac{2n\nu_xa}e^\eps+a\nu_x|\sS'|=\frac{(Kn+\mc)(2n+e^\eps|\sS'|)}{n(a+3)}\ \ge\ Kn+\mc-\frac{(Kn+\mc)e^\eps n_{\mathrm u}}{n(a+3)} .
\]
Since $\cut_{\mathcal G_1}(\sS)\le\mc$, we have $\cut_{\mathcal G_2}(\sS)\le Kn+\mc-Kn_{\mathrm u}$. The constraint
therefore holds if $K(a+3)\ge e^\eps(K+\mc/n)$, that is, if $2K\ge e^\eps\,\mc/n$,
and this follows from $K\ge4e^\eps n_{\mathrm e}$.
\end{proof}

\begin{proof}[Proof of Theorem~\ref{cuthard}]
We decide whether $\mc\ge\mc_0$, where $1\le\mc_0\le n_{\mathrm e}$, which is
NP-hard. We bound from below the gap between the
optimum when $\mc\ge\mc_0$ and the optimum when $\mc\le\mc_0-1$. For
$e^\eps\le5/2$, Lemma~\ref{cutA} gives a gap of at least
$\psi(\delta/u^*)/\wt(\mathcal G_2)\ge\delta^2/(2(u^*)^2\wt(\mathcal G_2))$. For
$e^\eps\ge5/2$ we use Lemma~\ref{cutB}, in which $a\eta/2=1/(20Kn)$ and
$\delta=1/(60Kn^2)$. Hence $(1+\delta^2/3)(1+a\eta/2)\le1+1/(10Kn)$. In
the scaled units $2\wt(\mathcal G_2)U_\eps/\delta^2$ the gap is at least
\[
\frac{2}{(a+3)(1+a\eta/2)}\Bigl(Kn+\mc_0-(Kn+\mc_0-1)\bigl(1+\tfrac1{10Kn}\bigr)\Bigr)\ \ge\ \frac{2}{a+3}\cdot\frac{20}{21}\cdot\frac45\ \ge\ \frac{3}{2(a+3)},
\]
because $Kn+\mc_0\le2Kn$. The gap in $U_\eps$ is therefore at least
$3\delta^2/(4(a+3)\wt(\mathcal G_2))$. For a fixed $e^\eps$ both gaps are inverse
polynomial in $n$, so evaluating the logarithms to $O(\log n)$ bits is
enough to compute a rational threshold between the two cases. The
instance has at most $2n+1$ symbols and $2(n+n_{\mathrm e})$ hypotheses, and its
numbers have polynomial length. In both lemmas the channel used for the
lower bound is a grouping, and the upper bound applies to every channel,
which gives the last claim.
\end{proof}

\section{Proofs for Section~\ref{sec:grouping}}\label{app:grouping}
We prove the results of Section~\ref{sec:grouping} in the order in which
they appear, except that Lemma~\ref{design} is proved before
Example~\ref{three}, whose proof uses it. The main text cites
Lemma~\ref{unimodal} without stating it. Appendix~\ref{app:const} states
and proves it before the proofs of Proposition~\ref{cprops} and
Theorem~\ref{detround}, which use it.

\subsection{One Rounding Procedure}

\begin{proof}[Proof of Lemma~\ref{round}]
We first compute the coverage probability $q$, then bound the utility of
a grouping by the column utilities of its first $n$ blocks, and finally
condition on each drawn set to apply~\eqref{shrinkeq}.

Draw a random set $\sS$ that equals each set $\sS'$ with probability
$\theta_{\sS'}/\thtot$. The constraint of~\eqref{lp} for symbol $x$ reads
$\thtot+a\sum_{\sS'\ni x}\theta_{\sS'}=1$, so $\Pr(x\in \sS)=(1-\thtot)/(a\thtot)=q$ for every
symbol $x$, and $1/\thtot=1+aq$. Since
$\theta_{\sS'}\le\theta_{\sS'}(1+a\ind_{\sS'}(x))\le (1+a)\theta_{\sS'}$ for every $\sS'$
and $x$, summing over $\sS'$ gives $\thtot\le1\le (1+a)\thtot$, so $0\le q\le1$. If $q=0$,
only the empty set has positive weight. If $q=1$, the drawn set is $[k]$
with probability one, so all the weight lies on that constant column. In
both cases $V(\vtheta)=0$, which the lemma excludes, so $0<q<1$.

Draw $\sS_1,\dots,\sS_n$ independently with the distribution of $\sS$, and
form the blocks $\sB_t=\sS_t\setminus(\sS_1\cup\dots\cup \sS_{t-1})$ for
$t=1,\dots,n$, together with the block $\sB_{n+1}$ of the symbols that lie
in no drawn set. The nonempty blocks partition $[k]$, and there are
$s\le n+1$ of them, so the grouping on these blocks gives each output the
weight $1/(a+s)\ge1/(a+n+1)$ in~\eqref{groupval}. Its utility is that
weight times the sum of $\mu_{\sB_t}$ over the nonempty blocks. Since
$\mu\ge0$ and $\mu_\emptyset=\mu(\ind)=0$, the utility is at least
$\sum_{t=1}^n\mu_{\sB_t}/(a+n+1)$.

Fix $t$ and condition on $\sS_t$. A symbol of $\sS_t$ lies in $\sB_t$ exactly
when it lies in none of $\sS_1,\dots,\sS_{t-1}$, which happens with
probability $\rho_t=(1-q)^{t-1}$ because the earlier draws are
independent of $\sS_t$. Hence $\mathbb E[\ind_{\sB_t}\mid \sS_t]=\rho_t\ind_{\sS_t}$,
and the expected likelihood vector of the block is
$\mP(\ind+\rho_ta\ind_{\sS_t})=(1-\rho_t)\ind+\rho_t\vu_{\sS_t}$. Since $\mu$ is
convex, Jensen's inequality and~\eqref{shrinkeq} give
\[
\mathbb E\bigl[\mu_{\sB_t}\mid \sS_t\bigr]\ \ge\ \mu\bigl((1-\rho_t)\ind+\rho_t\vu_{\sS_t}\bigr)\ \ge\ \rho_t^{\,r}\,\mu_{\sS_t}.
\]
Finally, $\mathbb E\mu_\sS=\sum_{\sS'}\theta_{\sS'}\mu_{\sS'}/\thtot=(1+aq)\,V(\vtheta)$, so the
expected utility of the grouping is at least $((1+aq)/(a+n+1))\sum_{t=1}^n(1-q)^{r(t-1)}\,V(\vtheta)=F_r(n)\,V(\vtheta)$,
and some outcome of the draws attains at least the expected utility.
\end{proof}

\begin{proof}[Proof of Lemma~\ref{draws}]
For (a), we bound the factor at the best fixed number of draws from below
by its average over the random number $T$. Let $F^*=\max_{n\ge1}F_r(n)$. Since $F_r\ge0$ and
$F_r(0)=0$, the inequality $(a+T+1)F_r(T)\le(a+T+1)F^*$ holds pointwise. Taking
expectations and dividing by $\mathbb E[a+T+1]=a+1/q=(1+aq)/q$ gives
\[
F^*\ \ge\ \frac{\mathbb E[(a+T+1)F_r(T)]}{\mathbb E[a+T+1]}=\frac{q\,\mathbb E[(1+aq)A_{r,T}(q)]}{1+aq}=q\,\mathbb EA_{r,T}(q).
\]
Since $A_{r,n}(q)=(1-(1-q)^{rn})/(1-(1-q)^r)$, the right side is the first expression
in~\eqref{mixed}, and substituting $1-(1-q)^r=q$ for $r=1$ and
$1-(1-q)^r=q(2-q)$ for $r=2$ gives the two cases.

For (b), we bound the two factors of $F_r(n)$ separately. The integer
$n=\lfloor1/q\rfloor$ satisfies $n\ge1$ and $q(n+1)>1$, so $(1+aq)/(a+n+1)-1/(n+1)=a(q(n+1)-1)/((a+n+1)(n+1))\ge0$.
Since $q\le1/n$ and $A_{r,n}$ is decreasing in $q$, $A_{r,n}(q)\ge A_{r,n}(1/n)$.
Multiplying the two bounds gives $F_r(n)\ge A_{r,n}(1/n)/(n+1)$.
\end{proof}

\begin{proof}[Proof of Lemma~\ref{shrink}]
Parts (b) and (c) restrict $\mu$ to the segment from $\ind$ to $\vu$ and
compare the value at $\ind+\rho(\vu-\ind)$ with $\mu(\vu)$. Part (a) uses
positive homogeneity instead, and part (d) bounds $\mu_f$ from above near
$\ind$. Write $\vv=\vu-\ind$, so that $\vv$ has nonnegative entries and
$(1-\rho)\ind+\rho \vu=\ind+\rho \vv$, and let $\bar v=\sum_j\pi_jv_j$.

(a) The vectors $\rho \vu$ and $\rho \vu+(1-\rho)\ind$ have nonnegative
entries, so the hypothesis and positive homogeneity give
$\mu((1-\rho)\ind+\rho \vu)=\mu(\rho \vu)=\rho\,\mu(\vu)$. Under a uniform prior,
$\mu_{\mathrm{guess}}(\vu)=(\max_ju_j-\bar u)/m$, and adding $t\ind$ adds $t$
to both $\max_ju_j$ and $\bar u$. The total variation information
$\sum_j\pi_j|u_j-\bar u|$ depends only on the differences $u_j-\bar u$,
which do not change when $t\ind$ is added. Hence guessing and the total
variation information have the property in part~(a), so both shrink with
exponent one.

(b) For $f(t)=|t-1|^p$, the definition~\eqref{finfo} gives
$\mu_f(\vu)=\bar u^{\,1-p}\sum_j\pi_j|u_j-\bar u|^p$. At the point
$\ind+\rho \vv$ the deviations from the mean are $\rho(v_j-\bar v)$ and the
mean is $1+\rho\bar v$, so
\[
\mu_f(\ind+\rho \vv)=\frac{\rho^p\sum_j\pi_j|v_j-\bar v|^p}{(1+\rho\bar v)^{p-1}}\ \ge\ \frac{\rho^p\sum_j\pi_j|v_j-\bar v|^p}{(1+\bar v)^{p-1}}=\rho^p\mu_f(\vu),
\]
because $\rho\le1$, $\bar v\ge0$ and $p\ge1$. For $p=1$ this function is
$\mu_{\mathrm{TV}}$, and for $p=2$ it is the $\chi^2$-information
$\sum_j\pi_j(u_j-\bar u)^2/\bar u$.

(c) For the mutual information, let
$g(t)=\mu_{\mathrm{MI}}(\ind+t\vv)$, so that $g(\rho)$ is the left
side of~\eqref{shrinkeq} and $g(1)=\mu(\vu)$. We show that
$g(0)=g'(0)=0$ and that $g''$ is nonincreasing on $[0,1]$.
Taylor's formula with the integral remainder and the substitution of
$\rho s$ for the variable of integration then give
\[
g(\rho)=\rho^2\int_0^1(1-s)\,g''(\rho s)\,ds\ \ge\ \rho^2\int_0^1(1-s)\,g''(s)\,ds=\rho^2g(1),
\]
where the inequality holds because $\rho s\le s$ and $g''$ is
nonincreasing, and the last equality is the same formula at $\rho=1$. It
remains to check the three facts. The value
$g(0)=\mu_{\mathrm{MI}}(\ind)$ is zero. Differentiating
$g(t)=\sum_j\pi_j(1+tv_j)\ln\bigl((1+tv_j)/(1+t\bar v)\bigr)$ gives
$g'(t)=\sum_j\pi_jv_j\ln\bigl((1+tv_j)/(1+t\bar v)\bigr)$, so
$g'(0)=0$. Differentiating twice more gives
$g''(t)=\sum_j\pi_jv_j^2/(1+tv_j)-\bar v^2/(1+t\bar v)$ and $g'''(t)=-\sum_j\pi_jv_j^3/(1+tv_j)^2+\bar v^3/(1+t\bar v)^2$.
For fixed $t\ge0$, the function $s\mapsto s^3/(1+ts)^2$ has second
derivative $6s/(1+ts)^4\ge0$ on $s\ge0$, so it is convex there, and
Jensen's inequality gives $g'''(t)\le0$. Hence $g''$ is
nonincreasing.

(d) Let $\vu=\vu_\sS$ with $\mu_f(\vu_\sS)>0$, and let $\vu'=(1-\rho)\ind+\rho \vu_\sS$.
The entries of $\vu'$ lie in $[1,e^\eps]$, so its ratios $u'_j/\bar u'$ lie in
$[e^{-\eps},e^\eps]$. With $h$ as in Definition~\ref{contact}, let
$\eta_j=u'_j/\bar u'-1$. The identity $\sum_j\pi_j\eta_j=0$ gives
$\mu_f(\vu')=\bar u'\sum_j\pi_jh(\eta_j)$. With $\hat\lambda$ as
in~\eqref{lamfun}, we have $h(s)\le\hat\lambda(e^\eps)|s|^p$ for these values of $s$.
Since $\eta_j=\rho(u_{\sS,j}-\bar u_\sS)/\bar u'$ and $1\le\bar u'\le e^\eps$, we have $\mu_f(\vu')\le e^\eps\,\hat\lambda(e^\eps)\,\rho^p\sum_j\pi_j|u_{\sS,j}-\bar u_\sS|^p$.
If $\mu_f$ shrinks with exponent $r$, then~\eqref{shrinkeq} bounds the
left side from below by $\rho^r\mu_f(\vu_\sS)$, and dividing by $\rho^r$
shows that $\rho^{p-r}$ stays bounded away from zero as $\rho\to0$. Hence
$r\ge p$.
\end{proof}

\subsection{Constants for Every Exponent}\label{app:const}

\begin{proof}[Proof of Theorem~\ref{constthm}]
We apply Lemma~\ref{round} to an optimal solution for the main bound,
use Lemma~\ref{draws}(b) for the bound $\underline C_r$, and take the exponents of
the listed utilities from Lemma~\ref{shrink}. If $U_\eps=0$, there is
nothing to prove, because every grouping has nonnegative utility when
$\mu\ge0$. Otherwise, apply Lemma~\ref{round} to an
optimal solution of~\eqref{lp}, so that $V(\vtheta)=U_\eps$. The lemma gives
$0<q<1$, and for every $n\ge1$ some grouping attains at least
$F_r(n)\,U_\eps$. The maximum in~\eqref{cconst} exists, as noted after
its definition, so the best grouping keeps at least the fraction
$\max_{n\ge1}F_r(n)\ge C_r(\eps)$.

For the lower bound on $C_r$, fix $q\in(0,1)$ and let
$n=\lfloor1/q\rfloor$. Lemma~\ref{draws}(b) gives
$\max_{n'\ge1}F_r(n')\ge A_{r,n}(1/n)/(n+1)\ge \underline C_r$, so $C_r(\eps)\ge \underline C_r$.
It remains to show that $\underline C_r>0$. The sum of the geometric series gives $A_{r,n}(1/n)/(n+1)=\bigl(1-(1-1/n)^{rn}\bigr)/\bigl((n+1)(1-(1-1/n)^r)\bigr)$,
which is positive for every $n\ge1$. As $n\to\infty$, $(1-1/n)^{rn}\to
e^{-r}$ and $n\bigl(1-(1-1/n)^r\bigr)\to r$, so these terms tend to
$(1-e^{-r})/r>0$. A sequence of positive numbers with a positive limit
has a positive infimum, so $\underline C_r>0$, and the same limit gives
$\underline C_r\le(1-e^{-r})/r$.

The last claim of the theorem needs, for each listed utility, that
$\mu\ge0$ and that $\mu$ shrinks with the stated exponent.
Lemma~\ref{shrink}(a)--(c) gives the exponents. Guessing under a uniform
prior is nonnegative by Lemma~\ref{scores}, and every $f$-information is
nonnegative by Jensen's inequality.
\end{proof}

The proof of Theorem~\ref{constthm} does not need to know where the
maximum over $n$ and the infimum over $q$ in~\eqref{cconst} are attained.
The rule for the number of draws in Section~\ref{sec:const} and the
proofs of Proposition~\ref{cprops} and Theorem~\ref{detround} do, and
they use two facts about the factor $F_r(n)$ and the infimum
in~\eqref{cguess}.
The factor is unimodal in $n$, and for exponent one the infimum over $q$
is attained where two consecutive guarantees tie.

\begin{lemma}\label{unimodal}
Let $\eps>0$.
\begin{enumerate}
\item[(a)] For $r\ge1$, $0<q<1$ and $n\ge1$, let $\varsigma_r(n)=(1-q)^{rn}(a+n+1)-A_{r,n}(q)$.
Then $F_r(n+1)>F_r(n)$ exactly when $\varsigma_r(n)>0$, and $\varsigma_r$ is strictly
decreasing in $n$ and eventually negative. Hence $F_r(n)$ increases in
$n$ until the first $n$ with $\varsigma_r(n)\le0$ and does not increase after
it.
\item[(b)] For each $s\ge2$, the equation $(1-q)^{-(s-1)}=1+(a+s)q$ has
exactly one solution $q_s$ in $(0,1)$, and
$v_s(q_s)=v_{s+1}(q_s)=1-sq_s(1-q_s)^{s-1}$. Moreover, $C(\eps)=\min_{s\ge2}\bigl(1-sq_s(1-q_s)^{s-1}\bigr)$.
\end{enumerate}
\end{lemma}

Part~(a) gives the rule for the number of draws in
Section~\ref{sec:const}, since $\varsigma_r(n)\le0$ is the inequality stated
there. Part~(b) comes from the shape of the guarantees
in $q$. Between consecutive ties the maximum in~\eqref{cguess} is a
single $v_s$, which first increases and then decreases in $q$, so the
infimum over each such interval is attained at one of its ends.

\begin{proof}[Proof of Lemma~\ref{unimodal}]
\emph{Part (a).} Write $A_n=A_{r,n}(q)$, so that
$F_r(n)=(1+aq)A_n/(a+n+1)$ and $A_{n+1}=A_n+(1-q)^{rn}$. Then
$F_r(n+1)-F_r(n)$ has the sign of
$A_{n+1}(a+n+1)-A_n(a+n+2)=(1-q)^{rn}(a+n+1)-A_n=\varsigma_r(n)$, so
$F_r(n+1)>F_r(n)$ exactly when $\varsigma_r(n)>0$. Next, $\varsigma_r(n+1)-\varsigma_r(n)=(1-q)^{r(n+1)}(a+n+2)-(1-q)^{rn}(a+n+1)-(1-q)^{rn}=-\bigl(1-(1-q)^r\bigr)(1-q)^{rn}(a+n+2)<0$.
Finally, $(1-q)^{rn}(a+n+1)\to0$ and $A_n\to1/(1-(1-q)^r)$ as $n\to\infty$,
so $\varsigma_r(n)\to-1/(1-(1-q)^r)<0$. Since $\varsigma_r$ is strictly decreasing with a
negative limit, its sign changes at most once, from positive to
nonpositive, and part~(a) follows.

\emph{Part (b).} We first locate the ties between consecutive guarantees
and then show that the infimum in~\eqref{cguess} is attained at one of
them. Here $r=1$, and $a=e^\eps-1>0$ is fixed while $q$ varies.
With $s=n+1$, write
$\varsigma(s)=\varsigma_1(s-1)=(1-q)^{s-1}(a+s)-A_{1,s-1}(q)$, so that
$v_s=F_1(s-1)=(1+aq)A_{1,s-1}(q)/(a+s)$. By part~(a), $v_{s+1}-v_s$ has the sign
of $\varsigma(s)$, and $\varsigma$ is strictly decreasing in $s$. Since
$A_{1,s-1}(q)=\bigl(1-(1-q)^{s-1}\bigr)/q$, the condition $\varsigma(s)=0$ holds exactly
when $a=g_s(q)$, where
\[
g_s(q)=\frac{(1-q)^{-(s-1)}-1}{q}-s=\sum_{j\ge1}\binom{s-2+j}{j}q^{j-1}-s .
\]
The series has positive coefficients, so $g_s$ is continuous and
strictly increasing on $(0,1)$. It tends to $-1$ as $q\to0$ and to
infinity as $q\to1$. By the intermediate value theorem, the equation
$g_s(q)=a$, which is the equation in part~(b), has exactly one
solution $q_s\in(0,1)$ for every $a>0$, and $q_s$ is continuous and
strictly increasing in $a$.
Since $\varsigma(s)$ increases with $a$ and vanishes at $a=g_s(q)$, we have
$\varsigma(s)>0$ exactly when $g_s(q)<a$, that is, when $q<q_s$. Moreover
$g_{s+1}(q)-g_s(q)=(1-q)^{-s}-1>0$, so $q_{s+1}<q_s$, and
$q_s\to0$ as $s\to\infty$ because $g_s(q)\to\infty$ for each fixed
$q$. At $q=q_s$, the condition $\varsigma(s)=0$ gives $A_{1,s-1}(q)=(1-q)^{s-1}(a+s)$, and
the equation for $q_s$ gives $1+aq=(1-q)^{-(s-1)}-sq$. Hence $v_s(q_s)=(1+aq_s)(1-q_s)^{s-1}=1-sq_s(1-q_s)^{s-1}=:y_s(a)$.
The sign of $v_{s+1}-v_s$ is that of $\varsigma(s)$, which vanishes at $q_s$, so
$v_{s+1}(q_s)=v_s(q_s)$, and because $\varsigma$ is strictly decreasing in $s$,
part~(a) gives $\max_{t\ge2}v_t(q_s)=y_s(a)$.

It remains to show that the infimum is attained at a tie. Set $q_1=1$,
and for $s\ge2$ consider the interval $[q_s,q_{s-1}]$ without the point
$1$. On it, $\varsigma(s)\le0$, and $\varsigma(s-1)\ge0$ when $s\ge3$. Part~(a) then gives
$\max_{t\ge2}v_t(q)=v_s(q)$, with a tie between $v_{s-1}$ and $v_s$ when
$\varsigma(s-1)=0$. Since $q_s\to0$, these intervals cover $(0,1)$. We now show
that $v_s$ first increases and then decreases in $q$, so that its
smallest value on each interval is at one of the ends. Using
$A_{1,s-1}(q)+qA_{1,s-1}'(q)=\bigl(qA_{1,s-1}(q)\bigr)'=(s-1)(1-q)^{s-2}$ and
$-A_{1,s-1}'(q)=\sum_{j=1}^{s-2}j(1-q)^{j-1}$, we get
\[
\frac{\partial}{\partial q}\Bigl((a+s)v_s\Bigr)=a\bigl(A_{1,s-1}(q)+qA_{1,s-1}'(q)\bigr)+A_{1,s-1}'(q)=(s-1)(1-q)^{s-2}\bigl(a-\varphi_s(q)\bigr),\qquad \varphi_s(q)=\frac1{s-1}\sum_{j=1}^{s-2}j(1-q)^{j-s+1}.
\]
Every exponent $j-s+1$ is negative, so $\varphi_s$ is strictly increasing when
$s\ge3$, and $\varphi_2=0$. Hence $v_s$ increases in $q$ while $\varphi_s(q)<a$ and
decreases afterward. On the last interval $[q_2,1)$, the function
$v_2(q)=(1+aq)/(a+2)$ is increasing, so its smallest value there is at
$q_2$. In every case the smallest value on an interval is attained at a
tie, where the maximum equals some $y_s(a)$, and the infimum
in~\eqref{cguess} is the infimum of $y_s(a)$ over $s\ge2$. Only finitely many $s$
compete for this infimum. The binomial series gives
$(1-q)^{-(s-1)}\ge1+(s-1)q+s(s-1)q^2/2$, and the equation for $q_s$
turns this inequality into $sq_s\le2(a+1)/(s-1)$. Hence $y_s(a)\ge1-sq_s\to1$ as
$s\to\infty$, while $y_2(a)<1$, so the infimum is a minimum.
\end{proof}

\begin{proof}[Proof of Proposition~\ref{cprops}]
\emph{Part (a).} Since $0<1-q<1$ and $r\ge1$, every term $(1-q)^{rt}$ of
$A_{r,n}(q)$ is at most $(1-q)^t$, and it does not increase as $r$
grows. Hence $F_r(n)\le F_1(n)$ for every $n$ and $q$, and $F_r(n)$ is
nonincreasing in $r$. Taking the maximum over $n$ and the infimum over
$q$ gives $C_r(\eps)\le C_1(\eps)=C(\eps)$ and shows that $C_r(\eps)$ is
nonincreasing in $r$. One draw gives $F_r(1)=(1+aq)/(a+2)>1/(a+2)$ for
every $q$, so $C_r(\eps)\ge1/(a+2)$. For the upper bound on $C$,
$(1+aq)/(a+s)\le(1+a)/s$ and $\sum_{j=0}^{s-2}(1-q)^j\le1+(s-2)(1-q)$,
so every $s\ge2$ gives $v_s(q)\le(1+a)(1/s+1-q)\le e^\eps(3/2-q)$. Letting
$q\to1$ gives $C(\eps)\le e^\eps/2$. Both $1/(a+2)$ and $e^\eps/2$ tend to $1/2$ as
$\eps\to0$, so $C_r(\eps)\to1/2$.

\emph{Part (b).} For $n\ge1$, the sum of the geometric series gives $A_{1,n}(1/n)/(n+1)=(n/(n+1))\bigl(1-(1-1/n)^n\bigr)$.
The right side equals $1/2$ for $n=1$ and $n=2$, and $57/108>1/2$ for
$n=3$. For $n\ge4$, the bounds $n/(n+1)\ge4/5$ and $(1-1/n)^n\le e^{-1}$
make it at least $(4/5)(1-e^{-1})>1/2$. Hence $\underline C_1=1/2$, and
Theorem~\ref{constthm} gives $C(\eps)\ge \underline C_1=1/2$.

At $\eps=\ln2$, so that $a=1$, the cases $s=2,3,4$ give $v_2=(1+q)/3$, $v_3=(1+q)(2-q)/4$ and $v_4=(3-2q^2+q^3)/5$.
The functions $v_2$ and $v_3$ cross at $q=2/3$ with value $5/9$, and
$v_4(2/3)=13/27$ is smaller, so Lemma~\ref{unimodal}(a) gives
$\max_sv_s(2/3)=5/9$ and $C(\ln2)\le5/9$. Conversely, the maximum over $s$ is
at least $5/9$ for every $q$. On $[0,1/3]$ it is at least $v_4$, which is
decreasing with $v_4(1/3)=76/135>5/9$. On $[1/3,2/3]$ it is at least
$v_3$, which is concave and equals $5/9$ at both ends. On $[2/3,1)$ it is
at least $v_2\ge5/9$. Hence $C(\ln2)=5/9$.

For the limit as $\eps\to\infty$, we first bound $C$ from above. Let
$q=(e-2)/a$, and assume $a\ge2(e-2)$, so that $q\le1/2$. For
$s\ge2$, put $t=sq$. Then $v_s(q)=(e-1)\bigl(1-(1-q)^{s-1}\bigr)/(e-2+t)$.
Since $\ln(1-q)\ge-q-q^2$ for $q\le1/2$, we have
$(1-q)^{s-1}\ge(1-q)^s\ge e^{-t'}$, where $t'=(1+q)t$. Together with
$e-2+t\ge(e-2+t')/(1+q)$, this gives $v_s(q)\le(1+q)(e-1)(1-e^{-t'})/(e-2+t')$.
The function $t\mapsto(e-1)(1-e^{-t})/(e-2+t)$ has a vanishing derivative exactly where $e^t=e-1+t$. This
happens only at $t=1$, where the function attains its maximum
$1-1/e$. Hence
$C(\eps)\le(1+(e-2)/a)(1-1/e)$, and $\limsup_{\eps\to\infty}C(\eps)\le1-1/e$.

For the lower bound, fix $q_0\in(0,1/2)$ and $q\in(0,1)$. If $q\le q_0$,
let $T$ take the two integer values next to $1/q-1$ with probabilities
that make $\mathbb ET=1/q-1$. Both values are at least $1/q-2\ge0$, so
Lemma~\ref{draws}(a) with $r=1$ gives $\max_{s\ge2}v_s(q)\ge1-(1-q)^{1/q-2}\ge1-e^{-1}(1-q_0)^{-2}$.
If $q\ge q_0$, the choice $n=\lceil\sqrt a\,\rceil$ gives $F_1(n)\ge\bigl(a/(a+2+\sqrt a)\bigr)\bigl(1-(1-q_0)^{\sqrt a}\bigr)$,
which tends to one as $a\to\infty$. Hence
$\liminf_{\eps\to\infty}C(\eps)\ge1-e^{-1}(1-q_0)^{-2}$ for every $q_0$, and
letting $q_0\to0$ gives the limit.

It remains to show that $C$ is strictly increasing. We regard $a=e^\eps-1$ as
the variable, write $v_s(a,q)$ when the dependence on $a$ matters, and
use $g_s$, $\varphi_s$, $q_s$ and $y_s$ from the proof of
Lemma~\ref{unimodal}(b). That proof gives $C(\eps)=\min_{s\ge2}y_s(a)$,
and $q_s$ is strictly increasing in $a$. We first follow each tie value
$y_s$ as $a$ grows, then compare consecutive tie values, and finally
combine these facts.

\emph{Shape of each tie value.} Let
$\vartheta_s(q)=1-sq(1-q)^{s-1}$, so that $y_s(a)=\vartheta_s(q_s)$. Then
$\vartheta_s'(q)=-s(1-q)^{s-2}(1-sq)$, so $\vartheta_s$ is strictly
decreasing on $(0,1/s]$ and strictly increasing on $[1/s,1)$. Let $a_s=g_s(1/s)=s\bigl((s/(s-1))^{s-1}-2\bigr)$ and $\underline y_s=\vartheta_s(1/s)=1-(1-1/s)^{s-1}$.
Since $q_s$ is strictly increasing in $a$ and equals $1/s$ at $a=a_s$,
the function $y_s$ is strictly decreasing for $a\le a_s$ and strictly
increasing for $a\ge a_s$, and its smallest value is $\underline y_s$. For $s=2$
we have $a_2=0$, so $y_2$ is strictly increasing for $a>0$. For $s\ge3$
we have $a_s>0$, because $(s/(s-1))^{s-1}\ge9/4$. The constants $\underline y_s$
strictly increase with $s$, because
$(1-1/s)^{s-1}=(1+1/(s-1))^{-(s-1)}$ and $(1+1/n)^n$ strictly increases
with $n$.

\emph{Consecutive tie values.} We show that
$y_{s-1}(a_s)<\underline y_s$ for every $s\ge3$. The computation of $y_s$ in the
proof of Lemma~\ref{unimodal}(b) is an identity in $q$, so
$v_s(g_s(q),q)=\vartheta_s(q)$ for every $q\in(0,1)$. We
differentiate this identity at $q=1/s$. There $\vartheta_s'$ vanishes,
and so does $\partial v_s/\partial a=(sq-1)A_{1,s-1}(q)/(a+s)^2$. Hence
$\partial v_s/\partial q=0$ at $(a_s,1/s)$, which means that
$\varphi_s(1/s)=a_s$. Since $\varphi_s$ is strictly increasing, $v_s(a_s,\cdot)$ is
strictly decreasing on $[1/s,1)$. Now let $q'$ be the solution $q_{s-1}$
at $a=a_s$. Then $g_{s-1}(q')=a_s=g_s(1/s)>g_{s-1}(1/s)$,
so $q'>1/s$. Because the guarantees $v_{s-1}$ and $v_s$ tie at $q'$, we have ${y_{s-1}(a_s)=v_s(a_s,q')<v_s(a_s,1/s)=\underline y_s}$.

\emph{Monotonicity.} We first show by induction on $s\ge3$ that
$C(\eps)<\underline y_s$ whenever $0<a\le a_s$. Let $0<a\le a_s$. If
$a\ge a_{s-1}$, then $y_{s-1}$ is increasing on $[a_{s-1},a_s]$, so
$C(\eps)\le y_{s-1}(a)\le y_{s-1}(a_s)<\underline y_s$. When $s=3$ this case covers
every $a$, since $a_2=0$. If $a<a_{s-1}$, then $s\ge4$, and the induction
hypothesis gives $C(\eps)<\underline y_{s-1}<\underline y_s$. Now let $0<\eps<\eps'$, put
$a'=e^{\eps'}-1$, and pick $s$
with $C(\eps')=y_s(a')$. If $a\ge a_s$, then $y_s$ is increasing on $[a,a']$,
so $C(\eps)\le y_s(a)<y_s(a')$. If $a<a_s$, then $s\ge3$ because $a_2=0$,
and the claim gives $C(\eps)<\underline y_s\le y_s(a')$. In both cases
$C(\eps)<C(\eps')$.

\emph{Part (c).} Fix $q\in(0,1)$. If
$q\ge1/2$, one draw gives
$F_2(1)=(1+aq)/(a+2)\ge1/2$. For $q\le1/2$, let $T$ take the two integer
values next to $1/q-1=n+t$, with $n\ge1$ and $0\le t<1$, so that
$\mathbb E(1-q)^{2T}=(1-q)^{2n}(1-tq(2-q))$. For $r=2$ the
bound~\eqref{mixed} reads $(1-\mathbb E(1-q)^{2T})/(2-q)$.

\emph{The case $q\le1/3$.} From $\ln(1-q)\le-q-q^2/2$ and
$\ln(1-tq(2-q))\le-tq(2-q)$,
\[
\ln\bigl((1-q)^{2n}(1-tq(2-q))\bigr)\ \le\ -2n\Bigl(q+\frac{q^2}2\Bigr)-tq(2-q)=-2+q+q^2+2tq^2\ \le\ -2+2q,
\]
where the equality uses $n=1/q-1-t$ and the last step uses
$q(1+2t)\le3q\le1$. So~\eqref{mixed} is at least
$(1-e^{-2+2q})/(2-q)$, which is at least $(1-e^{-2})/2$ if and only if
$q(1-e^{-2})\ge2e^{-2}(e^{2q}-1)$. Both sides vanish at $q=0$, the right
side is convex, and at $q=1/3$ the two sides are about $0.288$ and
$0.257$, so the inequality holds on $[0,1/3]$.

\emph{The case $1/3<q\le1/2$.} Here $n=1$ and $qt=1-2q$, and since
$1-(1-q)^2=q(2-q)$ the bound~\eqref{mixed} equals
$q(1+t(1-q)^2)=q+(1-2q)(1-q)^2$. Its derivative
$1-2(1-q)(2-3q)$ vanishes on this interval only at
$q=(5-\sqrt7)/6\approx0.392$, where the bound is about $0.4718$, and it
equals $13/27\approx0.481$ at $q=1/3$ and $1/2$ at $q=1/2$. The minimum
over the interval is the smallest of these three values, and it exceeds $0.47>(1-e^{-2})/2$. Hence
$\max_{n\ge1}F_2(n)\ge(1-e^{-2})/2$ for every $q$, and
$C_2(\eps)\ge(1-e^{-2})/2$.
\end{proof}

\subsection{Deterministic Rounding}

\begin{proof}[Proof of Theorem~\ref{detround}]
\emph{Part (a).} We compute a feasible solution with few high sets,
choose the number of draws, fix the draws one at a time with a
potential, and finally account for the finite precision.

\emph{A feasible solution.} Apply Theorem~\ref{fixedalg} with $\alpha/2$
in place of $\alpha$, and split each nonzero column of the returned
channel as in Section~\ref{sec:stair}. Sorting the entries of a column
writes it as a combination of at most $k+1$ vertices of the cube. The
high set of each of these vertices is a set of largest entries of the
column, so each column yields at most $k+1$ staircase columns,
polynomially many in all. This split does not lower the utility. Delete the constant columns, whose column utility is zero. If no column remains, the solution before the deletion has utility zero, so $U_\eps\le\alpha/2$, and we return the grouping with one block, whose utility zero exceeds $C_r(\eps)(U_\eps-\alpha)$. Otherwise, rescale the remaining weights so that the constraint of~\eqref{lp} holds again. The scale factor is at least one and every $\mu_\sS\ge0$, so the rescaling does not lower the utility either. The result is a feasible $\vtheta$ with rational weights, polynomially many high sets and utility $V(\vtheta)\ge U_\eps-\alpha/2$, and every remaining set is nonempty and differs from $[k]$. With $\thtot$ and $q$ as in the proof of
Lemma~\ref{round}, a drawn set contains each symbol with probability $q$,
so $q$ equals the expected size of a drawn set divided by $k$, and
$1/k\le q\le1-1/k$.

\emph{The number of draws.} Let $n$ be the least positive integer for
which $(1-q)^{rn}(a+n+1)\le A_{r,n}(q)$. By Lemma~\ref{unimodal}(a),
$F_r(n)=\max_{n'\ge1}F_r(n')\ge C_r(\eps)$. The right side of the condition
is at least one, and $(1-q)^{rn}\le e^{-n/k}$ because $r\ge1$ and
$q\ge1/k$, so $n$ is at most a polynomial in $k$ and $\log(a+2)$. We find
$n$ by testing the condition for $n=1,2,\dots$ in turn. Since $r$ is a
fixed integer, both sides of the condition and $F_r(n)$ are rational
numbers of polynomial length that we can compute exactly.

\emph{The potential.} For a set $\sS$ of symbols and $0\le\rho\le1$, let
$g_\rho(\sS)=\mu(\ind+a\rho \mP\ind_\sS)$ be the utility of the column
$\ind+a\rho\ind_\sS$. The likelihood vector of this column has entries in
$[1,e^\eps]$, and $g_1(\sS)=\mu_\sS$. Let $\mathbb E_\sS$ denote the average over a set $\sS$
equal to each high set $\sS'$ with probability $\theta_{\sS'}/\thtot$. Suppose that
$\sS_1,\dots,\sS_t$ have been chosen, with blocks
$\sB_i=\sS_i\setminus(\sS_1\cup\dots\cup \sS_{i-1})$, and let $\mathcal X_t$ be the set of
symbols in none of them, so that $\mathcal X_0=[k]$. Put $\kappa_t=\sum_{i=1}^t\mu_{\sB_i}+\sum_{l=0}^{n-t-1}\mathbb E_\sS\,g_{(1-q)^l}(\sS\cap \mathcal X_t)$.
Let $\sS_{t+1}$ be random with the distribution of $\sS$. The new block is
$\sB_{t+1}=\sS_{t+1}\cap \mathcal X_t$, so the expectation of $\mu_{\sB_{t+1}}$ is the
term $l=0$ of $\kappa_t$. For a fixed $\sS$, the set $\mathcal X_{t+1}=\mathcal X_t\setminus
\sS_{t+1}$ contains each symbol of $\mathcal X_t$ with probability $1-q$, so the
mean of $\ind_{\sS\cap \mathcal X_{t+1}}$ is $(1-q)\ind_{\sS\cap \mathcal X_t}$. Since $\mu$ is
convex, Jensen's inequality gives $\mathbb E\,g_{(1-q)^l}(\sS\cap \mathcal X_{t+1})\ge g_{(1-q)^{l+1}}(\sS\cap \mathcal X_t)$
for every $l\ge0$, and summing over $0\le l\le n-t-2$ and averaging over
$\sS$ gives the terms $1\le l\le n-t-1$ of $\kappa_t$. Hence the expectation
of $\kappa_{t+1}$ over $\sS_{t+1}$ is at least $\kappa_t$. We let $\sS_{t+1}$ be
the high set with $\theta_\sS>0$ that maximizes $\kappa_{t+1}$, so that
$\kappa_{t+1}\ge\kappa_t$.

At the end, $\kappa_n=\sum_{i=1}^n\mu_{\sB_i}$. As in the proof of
Lemma~\ref{round}, the grouping on the nonempty blocks among
$\sB_1,\dots,\sB_n$ and the set $\mathcal X_n$ has at most $n+1$ blocks, so its
utility is at least $\kappa_n/(a+n+1)$. At the start, the point
$\ind+a\rho \mP\ind_\sS$ equals $(1-\rho)\ind+\rho \vu_\sS$, so~\eqref{shrinkeq}
gives $g_\rho(\sS)\ge\rho^r\mu_\sS$ and $\kappa_0\ge\sum_{l=0}^{n-1}(1-q)^{rl}\,\mathbb E_\sS\mu_\sS=A_{r,n}(q)(1+aq)V(\vtheta)$,
that is, $\kappa_0/(a+n+1)\ge F_r(n)V(\vtheta)$.

\emph{Finite precision.} Each $\kappa_{t+1}$ is a sum of at most
$n(n_{\mathrm h}+1)$ values of $\mu$, where $n_{\mathrm h}$ is the number of high sets with
$\theta_\sS>0$, and each value is taken at a rational vector of
polynomial length, because $(1-q)^l$ with $l<n$ has polynomial length.
We compute every value within $\delta$, so every potential is computed
within $\eta=n(n_{\mathrm h}+1)\delta$. Choosing the candidate with the largest
computed potential loses at most $2\eta$ at each step, so
$\kappa_n\ge\kappa_0-2n\eta$. We take $\delta=2^{-n_{\mathrm b}}$ with $n_{\mathrm b}$ the least
integer for which $2n\eta\le\alpha/(2(a+2))$. This $n_{\mathrm b}$ is polynomial in
$\log(1/\alpha)$, $\log n$, $\log n_{\mathrm h}$ and the length of $e^\eps$. Since
$a+n+1\ge1$, the loss $2n\eta/(a+n+1)$ is at most $\alpha/(2(a+2))$. The
choice of $n$ gives $F_r(n)\ge F_r(1)\ge1/(a+2)$, so this loss is at most
$F_r(n)\alpha/2$, and the grouping has utility at least
\[
\frac{\kappa_0-2n\eta}{a+n+1}\ \ge\ F_r(n)V(\vtheta)-\frac{\alpha}{2(a+2)}\ \ge\ F_r(n)\Bigl(V(\vtheta)-\frac\alpha2\Bigr)\ \ge\ F_r(n)(U_\eps-\alpha).
\]
If $U_\eps\ge\alpha$, this is at least $C_r(\eps)(U_\eps-\alpha)$. If
$U_\eps<\alpha$, then $C_r(\eps)(U_\eps-\alpha)<0$, and every grouping meets
the bound because $\mu\ge0$. There are $n$ steps with $n_{\mathrm h}$ candidates
each, so the running time is polynomial.

\emph{Part (b).} Only the first and last steps change. By Theorem~\ref{dec} and
Corollary~\ref{bayes}, we solve the program~\eqref{guesslp} exactly and
subtract $1/m$ from its value, which gives $U_\eps$. If $U_\eps=0$, we
return the grouping with one block, which meets the bound. Otherwise, let
$\vc\in\R^k$ be a nonzero column of the solution and $c_{\min}$ its
smallest entry. By privacy, its entries lie in $[c_{\min},e^\eps c_{\min}]$.
Sorting them and taking successive level sets writes
$\vc=\sum_t\theta_{\mathcal T_t}(\ind+a\ind_{\mathcal T_t})$ with at most $k+1$ nested sets $\mathcal T_t$ and
rational weights $\theta_{\mathcal T_t}\ge0$. Replacing each output by these pieces does not
lower the utility, because $\mu$ is subadditive (Lemma~\ref{scores}), so
the result is an optimal solution of~\eqref{lp} with at most $m(k+1)$
high sets. We delete the constant columns and rescale as in part~(a),
which gives an optimal $\vtheta$ with $V(\vtheta)=U_\eps>0$. Every remaining set is
nonempty and differs from $[k]$, so $1/k\le q\le1-1/k$, and the choice
of $n$ for $r=1$ and the potential are as in part~(a). Under a uniform prior,
$\mu_{\mathrm{guess}}(\vu)=(\max_ju_j-\bar u)/m$ is rational at every
rational $\vu$, so every potential is computed exactly and the finite
precision step is not needed. The grouping then has utility at least
$\kappa_0/(a+n+1)\ge F_1(n)\,U_\eps\ge C(\eps)\,U_\eps$, where $C(\eps)\ge1/2$ by
Proposition~\ref{cprops}(b).
\end{proof}

\subsection{Grouping Constants for the Running Examples}

\begin{proof}[Proof of Lemma~\ref{design}]
We compute $\bar\vp$, check that the stated channel is feasible and
attains the stated utility, and then use Lemma~\ref{ratio} for the
matching upper bound. Each symbol $x$ lies in $qm$ of the sets $\sS_j$, and
$p_j(x)=1/(qk)$ for each of these $j$, so $\bar p(x)=(1/m)\cdot qm/(qk)=1/k$.
With the weight $\theta_{\sS_j}=1/(m(1+aq))$ on every $\sS_j$, the constraint of~\eqref{lp} for every symbol reads
$(m+qma)/(m(1+aq))=1$, which holds. The output for $j$ has
$u_j=1+a$, which is the largest possible entry, and $\bar u=1+aq$, so its
column utility is $a(1-q)/m$, and the channel attains the stated utility.

For optimality, let $\sS$ be any set and $t=|\sS|/k$, so that
$\bar u_\sS=1+at$. Then $p_j(\sS)=|\sS\cap \sS_j|/(qk)\le\min(1,t/q)$ for every
$j$, so $\mu_\sS/\bar u_\sS\le(a/m)(\min(1,t/q)-t)/(1+at)$.
The right side increases in $t$ for $t\le q$ and decreases for $t\ge q$,
so its maximum is the column utility above divided by $1+aq$, and
Lemma~\ref{ratio} completes the proof.
\end{proof}

\begin{proof}[Proof of Example~\ref{three}]
We compute $U_\eps$ from Lemma~\ref{design} and compare all groupings of
the three symbols. Let $\sS_j$ be the pair of symbols on which $\vp_j$ is
uniform. Every symbol lies in two of the three pairs, so
Lemma~\ref{design} applies with $k=m=3$ and $q=2/3$, which gives
$U_\eps=(a/3)/(3+2a)$ and shows that the channel described in the example is optimal. A
grouping of the three symbols has one, two or three blocks. One block
gives a constant column, whose utility is zero. Two blocks have sizes $2$
and $1$. The block of size two is the set $\sS_j$ of one hypothesis, so
guessing $j$ on this block gives the column utility $(a/3)(1-2/3)$, and the
singleton gets the column utility $(a/3)(1/2-1/3)$ under either
hypothesis whose set contains it. With weight $1/(a+2)$ for each output,
the utility is $(a/3)(1/2)/(a+2)$. Three singletons each get the column
utility $(a/3)(1/6)$, so their utility is $(a/3)(1/2)/(a+3)$, which is
smaller. The ratio of the best grouping to $U_\eps$ is therefore
$(1/2)(3+2a)/(a+2)=(2e^\eps+1)/(2e^\eps+2)$.
\end{proof}

\begin{proof}[Proof of Proposition~\ref{upper}]
We first bound every grouping on a design with finite $m$. We
then let $m$ grow with the coverage probability fixed at a rational
value, show that the guarantee $\max_{s\ge2}v_s$ is continuous in $q$, and
use this continuity to choose that value. Let
$0<q<1$ be such that $qm$ is an integer. The symbols are the $qm$-element subsets
of $[m]$, and $\sS_j$ is the set of symbols that contain $j$. Then $k=\binom m{qm}$, $|\sS_j|=\binom{m-1}{qm-1}=qk$,
and every symbol lies in $qm$ of these sets, so Lemma~\ref{design}
applies.

Consider a grouping with nonempty blocks $\sB_1,\dots,\sB_s$, which gives
each output the weight $1/(a+s)$, and let $j_t$ be the hypothesis guessed
on $\sB_t$.
The column utility of block $t$ is $a\bigl(p_{j_t}(\sB_t)-|\sB_t|/k\bigr)/m$.
The blocks are disjoint, and every symbol counted in
$\sum_t|\sB_t\cap \sS_{j_t}|$ meets
$\{j_1,\dots,j_s\}$. The fraction of symbols that meet a fixed set of
at most $s$ hypotheses is at most $1-\rho_s$, where $\rho_s=\binom{m-s}{qm}/\binom m{qm}$.
Here $\binom{m-s}{qm}=0$ when $s\ge m-qm+1$, so $\rho_s=0$ for
these $s$. Since $p_j(\sB)=|\sB\cap \sS_j|/(qk)$ and $\sum_t|\sB_t|=k$, the
utility of the grouping is at most $(a/m)((1-\rho_s)/q-1)/(a+s)$,
and its ratio to $U_\eps$ is at most
\begin{equation}\label{jratio}
\max_{s\ge1}\ \frac{1+aq}{1-q}\cdot\frac{(1-\rho_s)/q-1}{a+s}.
\end{equation}

Write $\hat v(q)=\max_{s\ge2}v_s(q)$, so that $C(\eps)=\inf_{0<q<1}\hat v(q)$.
We next show that the bound~\eqref{jratio} has limit superior at most
$\hat v(q_0)$ along designs with a fixed rational coverage probability
$q_0$. Let $m\to\infty$ through multiples of the denominator of
$q_0$, so that $q_0m$ is an integer. For each fixed $s$, $\rho_s\to(1-q_0)^s$,
and the identity $(1/(1-q))\bigl((1-(1-q)^s)/q-1\bigr)=\sum_{j=0}^{s-2}(1-q)^j$
shows that the term for $s$ in~\eqref{jratio} tends to $v_s(q_0)$. The
term for $s=1$ is zero, because $\rho_1=1-q$. Since $\rho_s\ge0$,
the term for $s$ is at most $(1+aq_0)/(q_0(a+s))$, which is below $1/2$
for every $s$ beyond some $s_0$ that does not depend on $m$. By
Proposition~\ref{cprops}(b), $\hat v(q_0)\ge1/2$, so the terms with $s>s_0$
never exceed $\hat v(q_0)$, and the finitely many terms with
$2\le s\le s_0$ tend to the values $v_s(q_0)\le\hat v(q_0)$. Hence, for every
$\gamma'>0$, the bound~\eqref{jratio} is below $\hat v(q_0)+\gamma'$ once
$m$ is large enough.

We now show that $\hat v$ is continuous on $(0,1)$. Fix
$0<\underline q<\overline q<1$. For $q\in[\underline q,\overline q]$, we have
$\sum_{j=0}^{s-2}(1-q)^j\le1/q$, so
$v_s(q)\le(1+aq)/(q(a+s))\le(1+a)/(\underline q(a+s))$, which is below $1/2$ for
every $s$ beyond some $s_1$ that does not depend on $q$. Since
$\hat v(q)\ge1/2$, the function $\hat v$ equals the maximum of the finitely
many continuous functions $v_2,\dots,v_{s_1}$ on $[\underline q,\overline q]$, so it is
continuous there.

Finally, choose $q^*\in(0,1)$ with $\hat v(q^*)<C(\eps)+\gamma/2$. Because
$\hat v$ is continuous at $q^*$, some rational $q_0$ close to $q^*$
satisfies $\hat v(q_0)<C(\eps)+\gamma/2$ as well. With $\gamma'=\gamma/2$, a design with
coverage probability $q_0$ and $m$ large enough has~\eqref{jratio} below
$C(\eps)+\gamma$, and on it every grouping attains at most this fraction of
$U_\eps$, which is positive by Lemma~\ref{design}.
\end{proof}

\begin{proof}[Proof of Proposition~\ref{pent}]
We compute the limit of each column utility divided by $\delta^2$, and
in this limit we compare every grouping against the channel whose high
sets are the five pairs of neighbors. Write $\vv'_x\in\R^2$ for the
unit vector at the angle $2\pi x/5$, $\vv_j$ for the unit vector at the
angle $2\pi j/3$, and $\vv'_\sS=\sum_{x\in \sS}\vv'_x$. Then
$p_j(\sS)=|\sS|/5+(\delta/5)\,\vv'_\sS\cdot\vv_j$. The three vectors $\vv_j$
sum to zero, so the prior average of $p_j(\sS)$ is $|\sS|/5$. Hence
$\bar u_\sS=1+a|\sS|/5$, which does not depend on $\delta$, and
$u_{\sS,j}-\bar u_\sS=(a\delta/5)\,\vv'_\sS\cdot\vv_j$.

With $h$ as in Definition~\ref{contact}, let
$\eta_j=u_{\sS,j}/\bar u_\sS-1=(a\delta/5)\,\vv'_\sS\cdot\vv_j/\bar u_\sS$. The
identity $\sum_j \eta_j=0$ gives $\mu_\sS=\frac{\bar u_\sS}3\sum_jh(\eta_j)$. As
$\delta\to0$, every $\eta_j$ tends to $0$, and $h(s)/s^2$ tends to $\lambda$ as $s\to0$
from both sides, because the constants are balanced. The terms with
$\eta_j=0$ vanish, and $\sum_j\vv_j\vv_j^\top=\frac32\mI$, so
\[
\lim_{\delta\to0}\frac{\mu_\sS}{\delta^2}=\frac{\lambda}{3\bar u_\sS}\sum_j\Bigl(\frac a5\,\vv'_\sS\cdot\vv_j\Bigr)^2=c_5\,\frac{|\vv'_\sS|^2}{\bar u_\sS},\qquad c_5=\frac{\lambda a^2}{50},
\]
for each of the $32$ sets $\sS$.

The largest values of $|\vv'_\sS|^2$ for $|\sS|=1,2,3,4$ are $1$,
$(3+\sqrt5)/2$, $(3+\sqrt5)/2$ and $1$, and $\vv'_\sS=\vzero$ for $|\sS|=5$.
Two neighbors give $|\vv'_\sS|^2=2+2\cos(2\pi/5)=(3+\sqrt5)/2\approx2.618$,
and two other symbols give
$2+2\cos(4\pi/5)\approx0.382$. The five vectors $\vv'_x$ sum to zero,
so a set of size three or four and its complement, of size two or one,
have opposite vectors $\vv'_\sS$.

Consider the channel with five outputs whose high sets are the five
pairs of neighbors on the circle, each with weight $1/(5+2a)$. It is
feasible, because every symbol lies in exactly two pairs. Each pair has
$\bar u=(5+2a)/5$, so the limit of the channel's utility divided by
$c_5\delta^2$ is $25(3+\sqrt5)/(2(5+2a)^2)=25(3+\sqrt5)/(2(2e+3)^2)$ at $a=e-1$.
A grouping with blocks of sizes $n_1,\dots,n_s$ gives each block the
weight $1/(a+s)$, and its utility divided by $c_5\delta^2$ tends to at most $g(n_1,\dots,n_s)=\sum_{t=1}^s\max_{|\sS|=n_t}|\vv'_\sS|^2/\bigl((a+s)(1+an_t/5)\bigr)$.
The sizes form one of the seven partitions of the integer $5$, and
evaluating $g$ at $a=e-1$ on each of them shows that the largest value
is
\[
g(2,2,1)=\frac1{a+3}\Bigl(\frac{3+\sqrt5}{1+2a/5}+\frac1{1+a/5}\Bigr)=\frac5{e+2}\Bigl(\frac{3+\sqrt5}{2e+3}+\frac1{e+4}\Bigr).
\]
There are finitely many groupings, so
$\limsup_{\delta\to0}G_\eps/(c_5\delta^2)\le g(2,2,1)$, while $U_\eps$ is at
least the utility of the channel of pairs. Hence
\[
\limsup_{\delta\to0}\frac{G_\eps}{U_\eps}\ \le\ \frac{2(2e+3)^2g(2,2,1)}{25(3+\sqrt5)}=\frac{2(2e+3)}{5(e+2)}\Bigl(1+\frac{2e+3}{(3+\sqrt5)(e+4)}\Bigr)\ <\ 0.89,
\]
and $G_\eps\le0.89\,U_\eps$ once $\delta$ is small enough.
\end{proof}

\begin{proof}[Proof of Lemma~\ref{symm}]
Lemma~\ref{ratio} gives the upper bound. For the lower bound, we show that
relabeling a set by an element of $\mathfrak G$ keeps its ratio, and then we
average over $\mathfrak G$. Fix $\mathfrak g\in\mathfrak G$. Summing the condition on
$p_j$ over $x\in \sS$ gives $p_{\mathfrak gj}(\mathfrak g\sS)=p_j(\sS)$, so $\vu_{\mathfrak g\sS}$ is $\vu_\sS$
with its entries permuted by $j\mapsto\mathfrak gj$, and by the condition on $\mu$ we
have $\mu_{\mathfrak g\sS}=\mu_\sS$. Multiplying the condition on $p_j$ by $\pi_j$, summing
over $j$ and using $\pi_{\mathfrak gj}=\pi_j$ gives $\bar p(\mathfrak gx)=\bar p(x)$ for
every $x$. Since $\mathfrak G$ acts transitively, $\bar\vp$ is uniform, and
hence $\bar u_{\mathfrak g\sS}=\bar u_\sS=1+a|\sS|/k$. If $\sS$ attains the largest ratio,
then by transitivity every symbol lies in $\mathfrak g\sS$ for exactly the fraction
$|\sS|/k$ of the elements $\mathfrak g\in\mathfrak G$, so $|\mathfrak G|^{-1}\sum_{\mathfrak g\in\mathfrak G}\vc_{\mathfrak g\sS}=(1+a|\sS|/k)\ind=\bar u_\sS\,\ind$.
The solution that places the weight $1/(|\mathfrak G|\,\bar u_\sS)$ on each set
$\mathfrak g\sS$, with the weights of coinciding sets added, therefore satisfies the
constraint of~\eqref{lp} and has utility $\mu_\sS/\bar u_\sS$. Hence
$U_\eps$ is at least the largest ratio, and the upper bound gives
equality.
\end{proof}

\begin{proof}[Proof of Proposition~\ref{cert}]
We enclose every logarithm that the computation needs between two
rational numbers, bound $U_\eps$ from below by one channel, and bound
$G_\eps$ from above by a recurrence over the blocks of a grouping, so
that each bound comes from finitely many rational operations. Here
$a=11/3$, and we write $\sS_j$ for the $10$ symbols that contain
hypothesis $j$.
Hypothesis $j$ is uniform on $\sS_j$, so a set $\sS$ of symbols gives
$u_{\sS,j}=1+a\,|\sS\cap \sS_j|/10$ and $\bar u_\sS=1+a|\sS|/15$, and $\mu_\sS=\tfrac16\sum_{j=1}^6u_{\sS,j}(\ln u_{\sS,j}-\ln\bar u_\sS)$.
Every logarithm in $\mu_\sS$ is one of the numbers
$\ln(1+an/10)$ with $0\le n\le10$ and $\ln(1+an/15)$ with $0\le n\le15$.

\emph{Enclosure of the logarithms.} Each of these arguments is a
rational $t\in[1,e^\eps]$. With $\varrho=(t-1)/(t+1)\in[0,1)$, we have $\ln t=2\operatorname{artanh}(\varrho)=2\sum_{l\ge0}\varrho^{2l+1}/(2l+1)$.
Let $\ln^-(t)$ be twice the sum of the first $60$ terms. Every term is
nonnegative, and each term from $l=60$ on is at most $\varrho^{121}/121$ times
$\varrho^{2(l-60)}$, so $0\le\ln t-\ln^-(t)\le2\varrho^{121}/(121(1-\varrho^2))$.
Write $\ln^+(t)$ for $\ln^-(t)$ plus this bound. Both $\ln^-(t)$ and
$\ln^+(t)$ are rational. Since every coefficient $u_{\sS,j}$ is positive,
replacing $\ln u_{\sS,j}$ by $\ln^-(u_{\sS,j})$ and $\ln\bar u_\sS$ by
$\ln^+(\bar u_\sS)$ gives a
rational lower bound $\mu_\sS^-\le\mu_\sS$, and the opposite replacement
gives a rational upper bound $\mu_\sS^+\ge\mu_\sS$.

\emph{Lower bound on $U_\eps$.} Let $\sS^*$ be the five symbols that do not
contain hypothesis $6$. Then $|\sS^*\cap \sS_j|=4$ for $j\le5$,
$\sS^*\cap \sS_6=\emptyset$, and $\bar u_{\sS^*}=1+a/3$. Lemma~\ref{symm} applies with the
group of permutations of the six hypotheses, which acts transitively on
the symbols. Under the uniform prior the mutual information is a
symmetric function of the entries of $\vu$, so the lemma gives $U_\eps\ge\mu^-_{\sS^*}/\bar u_{\sS^*}\ge0.0366449369585$.

\emph{Upper bound on $G_\eps$.} A grouping with nonempty blocks
$\sB_1,\dots,\sB_s$ has utility $\sum_t\mu_{\sB_t}/(a+s)$. For a set $\mathcal X$ of
symbols and $s\ge0$, let $\mathrm{OPT}_s(\mathcal X)$ be the largest value of
$\sum_t\mu^+_{\sB_t}$ over the partitions of $\mathcal X$ into $s$ nonempty blocks.
A partition of $\mathcal X$ into $s$ nonempty blocks exists exactly when
$1\le s\le|\mathcal X|$ or $s=|\mathcal X|=0$, and we set $\mathrm{OPT}_s(\mathcal X)=-\infty$ in every
other case. In particular $\mathrm{OPT}_0(\emptyset)=0$,
$\mathrm{OPT}_0(\mathcal X)=-\infty$ for nonempty $\mathcal X$, and
$\mathrm{OPT}_s(\emptyset)=-\infty$ for $s\ge1$. We take $-\infty$ plus any
number to be $-\infty$. Listing first the block that contains the
smallest symbol of $\mathcal X$ gives, for $s\ge1$ and nonempty $\mathcal X$, $\mathrm{OPT}_s(\mathcal X)=\max\{\mu^+_\sB+\mathrm{OPT}_{s-1}(\mathcal X\setminus \sB):\ \sB\subseteq \mathcal X,\ \min \mathcal X\in \sB\}$.
Each partition of $\mathcal X$ arises from exactly one such $\sB$ and one partition
of $\mathcal X\setminus \sB$, so the recurrence gives exactly $\mathrm{OPT}_s(\mathcal X)$. It
involves only the rationals $\mu^+_\sB$, and evaluating it on all
$2^{15}$ sets gives $G_\eps\le\max_{1\le s\le15}\mathrm{OPT}_s([15])/(a+s)\le0.0292509849382$.
Combining the two bounds gives $G_\eps/U_\eps\le0.0292509849382/0.0366449369585<0.799$.
\end{proof}

\section*{Acknowledgment}
The author used OpenAI Codex and Anthropic Claude to assist with drafting and
revising the manuscript, checking proof arguments, and implementing and
verifying numerical computations. The author reviewed the work and takes
responsibility for the final manuscript.

\bibliographystyle{IEEEtran}
\bibliography{refs,refs_manual}
\end{document}